\RequirePackage{fix-cm}
\documentclass[twocolumn,epjc3]{svjour3}
\smartqed
\usepackage[numbers,sort&compress]{natbib}
\usepackage{amsmath,amssymb,bm,booktabs,graphicx}
\usepackage{orcidlink,placeins,needspace}

\newcommand{\tdiTableTop}{\specialrule{.55pt}{0pt}{.35ex}}
\newcommand{\tdiTableHead}{\specialrule{.4pt}{.25ex}{0pt}\specialrule{.4pt}{1.15pt}{.3ex}}
\newcommand{\tdiTableRow}{\specialrule{.22pt}{.18ex}{.18ex}}
\newcommand{\tdiTableBottom}{\specialrule{.55pt}{.3ex}{0pt}}
\usepackage{hyperref}
\graphicspath{{figures/}}
\hypersetup{
	colorlinks=true,
	linkcolor=red,
	citecolor=blue,
}
\journalname{Eur. Phys. J. C}
\renewcommand\makeheadbox{}
\date{}
\numberwithin{equation}{section}
\begin{document}
\title{Analytical sensitivity curves of unequal-arm \mbox{time-delay interferometry}}

\author{Chunyu Zhang\thanksref{e1,addr1}~\orcidlink{0000-0002-4332-3729}}
\thankstext{e1}{e-mail: chunyuzhang@yzu.edu.cn (Corresponding author)}

\institute{Center for Gravitation and Cosmology, College of Physical Science and Technology, Yangzhou University, Yangzhou 225009, China \hypertarget{addr1}{}\label{addr1}}

\maketitle
\raggedbottom
\begin{abstract}

Space-based gravitational-wave (GW) detectors use time-delay interferometry (TDI) to suppress laser frequency noise. The strain sensitivity of a TDI combination gives the equivalent GW strain of the remaining secondary noise. For three unequal arms we derive analytical expressions for the sky- and polarization-averaged tensor responses, secondary-noise power spectral densities (PSDs) and strain sensitivities of six families of first- and second-generation TDI combinations and their fixed $\mathcal A,\mathcal E,\mathcal T$ channels. We use the stationary phase approximation and verify the responses by Monte Carlo integration. For second-generation TDI we derive low- and high-frequency corrections due to small arm-length variations. To test the conventional equal-arm approximation for LISA, Taiji and TianQin, we vary arms $12,23,31$ by $+0.1\%,-0.5\%,+0.8\%$, respectively. For each detector we compare 18 combinations and the 16 channels that remain nonzero for equal arms. Over $0.1$--$1\,\mathrm{Hz}$ the normalized root-mean-square error in the strain PSD exceeds $10\%$ in 59 of 102 comparisons. For the Michelson $\mathcal T_2$ channel the error exceeds $47\%$ for all three detectors. Over $10^{-4}$--$0.1\,\mathrm{Hz}$ the error is $96.92\%$--$100\%$ for the $\mathcal T_2$ channels and symmetric Sagnac combinations and $0.19\%$--$1.01\%$ otherwise. At $1\,\mathrm{mHz}$ the LISA Michelson $\mathcal T_2$ strain sensitivity falls to $1/801$ of its equal-arm value, yet the optimal Michelson strain sensitivity changes by only $0.12\%$. Neglecting noise cross-spectra overestimates the root-mean-square signal-to-noise ratio of a monochromatic GW at this frequency by $20.11\%$--$22.50\%$ across the three detectors. These results help predict the detectability of GW sources and their contribution to channels used to monitor instrumental noise.

\end{abstract}

\section{Introduction}
\label{sec:introduction}

Direct observations of gravitational waves (GWs) allow us to test general relativity in the dynamical strong-field regime, probe the nature of compact objects and obtain an independent measure of cosmic expansion. The first direct detection of GWs from the binary black hole merger GW150914 by Advanced LIGO marked the beginning of GW astronomy~\cite{LIGOScientific:2016aoc,LIGOScientific:2016emj,LIGOScientific:2016vlm}. Subsequent observations by ground-based detectors, including Advanced LIGO~\cite{Harry:2010zz,TheLIGOScientific:2014jea}, Advanced Virgo~\cite{TheVirgo:2014hva} and KAGRA~\cite{Somiya:2011np,Aso:2013eba}, have revealed a growing population of stellar-mass compact binaries~\cite{Abbott:2016nmj,Abbott:2017vtc,Abbott:2017gyy,Abbott:2017oio,LIGOScientific:2018mvr,LIGOScientific:2020ibl,KAGRA:2021vkt,LIGOScientific:2025slb}. The detection of both GWs and electromagnetic radiation from the binary neutron star merger GW170817 opened the era of multi-messenger GW astronomy~\cite{TheLIGOScientific:2017qsa,LIGOScientific:2017ync}. The fifth Gravitational-Wave Transient Catalog (GWTC-5.0) lists 390 candidates with a probability of astrophysical origin of at least $50\%$~\cite{LVK:GWTC5}.

Massive black hole binaries, extreme mass-ratio inspirals and Galactic compact binaries emit GWs in the millihertz band, where seismic and gravity-gradient noise limit ground-based interferometers. The Laser Interferometer Space Antenna (LISA)~\cite{Danzmann:1997hm,LISA:2017pwj}, Taiji~\cite{Hu:2017mde} and TianQin~\cite{Luo:2015ght} will observe this band from space. The Deci-hertz Interferometer Gravitational Wave Observatory (DECIGO) targets the decihertz band~\cite{Kawamura:2011zz}.

Extending laser interferometry to space poses a problem for laser noise cancellation. In an equal-arm Michelson interferometer the two returning beams sample the laser at the same emission time, so its frequency noise cancels in their difference. In space the orbits of the spacecraft make the arms unequal and slowly varying. For example, the arm-length rates in the LISA reference orbits are $\lesssim 10\,\mathrm{m\,s^{-1}}$~\cite{Martens:2021orbits}. Even a constant difference in arm length prevents the cancellation. In LISA, Taiji and TianQin the three spacecraft exchange laser beams on six directed links. Time-delay interferometry (TDI) compensates for the unequal light-travel times by combining the six one-way measurements with delays chosen to match the emission times~\cite{Tinto:1999yr,Armstrong:1999,Estabrook:2000ef}.

The delays required for this cancellation depend on the motion of the constellation. First-generation TDI assumes three constant arm lengths with the same light-travel time in both directions along each arm. The delays then commute, and all laser-noise-free combinations can be formed from the four first-generation TDI generators $\alpha_1,\beta_1,\gamma_1$ and $\zeta_1$~\cite{Dhurandhar:2001tct,Tinto:2020fcc}. Generation 1.5 accounts for the rotation of the constellation by allowing the two directions to have different light-travel times, with all six delays held constant~\cite{Tinto:2003vj,Nayak:2005un}. In second-generation TDI all six light-travel times depend on time, and successive delays generally do not commute. Geometric TDI constructs combinations by matching light paths. Enumerating these paths alone does not determine which combinations are independent or which ones generate the others~\cite{Vallisneri:2005ji,Muratore:2020mdf,Muratore:2021uqj}. The lifting construction starts from a first-generation combination and adds delayed measurements to cancel laser frequency noise through first order in the arm-length rates~\cite{Tinto:2022zmf}.

Once laser frequency noise is suppressed, the GW signal must be distinguished from the secondary noise. The strain power spectral density (PSD) of a TDI combination is the ratio of its secondary-noise PSD to its sky- and polarization-averaged GW response~\cite{Larson:1999we,Robson:2018ifk}. Its square root gives the strain sensitivity. The frequency and direction dependence of the GW signal allows us to infer source masses and sky positions~\cite{Zhang:2021kkh,Zhang:2021wwd}. Analytical expressions for the averaged responses of Michelson interferometers~\cite{Zhang:2020khm,Zhang:2019oet} and the sensitivities of general TDI combinations~\cite{Wang:2021jsv} allow us to study how the delays affect the signal and the noise separately.

In previous work we derived analytical sensitivity curves for six families of second-generation TDI combinations and their fixed $\mathcal A,\mathcal E,\mathcal T$ channels for the two tensor polarizations~\cite{Zhang:eq} and the additional vector and scalar polarizations~\cite{Zhang:additional}. We assumed an equilateral constellation and formed the three channels by the same orthogonal transformation at all frequencies. For equal arms the leading low-frequency GW signals in the three Michelson combinations cancel in their sum. A small difference in arm length can therefore have a large effect on the $\mathcal T$ channel. The same difference can correlate the noises of the fixed channels~\cite{Hartwig:2023}. Numerical calculations for a LISA-like orbit show that several TDI families have nearly the same $\mathcal A$ and $\mathcal E$ sensitivities but quite different low-frequency $\mathcal T$ sensitivities~\cite{Wang:2025voa}. At high frequencies even a small difference in light-travel time can produce a large phase difference between the signals from two arms.

We therefore need to determine where the equal-arm approximation is accurate for each combination and channel. When we use all three channels to obtain the optimal strain sensitivity, the effect of unequal arms also depends on how much independent information $\mathcal T$ adds to $\mathcal A$ and $\mathcal E$.

In this work we derive analytical sensitivity curves for three unequal arms. We construct second-generation TDI combinations by lifting their first-generation counterparts~\cite{Tinto:2022zmf}. In the stationary phase approximation (SPA) we evaluate the response at the stationary phase time of each GW harmonic~\cite{Marsat:2020rtl,Zhang:eq}. We neglect spacecraft motion during light propagation but retain the arm-length differences. Both generations can then be expressed in terms of the same four first-generation TDI generators. For the GW response and for the secondary noise we need only the auto-spectra of $\alpha_1,\zeta_1$ and the cross-spectra of $\alpha_1$ with $\beta_1,\zeta_1$. Cyclic permutations give the remaining spectra.

In Sec.~\ref{sec:response} we derive the strain sensitivities of individual TDI combinations and the optimal sensitivity of three channels. In Sec.~\ref{sec:applications} we apply these results to both generations of Michelson, Sagnac, Monitor, Beacon, Relay and symmetric Sagnac combinations and their fixed channels. We derive the low- and high-frequency corrections for second-generation TDI. Section~\ref{sec:noise} compares equal and unequal arms for LISA, Taiji and TianQin. Section~\ref{sec:conclusions} gives our conclusions. \ref{sec:integrals} gives the polarization average and sky measure for two distinct arms. \ref{sec:generator-coefficients} lists the explicit coefficients of the generators and combinations. In \ref{sec:check-responses} we verify the responses by Monte Carlo integration.

\section{Responses, noise PSDs and sensitivities for unequal arms}
\label{sec:response}
\setlength{\jot}{1.5pt}
\setlength{\abovedisplayskip}{6.5pt plus 2pt minus 3pt}
\setlength{\belowdisplayskip}{6.5pt plus 2pt minus 3pt}

The delays in a TDI combination act on both the GW signal and the secondary noise. We first calculate the GW signal in each link and then combine the six links to obtain the strain sensitivity.

\subsection{Gravitational-wave polarization tensors}
Far from its source a GW can be treated locally as a plane wave. In general relativity it has two independent tensor polarizations, $+$ and $\times$, in the transverse-traceless gauge. For a GW propagating in the direction $\hat{\boldsymbol k}$ with spherical angles $(\theta,\phi)$, the unit vectors $\hat{\boldsymbol\theta}$ and $\hat{\boldsymbol\phi}$ span the plane perpendicular to $\hat{\boldsymbol k}$. Rotating these vectors through the polarization angle $\psi$ gives the polarization axes
\begin{align}
 \boldsymbol p&=\hat{\boldsymbol\theta}\cos\psi+\hat{\boldsymbol\phi}\sin\psi,\nonumber\\
 \boldsymbol q&=-\hat{\boldsymbol\theta}\sin\psi+\hat{\boldsymbol\phi}\cos\psi .
\end{align}
The polarization tensors are
\begin{equation}
 e^+_{ab}=p_a p_b-q_a q_b,\qquad
 e^\times_{ab}=p_a q_b+q_a p_b .
 \label{eq:gw-polarizations}
\end{equation}
The two strain components $h_+$ and $h_\times$ give the metric perturbation at position $\boldsymbol x$ and time $t$,
\begin{equation}
 h_{ab}(t,\boldsymbol x)=\sum_{\lambda=+,\times}e^{\lambda}_{ab}
 h_{\lambda}(t-\hat{\boldsymbol k}\cdot\boldsymbol x/c),
 \label{eq:plane-wave}
\end{equation}
where $c$ is the speed of light.
\subsection{Interferometer geometry and one-way Doppler signal}
\begin{figure}[tbp]
 \centering
 \includegraphics[width=.92\columnwidth]{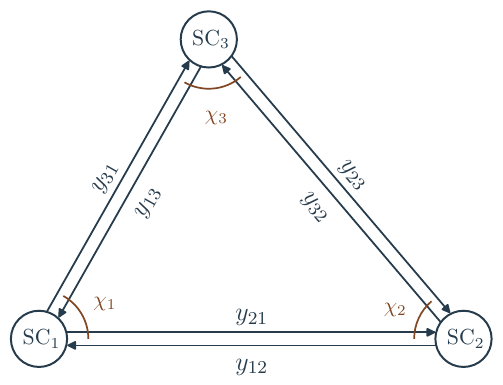}
 \caption{Spacecraft geometry and the six one-way measurements. The arrow labeled $y_{ij}$ points from $\mathrm{SC}_j$ to $\mathrm{SC}_i$. The opening angle at $\mathrm{SC}_i$ is $\chi_i$.}
 \label{fig:link-geometry}
\end{figure}

The three spacecraft in Fig.~\ref{fig:link-geometry} form a nearly equilateral triangle. A GW changes the light-travel time along each arm and produces a fractional frequency shift in the received light. We use the receiver index first. Thus $y_{ij}(t)$ denotes the GW contribution to the fractional frequency shift measured at $\mathrm{SC}_i$ at time $t$ for light emitted by $\mathrm{SC}_j$.

We denote the light-travel time from $\mathrm{SC}_j$ to $\mathrm{SC}_i$ by $L_{ij}(t)$. When calculating the GW response and the secondary noise, we neglect the motion of the spacecraft during light propagation. In terms of the spacecraft positions $\boldsymbol x_i(t)$, the light-travel times at a given epoch then satisfy
\[
 L_{ij}(t)=\frac{|\boldsymbol x_i(t)-\boldsymbol x_j(t)|}{c}=L_{ji}(t).
\]
The triangle can change along the orbit. Its opening angle $\chi_j$ at $\mathrm{SC}_j$ satisfies
\begin{equation}
 \cos\chi_j=\frac{L_{ij}^2+L_{jk}^2-L_{ik}^2}{2L_{ij}L_{jk}} .
 \label{eq:tdi-angle}
\end{equation}
The unit vector $\boldsymbol n_{ij}$ points along the laser beam. The response of the link depends on the projection $\xi_{ij}^{\lambda}$ of each polarization tensor along this direction and on the cosine $\mu_{ij}$ of the angle between the beam and the GW propagation direction,
\begin{align}
 \boldsymbol n_{ij}&=\frac{\boldsymbol x_i-\boldsymbol x_j}{cL_{ij}},\nonumber\\
 \xi_{ij}^{\lambda}&=n_{ij}^a e_{ab}^{\lambda}n_{ij}^b,\qquad
 \mu_{ij}=\hat{\boldsymbol k}\cdot\boldsymbol n_{ij}.
 \label{eq:link-geometry}
\end{align}
Projecting Eq.~\eqref{eq:plane-wave} along the link and taking the difference between emission and reception gives the one-way Doppler signal~\cite{Cornish:2002rt},
\begin{equation}
\begin{aligned}
 y_{ij}(t)={}&\sum_{\lambda}\frac{\xi_{ij}^{\lambda}}{2(1-\mu_{ij})}
 \big[ h_{\lambda}(t-L_{ij}-\hat{\boldsymbol k}\cdot\boldsymbol x_j/c)\\
 &\hspace{25mm}-h_{\lambda}(t-\hat{\boldsymbol k}\cdot\boldsymbol x_i/c)\big].
\end{aligned}
\label{eq:link-time}
\end{equation}
The two terms in brackets sample the wave at arguments separated by $L_{ij}(1-\mu_{ij})$. This difference determines the frequency dependence of the one-way response.

Any TDI combination is a linear combination of the six delayed one-way measurements. Denoting a delay along the link from $\mathrm{SC}_j$ to $\mathrm{SC}_i$ by $\mathcal D_{ij}$, we write the GW signal as
\begin{align}
 (\mathcal D_{ij}x)(t)&=x\big(t-L_{ij}(t)\big),\nonumber\\
 s(t)&=\sum_{i\ne j}c_{ij}(\mathcal D)y_{ij}(t).
 \label{eq:channel-time}
\end{align}
The polynomials $c_{ij}(\mathcal D)$ specify which measurements to add and subtract and when to evaluate them. For second-generation TDI the first delay changes the time at which the next light-travel time is evaluated. The order of the six time-dependent delays must therefore be retained when imposing laser noise cancellation~\cite{Tinto:2003vj,Tinto:2022zmf}.

\subsection{Frequency-domain response}
To calculate the strain sensitivity, we first express the delayed measurements in Eq.~\eqref{eq:channel-time} in the frequency domain. Our Fourier convention for a time series $x(t)$ and the stationary phase condition for a GW harmonic of increasing phase $\Phi(t)$ are
\begin{equation}
 \widetilde x(f)=\int_{-\infty}^\infty x(t)e^{-i\omega t}\,dt,\qquad
 \dot\Phi(t_f)=\omega=2\pi f .
 \label{eq:fourier-convention}
\end{equation}
In the SPA we evaluate the slowly varying positions and arm directions at $t_f$~\cite{Marsat:2020rtl,Zhang:eq}. To the accuracy of the reciprocal light-travel times used above, each delay then gives a phase factor,
\begin{align}
 \widetilde{\mathcal D_{ij}x}(f)&\simeq D_{ij}\widetilde x(f),\nonumber\\
 D_{ij}&=e^{-iu_{ij}},\qquad u_{ij}=\omega L_{ij}(t_f).
 \label{eq:spa-delay}
\end{align}
The phase $u_{ij}$ accumulated during one light-travel time is the ratio of the arm length $cL_{ij}$ to the reduced GW wavelength $c/\omega$. We suppress the argument $t_f$ below. Transforming Eq.~\eqref{eq:link-time} gives the one-way response to polarization $\lambda$,
\begin{equation}
 F_{ij}^{\lambda}=
 \frac{\xi_{ij}^{\lambda} e^{-i\omega\hat{\boldsymbol k}\cdot\boldsymbol x_i/c}}
 {2(1-\mu_{ij})}\big[e^{-iu_{ij}(1-\mu_{ij})}-1\big].
 \label{eq:one-link}
\end{equation}
Replacing the ordered delays in each $c_{ij}(\mathcal D)$ by their phase factors gives the complex link weight $c_{ij}(f)$. Summing the six link signals gives
\begin{equation}
 \widetilde s(f)=\sum_{\lambda} F^{\lambda}\,\widetilde h_{\lambda}(f),
 \qquad F^{\lambda}=\sum_{i\ne j}c_{ij}(f)F_{ij}^{\lambda}.
 \label{eq:channel-frequency}
\end{equation}
Equations~\eqref{eq:spa-delay}--\eqref{eq:channel-frequency} apply separately to each harmonic at its own $t_f$. For a monochromatic GW we evaluate the response at a specified observation time. We use the same geometry to calculate the secondary noise. The commuting factors $D_{ij}$ describe the transfer of the GW signal and secondary noise after the delays have been ordered to cancel the laser noise.

\begin{table*}[tbp]
\centering\small
\caption{Design arm lengths and single-link noise levels. We use the displacement and acceleration noise amplitudes in the third and fourth columns to calculate the fractional-frequency PSDs from Eq.~\eqref{eq:single-noises}. The last two columns are rounded to two significant figures.}
\label{tab:link-noises}
\setlength{\tabcolsep}{4pt}
\begin{tabular*}{\textwidth}{@{\extracolsep{\fill}}lccccc@{}}
\tdiTableTop
Detector & $c\bar L$ & $\sqrt{S_x}$ & $\sqrt{S_a(f)}$ & $S_y^{\rm op}(f)/(f/\mathrm{Hz})^2$ & $S_y^{\rm pm}(f)(f/\mathrm{Hz})^2$\\
 & (m) & ($\mathrm{pm}\,\mathrm{Hz}^{-1/2}$) & ($\mathrm{fm}\,\mathrm{s}^{-2}\,\mathrm{Hz}^{-1/2}$) & ($\mathrm{Hz}^{-1}$) & ($\mathrm{Hz}^{-1}$)\\
\tdiTableHead
LISA & $2.5\times10^9$ & $15$ & $3\sqrt{1+(\tfrac{0.4\,\mathrm{mHz}}{f})^2}$ & $9.9\times10^{-38}$ & $2.5\times10^{-48}\big[1+(\tfrac{0.4\,\mathrm{mHz}}{f})^2\big]$\\
\tdiTableRow
Taiji & $3\times10^9$ & $8$ & $3\sqrt{1+(\tfrac{0.4\,\mathrm{mHz}}{f})^2}$ & $2.8\times10^{-38}$ & $2.5\times10^{-48}\big[1+(\tfrac{0.4\,\mathrm{mHz}}{f})^2\big]$\\
\tdiTableRow
TianQin & $\sqrt3\times10^8$ & $1$ & $\sqrt{1+(\tfrac{0.4\,\mathrm{mHz}}{f})^2}$ & $4.4\times10^{-40}$ & $2.8\times10^{-49}\big[1+(\tfrac{0.4\,\mathrm{mHz}}{f})^2\big]$\\
\tdiTableBottom
\end{tabular*}
\end{table*}
\subsection{Sensitivity curve and secondary noise}\label{sec:sec-noise}
The same GW produces different signals in different TDI combinations. To compare their detection capabilities, we express the noise in each combination as an equivalent GW strain. For a deterministic signal with Fourier transform $\widetilde s(f)$, the squared matched-filter signal-to-noise ratio is~\cite{Larson:1999we,Robson:2018ifk}
\begin{equation}
 \rho^2=4\int_0^\infty\frac{|\widetilde s(f)|^2}{P_n(f)}\,df ,
 \label{eq:snr}
\end{equation}
where $P_n(f)$ is the one-sided secondary-noise PSD. Keeping the two strain components fixed, we average the signal power over the sky direction and the polarization angle,
\begin{align}
 \big\langle|\widetilde s(f)|^2\big\rangle
 &=\int_{S^2}\frac{d\Omega}{4\pi}\int_0^{2\pi}\frac{d\psi}{2\pi}
       |\widetilde s(f)|^2 \nonumber\\
 &=\big\langle|F^+|^2\big\rangle\,|\widetilde h_+(f)|^2
   +\big\langle|F^\times|^2\big\rangle\,|\widetilde h_\times(f)|^2 .
 \label{eq:signal-power-average}
\end{align}
Here $d\Omega=\sin\theta\,d\theta\,d\phi$. After averaging over $\psi$, the cross term is odd under reflection of the sky direction in the plane of the constellation. Its sky average therefore vanishes. A rotation of the polarization axes by $\pi/4$ interchanges the two polarizations up to a sign, so the averaged power response is the same for either polarization,
\begin{align}
 R^{+|\times}(f)
 &=\big\langle|F^+|^2\big\rangle=\big\langle|F^\times|^2\big\rangle \nonumber\\
 &=\frac12\int_{S^2}\frac{d\Omega}{4\pi}
       \left(|F^+|^2+|F^\times|^2\right)_{\psi=0}.
 \label{eq:single-pol-average}
\end{align}
Substituting Eq.~\eqref{eq:single-pol-average} into Eq.~\eqref{eq:signal-power-average} and using Eq.~\eqref{eq:snr} gives
\begin{align}
 \big\langle|\widetilde s(f)|^2\big\rangle
 &=R^{+|\times}(f)\big(|\widetilde h_+(f)|^2+|\widetilde h_\times(f)|^2\big),\nonumber\\
 \langle\rho^2\rangle
 &=4\int_0^\infty\frac{|\widetilde h_+(f)|^2+|\widetilde h_\times(f)|^2}
                            {S_n^{+|\times}(f)}\,df ,
\end{align}
where the strain PSD is
\begin{equation}
 S_n^{+|\times}(f)=\frac{P_n(f)}{R^{+|\times}(f)} .
 \label{eq:strain-definition}
\end{equation}
We refer to $\sqrt{S_n^{+|\times}(f)}$, in $\mathrm{Hz}^{-1/2}$, as the strain sensitivity. A lower value gives a larger signal-to-noise ratio for a source at that frequency.

We first calculate the numerator of Eq.~\eqref{eq:strain-definition}. The two sources of secondary noise are fluctuations in the optical path and residual accelerations of the proof masses. We assume that the sources are independent and have the same PSD within each class. Differentiating the optical-path displacement and integrating the proof-mass acceleration give the fractional-frequency PSDs in terms of the displacement PSD $S_x$ and acceleration PSD $S_a$,
\begin{equation}
 S_y^{\rm op}(f)=\frac{\omega^2 S_x(f)}{c^2},\qquad
 S_y^{\rm pm}(f)=\frac{S_a(f)}{\omega^2c^2}.
 \label{eq:single-noises}
\end{equation}
Table~\ref{tab:link-noises} gives the design arm length $c\bar L$ and the single-link noise PSDs for the three detectors~\cite{LISA:2017pwj,Ruan:2020smc,Luo:2015ght,Zhang:eq}. Here $\bar L$ is the design light-travel time along one arm.

Each link contains one optical-path noise and contributions from the two proof masses at the ends of the arm. Its noise auto-spectrum is therefore $S_y^{\rm op}+2S_y^{\rm pm}$. The two opposite links share both proof masses. Each mass contributes to one link at emission and to the other at reception, so their noise cross-spectrum is
\[
 (D_{ij}+D_{ij}^*)S_y^{\rm pm}=2\cos u_{ij}\,S_y^{\rm pm}.
\]
The power of each link is weighted by the squared modulus of its coefficient. We collect the two power weights on one arm and the weight of their interference in
\begin{equation}
 C_{1;ij}=|c_{ij}|^2+|c_{ji}|^2,\qquad
 C_{2;ij}=c_{ij}c_{ji}^*.
 \label{eq:arm-coefficients}
\end{equation}
The cross term and its conjugate give the factor $4\cos u_{ij}\operatorname{Re}C_{2;ij}$ in the proof-mass noise. Adding the independent contributions of the three arms gives
\begin{align}
 P_n&=W_{\rm op}S_y^{\rm op}+W_{\rm pm}S_y^{\rm pm},\label{eq:noise-psd}\\
 W_{\rm op}&=\sum_{ij\in\{12,23,31\}} C_{1;ij},\nonumber\\
 W_{\rm pm}&=2W_{\rm op}+4\sum_{ij\in\{12,23,31\}} \cos u_{ij}\,\operatorname{Re} C_{2;ij}.
 \label{eq:noise-weights}
\end{align}
Here $W_{\rm op}$ and $W_{\rm pm}$ are the total power transfer weights of the TDI combination for optical-path and proof-mass noise, respectively.

\subsection{Analytical averaged response}
We next calculate the averaged GW response in the denominator of Eq.~\eqref{eq:strain-definition}. In our noise model different arms have the same noise PSDs but share no noise sources, so their noise cross-spectra vanish. The two opposite links on an arm share both proof masses. All six links, however, sample the same GW. Their projections and delays differ, and we must include the interference between links on different arms. Expanding Eq.~\eqref{eq:single-pol-average} gives
\begin{equation}
 R^{+|\times}(f)=\sum_{i\ne j}\sum_{k\ne l}
 c_{ij}c_{kl}^* I_{ij,kl}^{+|\times}.
 \label{eq:link-pair-sum}
\end{equation}
Only the weights $c_{ij}c_{kl}^*$ depend on the TDI combination. For either tensor polarization $\lambda$, the averaged cross-response of the two links follows from Eq.~\eqref{eq:one-link},
\begin{align}
 &I_{ij,kl}^{+|\times}=\big\langle F_{ij}^{\lambda}F_{kl}^{\lambda *}\big\rangle\nonumber\\
 &\quad=\int_{S^2}\frac{d\Omega}{4\pi}\int_0^{2\pi}\frac{d\psi}{2\pi}\,
 \frac{\xi_{ij}^{\lambda}\xi_{kl}^{\lambda}}
      {4(1-\mu_{ij})(1-\mu_{kl})}\nonumber\\
 &\qquad\times e^{-i\omega\hat{\boldsymbol k}\cdot(\boldsymbol x_i-\boldsymbol x_k)/c}
 \big[e^{-iu_{ij}(1-\mu_{ij})}-1\big]\nonumber\\
 &\qquad\times\big[e^{iu_{kl}(1-\mu_{kl})}-1\big].
 \label{eq:pair-integral}
\end{align}
Interchanging the links conjugates the cross-response. Reversing both links and changing $\hat{\boldsymbol k}$ to $-\hat{\boldsymbol k}$ in the sky integral relates the cross-responses for opposite directions of propagation. These two symmetries give
\begin{align}
 I_{kl,ij}^{+|\times}&=I_{ij,kl}^{+|\times *},&
 I_{ji,lk}^{+|\times}&=D_{ij}D_{kl}^*\,I_{ij,kl}^{+|\times *}.
 \label{eq:pair-symmetries}
\end{align}
They reduce all the terms in Eq.~\eqref{eq:link-pair-sum} to three kernels.

Equation~\eqref{eq:link-pair-sum} contains six auto-responses and 15 pairs of distinct links. Three pairs consist of opposite links on the same arm. We denote the auto-response of either link by $K_1$ and their cross-response by $K_2$. Exchanging the ends of the arm conjugates $K_2$ but leaves the sky average unchanged, so $K_2$ is real. Integrating over the direction cosine $\mu_{ij}$, we find
\begin{align}
 &K_1(u_{ij})=I_{ij,ij}^{+|\times}\nonumber\\
 &\quad=\frac18\int_{-1}^1(1+\mu_{ij})^2\big[1-\cos\!\big(u_{ij}(1-\mu_{ij})\big)\big]\,d\mu_{ij}\nonumber\\
 &\quad=\frac13-\frac{1}{2u_{ij}^2}+\frac{\sin(2u_{ij})}{4u_{ij}^3},
 \label{eq:kernel-one}\\
 &K_2(u_{ij})=I_{ij,ji}^{+|\times}\nonumber\\
 &\quad=\frac18\int_{-1}^1(1-\mu_{ij}^2)\big[\cos(u_{ij}\mu_{ij})-\cos u_{ij}\big]\,d\mu_{ij}\nonumber\\
 &\quad=\frac{\sin u_{ij}}{2u_{ij}^3}
   -\left(\frac16+\frac{1}{2u_{ij}^2}\right)\cos u_{ij}.
 \label{eq:kernel-two}
\end{align}

The other 12 pairs involve adjacent arms. At each vertex one pair shares a receiver, one shares an emitter and two consist of successive links. We first consider the two links received at $\mathrm{SC}_j$. The phase at the receiver cancels in Eq.~\eqref{eq:pair-integral}. The two incoming directions have scalar product $\cos\chi_j$, so averaging over the polarization angle gives the third kernel,
\begin{align}
 &K_3(u_{ij},u_{jk},\cos\chi_j)=I_{ji,jk}^{+|\times}\nonumber\\
 &\quad=\int_{S^2}\frac{d\Omega}{4\pi}
 \frac{\big[e^{-iu_{ij}(1-\mu_{ji})}-1\big]
       \big[e^{iu_{jk}(1-\mu_{jk})}-1\big]}
      {8(1-\mu_{ji})(1-\mu_{jk})}\nonumber\\
 &\qquad\times\Big[2(\cos\chi_j-\mu_{ji}\mu_{jk})^2
          -(1-\mu_{ji}^2)(1-\mu_{jk}^2)\Big].
 \label{eq:kernel-three-integral}
\end{align}
Equation~\eqref{eq:pair-symmetries} relates the cross-response for a common emitter to that for a common receiver. For successive links, reversing the first link changes the signs of $\mu_{ji}$ and $\cos\chi_j$. Referring its phase to the other endpoint then gives
\[
 I_{ij,jk}^{+|\times}=-D_{ij}K_3(-u_{ij},u_{jk},-\cos\chi_j).
\]
Both types of link pairs therefore require the same function $K_3$. Its analytical expression also involves the GW phase along the arm opposite $\mathrm{SC}_j$. For $f>0$ the geometry of the triangle gives
\begin{equation}
 u_{ik}=\sqrt{u_{ij}^2+u_{jk}^2-2u_{ij}u_{jk}\cos\chi_j} .
 \label{eq:opposite-phase}
\end{equation}
Reversing the signs of both $u_{ij}$ and $\cos\chi_j$ leaves $u_{ik}$ unchanged.

For $0<\chi_j<\pi$, the sky average in Eq.~\eqref{eq:kernel-three-integral} with the measure given in \ref{sec:integrals} yields
\begingroup\small
\begin{align}
 &K_3(u_{ij},u_{jk},\cos\chi_j)=\frac{3+\cos\chi_j}{24}\nonumber\\
 &+\frac{e^{-i(u_{ij}-u_{jk})}}8\Bigg[(1+\cos\chi_j)j_0(u_{ik})\nonumber\\
 &\quad+\big[i(u_{ij}-u_{jk})(1+\cos\chi_j)-2\cos\chi_j\big]
       \frac{j_1(u_{ik})}{u_{ik}}\nonumber\\
 &\quad+u_{ij}u_{jk}(1-\cos^2\chi_j)\frac{j_2(u_{ik})}{u_{ik}^2}\nonumber\\
 &\quad+\frac{2}{u_{ij}u_{jk}}\big[u_{ik}\sin u_{ik}
              -i(u_{ij}-u_{jk})\cos u_{ik}\big]\Bigg]\nonumber\\
 &+\frac{e^{-iu_{ij}}}8\bigg[(1+\cos\chi_j)j_0(u_{ij})\nonumber\\
 &\quad+\big[2\cos\chi_j-iu_{ij}(1+\cos\chi_j)\big]
                    \frac{j_1(u_{ij})}{u_{ij}}\bigg]\nonumber\\
 &+\frac{e^{iu_{jk}}}8\bigg[(1+\cos\chi_j)j_0(u_{jk})\nonumber\\
 &\quad+\big[2\cos\chi_j+iu_{jk}(1+\cos\chi_j)\big]
                    \frac{j_1(u_{jk})}{u_{jk}}\bigg]\nonumber\\
 &+\frac{i}{4}\left(\frac{e^{2iu_{jk}}}{u_{jk}}-\frac{e^{-2iu_{ij}}}{u_{ij}}\right)\nonumber\\
 &+\frac{1-\cos\chi_j}{4}\Bigg[\operatorname{Ci}(2|u_{ij}|)
          +\operatorname{Ci}(2|u_{jk}|)+\ln\!\left(\frac{1-\cos\chi_j}{2}\right)\nonumber\\
 &\quad-\operatorname{Ci}(|u_{ik}+u_{ij}-u_{jk}|)
       -\operatorname{Ci}(|u_{ik}-u_{ij}+u_{jk}|)\nonumber\\
 &\quad+i\big[-\operatorname{Si}(2u_{ij})+\operatorname{Si}(2u_{jk})\nonumber\\
 &\qquad+\operatorname{Si}(u_{ik}+u_{ij}-u_{jk})
           -\operatorname{Si}(u_{ik}-u_{ij}+u_{jk})\big]\Bigg].
 \label{eq:kernel-three}
\end{align}
\endgroup
In Eq.~\eqref{eq:kernel-three}, $\operatorname{Si}$ and $\operatorname{Ci}$ are the sine and cosine integrals. For a link phase $u_{ij}$ the spherical Bessel functions are
\begin{align}
 j_0(u_{ij})&=\frac{\sin u_{ij}}{u_{ij}},\quad
 j_1(u_{ij})=\frac{\sin u_{ij}-u_{ij}\cos u_{ij}}{u_{ij}^2},\nonumber\\
 j_2(u_{ij})&=\frac{(3-u_{ij}^2)\sin u_{ij}-3u_{ij}\cos u_{ij}}{u_{ij}^3}.
 \label{eq:bessel}
\end{align}
Interchanging $u_{ij}$ and $u_{jk}$ conjugates $K_3$, so the common-receiver kernel is real for equal adjacent arms. If either phase vanishes, Eq.~\eqref{eq:kernel-three-integral} gives $K_3=0$.

For use in the TDI combinations we denote the two evaluations of $K_3$ by
\begin{equation}
 K_{3;ijk}^{\pm}=K_3(\pm u_{ij},u_{jk},\pm\cos\chi_j).
 \label{eq:generator-k3}
\end{equation}
The common-receiver and common-emitter terms can be combined with $K_{3;ijk}^+$, and the successive-link terms with $-D_{ij}K_{3;ijk}^-$. By Eq.~\eqref{eq:pair-symmetries} their respective weights are
\begin{align}
 C_{3;ijk}&=c_{ji}c_{jk}^*+D_{ij}^*D_{jk}\,c_{ij}^*c_{kj},\nonumber\\
 C_{4;ijk}&=c_{ij}c_{jk}^*+D_{ij}^*D_{jk}\,c_{ji}^*c_{kj}.
 \label{eq:coefficients}
\end{align}
Together with $C_{1;ij}$ and $C_{2;ij}$ in Eq.~\eqref{eq:arm-coefficients}, these coefficients account for all four classes of link pairs. Summing once over each arm and each vertex, we obtain
\begin{align}
 R^{+|\times}(f)={}&\sum_{\rm cyc}\Big\{ C_{1;ij}K_1(u_{ij})\nonumber\\
 &+2\operatorname{Re}\!\big[ C_{2;ij}K_2(u_{ij})+C_{3;ijk}K_{3;ijk}^+\nonumber\\
 &\hspace{20mm}-D_{ij}C_{4;ijk}K_{3;ijk}^-\big]\Big\}.
 \label{eq:master}
\end{align}
Here the cyclic sum over the spacecraft labels is
\[
 \sum_{\rm cyc}=\sum_{ijk=123,231,312}.
\]
Equations~\eqref{eq:noise-psd}, \eqref{eq:noise-weights} and~\eqref{eq:master} give the strain PSD in Eq.~\eqref{eq:strain-definition} directly from the six link weights. Only the four sets of coefficients change from one TDI combination to another at a given frequency and geometry.

For equal arms, $u_{12}=u_{23}=u_{31}=u$ and $\cos\chi_j=1/2$ at each vertex. All link pairs in a given class then have the same kernel. Summing their coefficients in Eq.~\eqref{eq:master}, we recover the response for either tensor polarization in Eqs.~(2.30)--(2.33) of Ref.~\cite{Zhang:eq},
\[
 R^{+|\times}=C_1I_1+C_2I_2+C_3I_3+C_4I_4+C_5I_5 .
\]
Here $I_r$ and $C_r$ denote the five real integrals and coefficients of that work. Their relation to the three kernels and four classes of coefficients is
\begin{align*}
 I_1&=K_1(u), & C_1&=\textstyle\sum_{\rm cyc} C_{1;ij},\\
 I_2&=2K_2(u), & C_2&=\textstyle\sum_{\rm cyc}\operatorname{Re} C_{2;ij},\\
 I_3&=-2\operatorname{Re}(e^{-iu}K_{3;ijk}^-), & C_3&=\textstyle\sum_{\rm cyc}\operatorname{Re} C_{4;ijk},\\
 I_4&=2\operatorname{Im}(e^{-iu}K_{3;ijk}^-), & C_4&=\textstyle\sum_{\rm cyc}\operatorname{Im} C_{4;ijk},\\
 I_5&=2K_{3;ijk}^+, & C_5&=\textstyle\sum_{\rm cyc}\operatorname{Re} C_{3;ijk}.
\end{align*}
Each pair of distinct links contributes together with its conjugate, giving the factor of two. The common-endpoint kernel $K_{3;ijk}^+$ is real for equal arms. For successive links the cross-response $-e^{-iu}K_{3;ijk}^-$ is generally complex, so this class gives two terms, $C_3I_3+C_4I_4$.

\begin{figure}[!tbp]
\centering
\includegraphics[width=\columnwidth,height=.76\textheight,keepaspectratio]{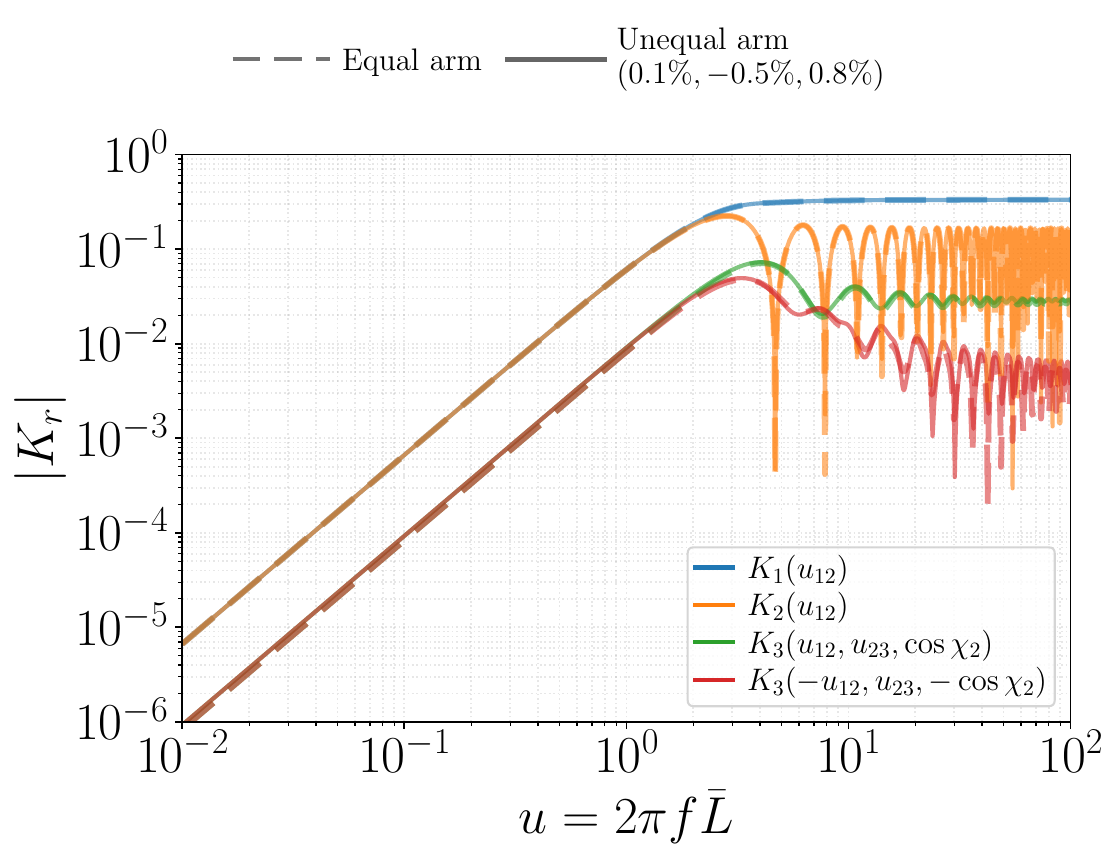}
\caption{Magnitudes of the exact response kernels in Eqs.~\eqref{eq:kernel-one}, \eqref{eq:kernel-two} and~\eqref{eq:kernel-three} for $ijk=123$. The dashed curves use equal arms. The solid curves use $(L_{12},L_{23},L_{31})=(1.001,0.995,1.008)\bar L$.}
\label{fig:basis}
\end{figure}

\begin{table*}[t]
\centering\small
\caption{Low- and high-frequency limits of the three response kernels at fixed arm-length ratios. The last row applies to both choices of signs in Eq.~\eqref{eq:generator-k3}.}
\label{tab:integral-limits}
\renewcommand{\arraystretch}{1.55}
\begin{tabular}{@{}lll@{}}
\tdiTableTop
Kernel & LF, \(\omega\bar L\ll1\) & HF, \(\omega\bar L\gg1\)\\
\tdiTableHead
\(K_1(u_{ij})\) & \(u_{ij}^2/15+O(f^4)\) & \(1/3+O(f^{-2})\)\\\tdiTableRow
\(K_2(u_{ij})\) & \(u_{ij}^2/15+O(f^4)\) & \(-\cos u_{ij}/6+O(f^{-2})\)\\\tdiTableRow
\(K_3(u_{ij},u_{jk},\cos\chi_j)\) &
\(\tfrac{u_{ij}u_{jk}}{30}(3\cos^2\chi_j-1)e^{-i(u_{ij}-u_{jk})/2}+O(f^4)\) &
\(\tfrac{3+\cos\chi_j}{24}
 +\tfrac{1-\cos\chi_j}{4}\ln\!\big(\tfrac{1-\cos\chi_j}{2}\big)+O(f^{-1})\)\\
\tdiTableBottom
\end{tabular}
\end{table*}
Table~\ref{tab:integral-limits} gives the two frequency limits and Fig.~\ref{fig:basis} compares the magnitudes of the exact kernels. At low frequencies $K_1\simeq K_2\simeq u_{ij}^2/15$. For adjacent arms the leading terms are
\[
 K_{3;ijk}^+\simeq-K_{3;ijk}^-\simeq
 \frac{u_{ij}u_{jk}}{30}(3\cos^2\chi_j-1).
\]
The factor $-D_{ij}$ tends to $-1$, so successive links and links with a common receiver have the same cross-response to order $f^2$. At high frequencies $K_1\to1/3$, $K_2\simeq-\cos u_{ij}/6$ and the limits of $K_{3;ijk}^\pm$ depend only on $\chi_j$.

\subsection{Auto- and cross-spectra of the four generators}
\label{sec:generators}

To form the fixed channels we need the cross-spectra between TDI combinations. With reciprocal delays, both generations can be expressed in terms of four first-generation TDI generators~\cite{Dhurandhar:2001tct,Tinto:2020fcc}.

\begin{figure}[!tbp]
 \centering
 \includegraphics[width=\columnwidth]{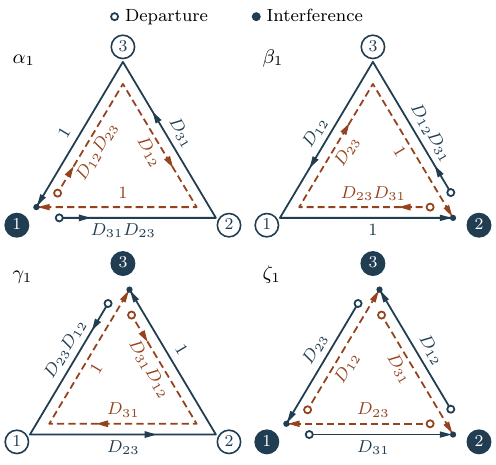}
 \caption{Light paths of the four first-generation TDI generators. In $\alpha_1,\beta_1,\gamma_1$ the two beams interfere at $\mathrm{SC}_1,\mathrm{SC}_2,\mathrm{SC}_3$, respectively. In $\zeta_1$ the two incoming beams are compared at each spacecraft. The starting points are offset for clarity. Solid and dashed lines give the positive and negative terms. The labels give the delay factors, with $1$ denoting no delay.}
 \label{fig:paths}
\end{figure}

Figure~\ref{fig:paths} shows the light paths of these generators. In $\alpha_1$ two beams leave $\mathrm{SC}_1$, travel around the triangle in opposite directions and return to $\mathrm{SC}_1$. The measured difference in the frequency domain is
\begin{align}
 \alpha_1={}&y_{13}+D_{31}y_{32}+D_{31}D_{23}y_{21}\nonumber\\
 &-y_{12}-D_{12}y_{23}-D_{12}D_{23}y_{31}.
 \label{eq:alpha-links}
\end{align}
Here and below we omit the tildes on the one-way measurements and the TDI combinations in the frequency domain. Cycling the spacecraft labels $1\to2\to3\to1$ gives $\beta_1$ and then $\gamma_1$. In the symmetric Sagnac combination $\zeta_1$, the difference of the two measurements at each spacecraft is delayed by the light-travel time along the opposite arm,
\begin{align}
 \zeta_1={}&D_{23}(y_{13}-y_{12})+D_{31}(y_{21}-y_{23})\nonumber\\
 &+D_{12}(y_{32}-y_{31}).
 \label{eq:zeta-links}
\end{align}

The combination $\zeta_1$ is invariant under the cyclic permutation. For two generators $I$ and $J$ with link weights $c_{ij}^I$ and $c_{ij}^J$, the generalization of Eq.~\eqref{eq:link-pair-sum} is
\begin{equation}
 R_{IJ}^{+|\times}=\sum_{i\ne j}\sum_{k\ne l}
 c_{ij}^{I}c_{kl}^{J*}I_{ij,kl}^{+|\times}.
 \label{eq:two-channel-cross}
\end{equation}
Replacing $I_{ij,kl}^{+|\times}$ by the link noise spectra of Sec.~\ref{sec:sec-noise} gives the noise cross-spectrum $P_{n,IJ}$. In both spectra we conjugate the second factor.

Although the individual link weights are complex, reversing a link in any of the four generators introduces the same phase for a complete circuit of the triangle,
\begin{equation}
 \sigma=u_{12}+u_{23}+u_{31}
        =\omega(L_{12}+L_{23}+L_{31}).
 \label{eq:triangle-phase}
\end{equation}
Indeed, for reciprocal arms Eqs.~\eqref{eq:alpha-links} and~\eqref{eq:zeta-links} give
\begin{equation}
 D_{ij}c_{ji}^{I}=-e^{-i\sigma}c_{ij}^{I*},
 \qquad I=\alpha_1,\beta_1,\gamma_1,\zeta_1 .
 \label{eq:generator-reverse}
\end{equation}
Reversing both links in Eq.~\eqref{eq:two-channel-cross} cancels the two circuit phases. By Eq.~\eqref{eq:pair-symmetries} the reversed term is the complex conjugate of the original term. The link noise spectra have the same symmetry. The two generator matrices are therefore real and symmetric. In the order $\alpha_1,\beta_1,\gamma_1,\zeta_1$ their entries are
\begin{equation}
 (\mathbf R_{\rm gen}^{+|\times})_{IJ}=R_{IJ}^{+|\times},\qquad
 (\mathbf P_{n,\rm gen})_{IJ}=P_{n,IJ}.
 \label{eq:generator-matrices}
\end{equation}
We write $R_I^{+|\times}$ and $P_{n,I}$ for the diagonal entries. Table~\ref{tab:generator-pairs} lists four representative entries for each matrix. For example, cycling the spacecraft labels in $R_{\alpha_1\beta_1}^{+|\times}$ gives $R_{\beta_1\gamma_1}^{+|\times}$ and then $R_{\gamma_1\alpha_1}^{+|\times}$. We also cycle the arm lengths and angles, so the three values generally differ for unequal arms.
\begin{table}[!htbp]
 \centering
 \caption{Representative auto- and cross-spectra of the four generators. The last column gives the pairs obtained by cycling the spacecraft labels.}
 \label{tab:generator-pairs}
 \small
 \setlength{\tabcolsep}{3pt}
 \begin{tabular*}{\columnwidth}{@{\extracolsep{\fill}}lll@{}}
 \tdiTableTop
 GW response & Noise spectrum & Cyclic pairs\\
 \tdiTableHead
 $R_{\alpha_1}^{+|\times}$ \eqref{eq:alpha-response} & $P_{n,\alpha_1}$ \eqref{eq:alpha-noise} & $\beta_1\beta_1,\ \gamma_1\gamma_1$\\
 $R_{\zeta_1}^{+|\times}$ \eqref{eq:zeta-response} & $P_{n,\zeta_1}$ \eqref{eq:zeta-noise} & $\zeta_1\zeta_1$\\
 \tdiTableRow
 $R_{\alpha_1\beta_1}^{+|\times}$ \eqref{eq:ab-response} & $P_{n,\alpha_1\beta_1}$ \eqref{eq:ab-noise} & $\beta_1\gamma_1,\ \gamma_1\alpha_1$\\
 $R_{\alpha_1\zeta_1}^{+|\times}$ \eqref{eq:az-response} & $P_{n,\alpha_1\zeta_1}$ \eqref{eq:az-noise} & $\beta_1\zeta_1,\ \gamma_1\zeta_1$\\
 \tdiTableBottom
 \end{tabular*}
\end{table}

Substituting the coefficients in \ref{sec:generator-coefficients} into Eq.~\eqref{eq:master}, we obtain the auto-responses of $\alpha_1$ and $\zeta_1$,
\begin{align}
 &R_{\alpha_1}^{+|\times}=2\big[K_1(u_{12})+K_1(u_{23})+K_1(u_{31})\big]\nonumber\\
 &\quad-2\cos(u_{23}+u_{31})K_2(u_{12})\nonumber\\
 &\quad-2\cos(u_{12}-u_{31})K_2(u_{23})\nonumber\\
 &\quad-2\cos(u_{12}+u_{23})K_2(u_{31})\nonumber\\
 &\quad-4\operatorname{Re}\big[D_{12}^*D_{23}D_{31}K_{3;123}^{+}
              +D_{12}^*D_{23}^*D_{31}K_{3;231}^{+}\nonumber\\
 &\qquad+K_{3;312}^{+}+K_{3;123}^{-}+K_{3;231}^{-}
              +e^{-i\sigma}K_{3;312}^{-}\big],
 \label{eq:alpha-response}\displaybreak[1]\\
 &R_{\zeta_1}^{+|\times}=2\big[K_1(u_{12})+K_1(u_{23})+K_1(u_{31})\big]\nonumber\\
 &\quad-2\cos(u_{23}-u_{31})K_2(u_{12})\nonumber\\
 &\quad-2\cos(u_{31}-u_{12})K_2(u_{23})\nonumber\\
 &\quad-2\cos(u_{12}-u_{23})K_2(u_{31})\nonumber\\
 &\quad-4\operatorname{Re}\big[K_{3;123}^{+}+K_{3;231}^{+}+K_{3;312}^{+}\nonumber\\
 &\qquad+D_{12}D_{23}D_{31}^*K_{3;123}^{-}
        +D_{23}D_{31}D_{12}^*K_{3;231}^{-}\nonumber\\
 &\qquad+D_{31}D_{12}D_{23}^*K_{3;312}^{-}\big].
 \label{eq:zeta-response}
\end{align}
Equations~\eqref{eq:noise-psd} and~\eqref{eq:noise-weights} give their noise PSDs,
\begin{align}
 P_{n,\alpha_1}={}&6S_y^{\rm op}+4S_y^{\rm pm}\big[3-\cos\sigma\nonumber\\
 &\qquad-2\cos u_{23}\cos(u_{12}-u_{31})\big],
 \label{eq:alpha-noise}\displaybreak[1]\\
 P_{n,\zeta_1}={}&6S_y^{\rm op}+4S_y^{\rm pm}\big[3-\cos(\sigma-2u_{12})\nonumber\\
 &-\cos(\sigma-2u_{23})-\cos(\sigma-2u_{31})\big].
 \label{eq:zeta-noise}
\end{align}
The other two entries describe the interference of $\alpha_1$ with $\beta_1$ and with $\zeta_1$. From Eq.~\eqref{eq:two-channel-cross} we obtain
\begin{align}
 &R_{\alpha_1\beta_1}^{+|\times}=2\cos(u_{23}+u_{31})K_1(u_{12})\nonumber\\
 &\quad+2\cos u_{12}\big[K_1(u_{23})+K_1(u_{31})\big]-2K_2(u_{12})\nonumber\\
 &\quad-2\cos u_{31}K_2(u_{23})-2\cos u_{23}K_2(u_{31})\nonumber\\
 &\quad-2\operatorname{Re}\big[(D_{12}^*+D_{23}D_{31})K_{3;123}^{+}\nonumber\\
 &\qquad+(D_{12}+D_{23}^*D_{31}^*)K_{3;312}^{+}\nonumber\\
 &\qquad+(D_{12}+D_{23}D_{31})(K_{3;123}^{-}+K_{3;312}^{-})\nonumber\\
 &\qquad+2D_{23}^*D_{31}K_{3;231}^{+}+2\cos u_{12}K_{3;231}^{-}\big],
 \label{eq:ab-response}\displaybreak[1]\\
 &R_{\alpha_1\zeta_1}^{+|\times}=2\cos(u_{12}-u_{31})K_1(u_{23})\nonumber\\
 &\quad+2\cos u_{23}\big[K_1(u_{12})+K_1(u_{31})\big]-2K_2(u_{23})\nonumber\\
 &\quad-2\cos u_{31}K_2(u_{12})-2\cos u_{12}K_2(u_{31})\nonumber\\
 &\quad-2\operatorname{Re}\big[(D_{23}+D_{12}^*D_{31})(K_{3;123}^{+}+K_{3;231}^{-})\nonumber\\
 &\qquad+(D_{23}^*+D_{12}^*D_{31})K_{3;231}^{+}\nonumber\\
 &\qquad+(D_{23}+D_{12}D_{31}^*)K_{3;123}^{-}\nonumber\\
 &\qquad+2\cos u_{23}K_{3;312}^{+}+2D_{12}D_{31}K_{3;312}^{-}\big].
 \label{eq:az-response}
\end{align}
The noise cross-spectra of the same pairs are
\begin{align}
 &P_{n,\alpha_1\beta_1}
 =\big[4\cos u_{12}+2\cos(u_{23}+u_{31})\big]S_y^{\rm op}\nonumber\\
 &\qquad+4\big[\cos u_{12}-\cos(u_{23}-u_{31})\big]S_y^{\rm pm},
 \label{eq:ab-noise}\displaybreak[1]\\
 &P_{n,\alpha_1\zeta_1}
 =\big[4\cos u_{23}+2\cos(u_{12}-u_{31})\big]S_y^{\rm op}\nonumber\\
 &\qquad+4\big[\cos u_{23}-\cos(u_{12}+u_{31})\big]S_y^{\rm pm}.
 \label{eq:az-noise}
\end{align}

These eight spectra and their cyclic permutations suffice for both generations. We use $I,J$ for the generators and $a$ for any laser-noise-free TDI combination considered here. Its GW signal in Eq.~\eqref{eq:channel-frequency} is specified by the row of complex weights $\boldsymbol w_a$,
\begin{align}
 \widetilde s_a(f)&=\boldsymbol w_a(\alpha_1,\beta_1,\gamma_1,\zeta_1)^T\nonumber\\
 &=w_{a,\alpha_1}\alpha_1+w_{a,\beta_1}\beta_1
   +w_{a,\gamma_1}\gamma_1+w_{a,\zeta_1}\zeta_1 .
 \label{eq:generator-row}
\end{align}
Averaging the signal power as in Eqs.~\eqref{eq:signal-power-average} and~\eqref{eq:single-pol-average}, we obtain
\begin{align}
 \big\langle|\widetilde s_a(f)|^2\big\rangle
 &=\boldsymbol w_a\mathbf R_{\rm gen}^{+|\times}\boldsymbol w_a^\dagger\nonumber\\
 &\quad{}\times\big(|\widetilde h_+(f)|^2+|\widetilde h_\times(f)|^2\big).
 \label{eq:generator-power}
\end{align}
Applying the same weights to the secondary noise gives the following expressions for the averaged response, noise PSD and strain PSD,
\begin{align}
 R_a^{+|\times}&=\boldsymbol w_a\mathbf R_{\rm gen}^{+|\times}\boldsymbol w_a^\dagger,\nonumber\\
 P_{n,a}&=\boldsymbol w_a\mathbf P_{n,\rm gen}\boldsymbol w_a^\dagger,\nonumber\\
 S_{n,a}^{+|\times}&=\frac{P_{n,a}}{R_a^{+|\times}}.
 \label{eq:generator-spectra}
\end{align}

\subsection{The fixed \texorpdfstring{$\mathcal{A},\mathcal{E},\mathcal{T}$}{A, E, T} channels and the optimal strain sensitivity}
Cycling the spacecraft labels in the TDI combination $a$ gives $b$ and then $c$. To form the channels of this triplet $(a,b,c)$, we need the cross-spectra between its members. For example,
\begin{align}
 R_{ab}^{+|\times}&=\boldsymbol w_a\mathbf R_{\rm gen}^{+|\times}\boldsymbol w_b^\dagger,\nonumber\\
 P_{n,ab}&=\boldsymbol w_a\mathbf P_{n,\rm gen}\boldsymbol w_b^\dagger .
 \label{eq:triplet-cross}
\end{align}
These cross-spectra can be complex because the weights retain the relative phases of the two combinations.

For each equal-arm triplet, cyclic symmetry gives
\[
 P_{n,a}=P_{n,b}=P_{n,c},\qquad
 P_{n,ab}=P_{n,bc}=P_{n,ca}.
\]
The responses have the same symmetry. The reversed pair has $P_{n,ba}=P_{n,ab}^*$. If the common cross-spectrum is real, the fixed orthogonal transformation $\mathbf O$ diagonalizes the noise matrix~\cite{Prince:2002hp,Zhang:eq}. We use this transformation for all triplets and arm lengths. With $\boldsymbol w_a,\boldsymbol w_b,\boldsymbol w_c$ as the rows of $\mathbf W_{abc}$, we obtain
\begin{align}
 \begin{pmatrix}\mathcal A\\ \mathcal E\\ \mathcal T\end{pmatrix}
 &=\mathbf O\begin{pmatrix}a\\b\\c\end{pmatrix},\quad
 \mathbf O=\begin{pmatrix}-1/\sqrt2&0&1/\sqrt2\\
                  1/\sqrt6&-2/\sqrt6&1/\sqrt6\\
                  1/\sqrt3&1/\sqrt3&1/\sqrt3\end{pmatrix},\nonumber\\
\begin{pmatrix}\boldsymbol w_{\mathcal A}\\\boldsymbol w_{\mathcal E}\\\boldsymbol w_{\mathcal T}\end{pmatrix}
 &=\mathbf O\mathbf W_{abc}
 =\mathbf O\begin{pmatrix}\boldsymbol w_a\\\boldsymbol w_b\\\boldsymbol w_c\end{pmatrix}.
 \label{eq:fixed-basis}
\end{align}
The $\mathcal A$ and $\mathcal E$ channels measure differences among the three combinations, while $\mathcal T$ measures their sum. Applying Eq.~\eqref{eq:triplet-cross} to the three rows of $\mathbf O\mathbf W_{abc}$ gives the response and noise matrices
\begin{align}
 \mathbf R^{+|\times}&=(\mathbf O\mathbf W_{abc})\mathbf R_{\rm gen}^{+|\times}
                 (\mathbf O\mathbf W_{abc})^\dagger,\nonumber\\
 \mathbf P_n&=(\mathbf O\mathbf W_{abc})\mathbf P_{n,\rm gen}
                 (\mathbf O\mathbf W_{abc})^\dagger.
 \label{eq:fixed-cross-spectra}
\end{align}
The diagonal entries determine the individual strain PSDs,
\begin{equation}
 S_{n,\mathcal A}^{+|\times}=\frac{P_{n,\mathcal A}}{R_{\mathcal A}^{+|\times}},\;
 S_{n,\mathcal E}^{+|\times}=\frac{P_{n,\mathcal E}}{R_{\mathcal E}^{+|\times}},\;
 S_{n,\mathcal T}^{+|\times}=\frac{P_{n,\mathcal T}}{R_{\mathcal T}^{+|\times}}.
 \label{eq:fixed-psd}
\end{equation}

The fixed channels generally have correlated noises for unequal arms. To obtain the optimal strain sensitivity we diagonalize $\mathbf P_n$ at each frequency and apply the same transformation to $\mathbf R^{+|\times}$. In this basis the noises are uncorrelated and the squared signal-to-noise ratios add. Writing this sum as a trace gives~\cite{Prince:2002hp}
\begin{equation}
 \frac{1}{S_{n,\mathrm{opt}}^{+|\times}}
 =\operatorname{Tr}\!\left(\mathbf P_n^{-1}\mathbf R^{+|\times}\right).
 \label{eq:correlated-network}
\end{equation}
For equal arms cyclic symmetry decouples $\mathcal T$ from both differences. In $\mathcal A$ and $\mathcal E$ the $\zeta_1$ terms cancel and the weights of $\alpha_1,\beta_1,\gamma_1$ sum to zero. The generator matrices have equal diagonal entries and equal real cross-spectra for these three generators. On their difference subspace each matrix is therefore proportional to the identity. Applying the same weights to both matrices gives
\begin{equation}
 S_{n,\mathcal A,\rm eq}^{+|\times}=S_{n,\mathcal E,\rm eq}^{+|\times}
 =\left.\frac{P_{n,\alpha_1}-P_{n,\alpha_1\beta_1}}
 {R_{\alpha_1}^{+|\times}-R_{\alpha_1\beta_1}^{+|\times}}\right|_{\rm eq}.
 \label{eq:equal-differences}
\end{equation}
The $\mathcal A,\mathcal E$ blocks of $\mathbf R^{+|\times}$ and $\mathbf P_n$ remain proportional even for complex cross-spectra. For any three linearly independent cyclic combinations with equal arms, Eq.~\eqref{eq:correlated-network} thus gives~\cite{Prince:2002hp,Zhang:eq}
\begin{align}
 \frac{1}{S_{n,\mathrm{opt},\rm eq}^{+|\times}}
 &=\frac{1}{S_{n,\mathcal A,\rm eq}^{+|\times}}
 +\frac{1}{S_{n,\mathcal E,\rm eq}^{+|\times}}
 +\frac{1}{S_{n,\mathcal T,\rm eq}^{+|\times}}\nonumber\\
 &=\frac{2}{S_{n,\mathcal A,\rm eq}^{+|\times}}
 +\frac{1}{S_{n,\mathcal T,\rm eq}^{+|\times}} .
 \label{eq:network-sensitivity}
\end{align}

The equal-arm symmetric Sagnac combinations coincide, so only $\mathcal T$ contributes.

For arbitrary arm lengths the trace in Eq.~\eqref{eq:correlated-network} is invariant under an invertible change of the three combinations. Thus we can evaluate it using any three independent generators. At a generic frequency the fourth depends on the other three, since Eqs.~\eqref{eq:alpha-links} and~\eqref{eq:zeta-links} give
\begin{align}
 (1-e^{-i\sigma})\zeta_1
 &=(D_{23}-D_{12}D_{31})\alpha_1\nonumber\\
 &\quad+(D_{31}-D_{23}D_{12})\beta_1\nonumber\\
 &\quad+(D_{12}-D_{31}D_{23})\gamma_1 .
 \label{eq:generator-dependence}
\end{align}
Thus any triplet spanning the same three independent generators has the same optimal strain sensitivity. For example, when $(I,J,K)=(\alpha_1,\beta_1,\gamma_1)$ are independent, their noise matrix $\mathbf P_{n,(I,J,K)}$ is the leading $3\times3$ block of $\mathbf P_{n,\rm gen}$. Expanding the trace for these real symmetric matrices, with the cyclic sum now taken over $(I,J,K)$, gives
\begin{align}
 &\det\mathbf P_{n,(I,J,K)}
 =P_{n,I}P_{n,J}P_{n,K}+2P_{n,IJ}P_{n,JK}P_{n,KI}\nonumber\\
 &\qquad{}-\sum_{\rm cyc}P_{n,I}P_{n,JK}^2,\nonumber\\
 &\frac{1}{S_{n,\mathrm{opt}}^{+|\times}}
 =\frac{1}{\det\mathbf P_{n,(I,J,K)}}\sum_{\rm cyc}\Big[
 (P_{n,J}P_{n,K}-P_{n,JK}^2)R_I^{+|\times}\nonumber\\
 &\qquad+2(P_{n,JK}P_{n,KI}-P_{n,K}P_{n,IJ})R_{IJ}^{+|\times}\Big].
 \label{eq:generator-optimal}
\end{align}
If the chosen generators are dependent, we replace one by $\zeta_1$ whenever this gives an independent triplet. If the measured combinations span fewer than three independent channels, we restrict Eq.~\eqref{eq:correlated-network} to that subspace. At isolated transfer zeros we take the continuous limit when it exists.

\subsection{Arm-length perturbations}\label{sec:perturbation}
A small change in an arm length affects both the GW response and the secondary noise. To see which changes survive in their ratio, we expand about the design light-travel time $\bar L$ at fixed frequency $f$. We write
\begin{equation}
 L_{ij}=\bar L(1+\epsilon_{ij}),\quad
 u=2\pi f\bar L,\quad
 \epsilon=\max_{ij}|\epsilon_{ij}|.
 \label{eq:design-phase}
\end{equation}
At fixed $f$ the three phases are $u_{ij}=u(1+\epsilon_{ij})$. For nonzero equal-arm spectra~\cite{Zhang:eq}, Eq.~\eqref{eq:strain-definition} gives the first-order fractional change in the strain PSD,
\begin{equation}
 \begin{aligned}
 \delta\ln S_n^{+|\times}&=\delta\ln P_n-\delta\ln R^{+|\times}\\
 &=u\sum_{\rm cyc}\epsilon_{ij}
 \left.\frac{\partial}{\partial u_{ij}}\ln\frac{P_n}{R^{+|\times}}\right|_{\rm eq}.
 \end{aligned}
 \label{eq:strain-variation}
\end{equation}
We vary one $u_{ij}$ at a time, including the change of the angles in Eq.~\eqref{eq:tdi-angle}, and then set $u_{12}=u_{23}=u_{31}=u$. The single-link noise PSDs remain fixed. Common fractional changes cancel.

At low frequencies (LF, $u\ll1$) we retain the leading proof-mass noise and at high frequencies (HF, $1\ll u\ll1/\epsilon$) the leading optical-path noise. The upper bound on $u$ keeps the phase shifts small. Away from transfer zeros the omitted first-order terms are $O(u^2\epsilon)$ in the LF limit and $O(\epsilon)$ in the HF limit. When the equal-arm response is strongly suppressed, terms of second order in the arm differences can dominate at low frequencies. We examine this case explicitly below.

Two delay factors recur in the second-generation combinations. The delays for one and two circuits of the triangle give $\Lambda$ in all families except Michelson. The two round trips from $\mathrm{SC}_i$ along the adjacent arms give $M_i$. For $ijk=123,231,312$ they are
\begin{align}
 \Lambda&=(1-e^{-i\sigma})(1-e^{-2i\sigma}),\nonumber\\
 M_i&=1-D_{ij}^2D_{ki}^2.
 \label{eq:delay-factors}
\end{align}
When a factor multiplies an entire combination, its squared modulus multiplies both the response and the noise PSD,
\begin{align}
 |\Lambda|^2&=16\sin^2(\sigma/2)\sin^2\sigma,\nonumber\\
 |M_i|^2&=4\sin^2(u_{ij}+u_{ki}).
 \label{eq:delay-powers}
\end{align}
Taking their first-order variations at equal arms gives
\begin{align}
 \delta\ln|\Lambda|^2&=u\big[\cot(3u/2)+2\cot(3u)\big]
              \sum_{\rm cyc}\epsilon_{ij},\nonumber\\
 \delta\ln|M_i|^2&=2u(\epsilon_{ij}+\epsilon_{ki})\cot(2u).
 \label{eq:perimeter-filter}
\end{align}
The factor $\Lambda$ is the same at all vertices, whereas $M_i$ depends on which pair of arms is used. This distinction determines whether the factor can be taken outside a sum of three TDI combinations. In the HF expressions below we use Eq.~\eqref{eq:perimeter-filter} and give numerical coefficients to at most three significant figures.

\section{Responses and sensitivities of TDI combinations}
\label{sec:applications}
We now apply the preceding results to six families of TDI combinations. We use $g=1,2$ for the first and second generations, respectively. For each family we first give the combinations in the frequency domain and calculate their strain PSDs. We then form the fixed $\mathcal A_g,\mathcal E_g,\mathcal T_g$ channels and examine the effects of arm-length differences on the second generation.

There are two equivalent ways to calculate the spectra. For a single combination we can use the four coefficients $C_1$--$C_4$ in Eqs.~\eqref{eq:noise-weights} and~\eqref{eq:master}. We give the Michelson coefficients below and those of the other families and the fixed channels in \ref{sec:generator-coefficients}. For the cross-spectra needed to form several channels it is convenient to use the generator weights in Eq.~\eqref{eq:triplet-cross}.

In the Monitor, Beacon and symmetric Sagnac families the second-generation combinations contain an additional Sagnac term. Its weight is proportional to the difference of two delays that coincide for equal arms,
\begin{equation}
 \Delta_i=D_{ij}(D_{ki}-D_{jk}),\quad
 |\Delta_i|^2=4\sin^2\!\big(\tfrac{u_{ki}-u_{jk}}{2}\big).
 \label{eq:shape-delays}
\end{equation}
Table~\ref{tab:weights} gives the weights of the four generators for both generations. It shows which combinations differ from their first-generation counterparts by an overall factor and which contain the additional term proportional to $\Delta_i$.

\begin{table*}[!t]
\centering\small
\caption{Generator weights of the six TDI families. For the second generation, multiply the four weights by the factor in the middle column. To obtain the other two combinations in each triplet, cycle the spacecraft labels $1\to2\to3\to1$ in the delays and vertex indices and cycle $\alpha_1\to\beta_1\to\gamma_1\to\alpha_1$ in the column headings. The generator $\zeta_1$ is unchanged.}
\label{tab:weights}
\setlength{\tabcolsep}{5pt}
\renewcommand{\arraystretch}{1.17}
\begin{tabular*}{\textwidth}{@{\extracolsep{\fill}}lccccccccc@{}}
\tdiTableTop
 & \multicolumn{4}{c}{First generation} & \multicolumn{5}{c}{Second generation}\\
\cline{2-5}\cline{6-10}
TDI combination & $\alpha_1$ & $\beta_1$ & $\gamma_1$ & $\zeta_1$ & Factor & $\alpha_1$ & $\beta_1$ & $\gamma_1$ & $\zeta_1$\\
\tdiTableHead
$X_g$ & $1$ & $-D_{12}$ & $-D_{31}$ & $D_{12}D_{31}$ & $M_1$ & $1$ & $-D_{12}$ & $-D_{31}$ & $D_{12}D_{31}$\\
$\alpha_g$ & $1$ & $0$ & $0$ & $0$ & $\Lambda$ & $1$ & $0$ & $0$ & $0$\\
$E_g$ & $1$ & $0$ & $0$ & $-D_{23}$ & $\Lambda M_1$ & $1-D_{23}\Delta_1$ & $0$ & $0$ & $-D_{23}$\\
$P_g$ & $-D_{23}$ & $0$ & $0$ & $1$ & $\Lambda M_1$ & $\Delta_1-D_{23}$ & $0$ & $0$ & $1$\\
$U_g$ & $0$ & $-1$ & $D_{23}$ & $0$ & $\Lambda$ & $0$ & $-1$ & $D_{23}$ & $0$\\
$\zeta_1,\ \zeta_2^{(1)}$ & $0$ & $0$ & $0$ & $1$ & $\Lambda M_1$ & $\Delta_1$ & $0$ & $0$ & $1$\\
\tdiTableBottom
\end{tabular*}
\end{table*}

To test the equal-arm approximation we use the same fractional arm-length changes for LISA, Taiji and TianQin,
\begin{equation}
 (\epsilon_{12},\epsilon_{23},\epsilon_{31})=(+0.1\%,-0.5\%,+0.8\%).
 \label{eq:example-shapes}
\end{equation}
To compare a frequency-dependent quantity $\mathcal Q(f)$ with a reference $\mathcal Q_{\rm ref}(f)$ over a band $[f_a,f_b]$, we use the normalized root-mean-square error (NRMSE),
\begin{equation}
 \mathrm{NRMSE}
 =\left[\frac{\displaystyle\int_{f_a}^{f_b}
                  [\mathcal Q(f)-\mathcal Q_{\rm ref}(f)]^2\,df/f}
             {\displaystyle\int_{f_a}^{f_b}\mathcal Q_{\rm ref}^2(f)\,df/f}\right]^{1/2}.
 \label{eq:nrmse}
\end{equation}
The measure $df/f$ gives each decade the same weight. In Secs.~\ref{sec:applications} and~\ref{sec:noise} we take $\mathcal Q=S_n^{+|\times}$ and $\mathcal Q_{\rm ref}=S_{n,\rm eq}^{+|\times}$ for second-generation TDI. We use the full strain PSDs in both the lower band ($10^{-4}$--$0.1\,\mathrm{Hz}$) and the upper band ($0.1$--$1\,\mathrm{Hz}$). The ranges quoted below span the three detectors. These bands are fixed in $f$, whereas the LF and HF limits depend on $u$ and hence on the arm length.

\newcommand{\compactdisplay}{\small\setlength{\abovedisplayskip}{5.5pt plus 2pt minus 2pt}\setlength{\belowdisplayskip}{5.5pt plus 2pt minus 2pt}}
\newcommand{\armcase}[1]{\par\addvspace{.55\baselineskip}\noindent\textit{#1.}\par\nobreak\smallskip}

\subsection{Michelson combinations \texorpdfstring{$(X,Y,Z)$}{(X,Y,Z)}}
\label{sec:michelson}
The Michelson combination $X_g$ compares the two round trips from $\mathrm{SC}_1$ along arms $31$ and $12$. Before taking the difference in $X_1$ we subtract from each round trip a copy delayed by the round-trip time on the other arm. With the phase factors in Eq.~\eqref{eq:spa-delay}, the two generations are related by
\begin{align}
 X_1={}&(1-D_{12}^2)(y_{13}+D_{31}y_{31})\nonumber\\
 &-(1-D_{31}^2)(y_{12}+D_{12}y_{21}),\nonumber\\
X_2={}&M_1 X_1=[1-e^{-2i(u_{31}+u_{12})}]X_1.
 \label{eq:mic-links}
\end{align}
Cycling $1\to2\to3\to1$ gives $Y_g$ at $\mathrm{SC}_2$ and then $Z_g$ at $\mathrm{SC}_3$.

\subsubsection{Sensitivity curves of \texorpdfstring{$X,Y,Z$}{X,Y,Z}}

\armcase{Unequal arms}

Only the four links on arms $31$ and $12$ enter $X_1$. From Eqs.~\eqref{eq:arm-coefficients} and~\eqref{eq:coefficients} the nonzero coefficients are
\begin{align}
 C_{1;31}^{X_1}&=2|1-D_{12}^2|^2,\nonumber\\
 C_{2;31}^{X_1}&=\tfrac12 D_{31}C_{1;31}^{X_1},\nonumber\\
 C_{1;12}^{X_1}&=2|1-D_{31}^2|^2,\nonumber\\
 C_{2;12}^{X_1}&=\tfrac12 D_{12}^*C_{1;12}^{X_1},\nonumber\\
 C_{4;312}^{X_1}&=2(1-D_{12}^2)(D_{31}^*-D_{31}),\nonumber\\
 C_{3;312}^{X_1}&=D_{31}^*C_{4;312}^{X_1}.
 \label{eq:mic-coeff1}
\end{align}
Since $M_1$ multiplies every link in $X_1$, the coefficients for $X_2$ at each arm or vertex are
\begin{equation}
 C_r^{X_2}=|1-D_{31}^2D_{12}^2|^2 C_r^{X_1},
 \qquad r=1,2,3,4 .
 \label{eq:mic-coeff2}
\end{equation}
Substitution into Eq.~\eqref{eq:master} gives the responses of the two Michelson combinations,
\begin{align}
 R^{+|\times}_{X_1}={}&
 8\sin^2 u_{12}\big[K_1(u_{31})+\cos u_{31}\,K_2(u_{31})\big]\nonumber\\
 &+8\sin^2 u_{31}\big[K_1(u_{12})+\cos u_{12}\,K_2(u_{12})\big]\nonumber\\
 &+16\sin u_{31}\sin u_{12}\operatorname{Re}\!\big[
 D_{31}D_{12}K_{3;312}^{-}\nonumber\\
 &\hspace{7em}{}-D_{31}^*D_{12}K_{3;312}^{+}\big],
 \label{eq:mic-x1}
\end{align}
\begin{flalign}
 &R^{+|\times}_{X_2}=4\sin^2(u_{31}+u_{12})\,R^{+|\times}_{X_1}.
 &&\label{eq:mic-ratio}
\end{flalign}

The noises on arms $31$ and $12$ are independent. Adding their contributions according to Eq.~\eqref{eq:noise-weights} gives
\begin{flalign}
 &P_{n,X_1}=8\sin^2u_{12}\,[S_y^{\rm op}+2(1+\cos^2u_{31})S_y^{\rm pm}]&&\nonumber\\
 &\quad+8\sin^2u_{31}\,[S_y^{\rm op}+2(1+\cos^2u_{12})S_y^{\rm pm}],&&\nonumber\\
 &P_{n,X_2}=4\sin^2(u_{31}+u_{12})\,P_{n,X_1}.
 &&\label{eq:noise-mich}
\end{flalign}
The same factor $|M_1|^2$ multiplies the response and noise PSD in the second generation. It therefore cancels from the strain PSD,
\begin{equation}
 S_{n,X_2}^{+|\times}=S_{n,X_1}^{+|\times}
 =\frac{P_{n,X_1}}{R_{X_1}^{+|\times}}.
 \label{eq:noise-common}
\end{equation}
This equality extends to a common transfer zero by continuity whenever the limit exists. The same argument applies at the other two vertices.

\armcase{Arm-length perturbations}

For \(X_2\), the LF and HF corrections are
\begin{align}
 \delta\ln R_{X_2}^{+|\times,\mathrm{LF}}&\simeq \tfrac{1}{3}(7\epsilon_{12}+4\epsilon_{23}+7\epsilon_{31}),\nonumber\\
 \delta\ln P_{n,X_2}^{\mathrm{LF}}&\simeq 2(\epsilon_{12}+\epsilon_{31}).
\end{align}
\begingroup\compactdisplay
\begin{align}
 &\delta\ln R_{X_2}^{+|\times,\mathrm{HF}}\simeq u(\epsilon_{12}+\epsilon_{31})(\cot u+2\cot 2u)\nonumber\\
 &\quad{}+\frac{0.627u\sin u\cos u}{1-0.314\cos 2u}(\epsilon_{12}+\epsilon_{31}),\nonumber\\
 &\delta\ln P_{n,X_2}^{\mathrm{HF}}\simeq u(\epsilon_{12}+\epsilon_{31})(\cot u+2\cot 2u).
\end{align}
\endgroup
Cycling the arm indices gives the corrections for $Y_2$ and $Z_2$.

For $X_2,Y_2,Z_2$ the NRMSEs in the lower band are $0.38\%$, $0.91\%$ and $0.21\%$, respectively. In the upper band they are $8.09$--$19.03\%$, $8.02$--$12.73\%$ and $11.31$--$19.98\%$.

For $X_2$ the LF response increases by $1.43\%$ and the noise PSD by $1.80\%$. Equation~\eqref{eq:strain-variation} then gives a $0.37\%$ increase in the strain PSD. In the HF limit the common term proportional to $\cot u+2\cot 2u$ cancels. The remaining term oscillates with $u$, with an amplitude proportional to $u|\epsilon_{12}+\epsilon_{31}|$.

\subsubsection{Sensitivity curves of \texorpdfstring{$\mathcal{A},\mathcal{E},\mathcal{T}$}{A,E,T}}\label{sec:mic-aet}

\armcase{Unequal arms}

To form the fixed channels we also need the interference between round trips from different spacecraft. Expressing the four links in Eq.~\eqref{eq:mic-links} in terms of the generators, we obtain
\begin{equation}
 X_1=\alpha_1-D_{12}\beta_1-D_{31}\gamma_1+D_{12}D_{31}\zeta_1.
 \label{eq:fixed-spectra-michelson}
\end{equation}
Cycling the labels gives $Y_1$ and $Z_1$. Substituting the weights of $X_1$ and $Y_1$ into Eq.~\eqref{eq:triplet-cross} gives
\begin{align}
 &R_{X_1Y_1}^{+|\times}=-D_{12}^*R_{\alpha_1}^{+|\times}-D_{12}R_{\beta_1}^{+|\times}+2R_{\alpha_1\beta_1}^{+|\times}\nonumber\\
 &\quad{}+D_{31}D_{23}^*\big[R_{\gamma_1}^{+|\times}+R_{\zeta_1}^{+|\times}\nonumber\\
 &\quad{}\quad{}-2\cos u_{12}\,R_{\gamma_1\zeta_1}^{+|\times}\big]\nonumber\\
 &\quad{}+(D_{31}D_{12}^*-D_{23}^*)\big[R_{\gamma_1\alpha_1}^{+|\times}-D_{12}R_{\beta_1\gamma_1}^{+|\times}\big]\nonumber\\
 &\quad{}+(D_{12}^*D_{23}^*-D_{31})\big[R_{\alpha_1\zeta_1}^{+|\times}-D_{12}R_{\beta_1\zeta_1}^{+|\times}\big],\nonumber\\
 &P_{n,X_1Y_1}=-D_{12}^*P_{n,\alpha_1}-D_{12}P_{n,\beta_1}+2P_{n,\alpha_1\beta_1}\nonumber\\
 &\quad{}+D_{31}D_{23}^*\big[P_{n,\gamma_1}+P_{n,\zeta_1}\nonumber\\
 &\quad{}\quad{}-2\cos u_{12}\,P_{n,\gamma_1\zeta_1}\big]\nonumber\\
 &\quad{}+(D_{31}D_{12}^*-D_{23}^*)\big[P_{n,\gamma_1\alpha_1}-D_{12}P_{n,\beta_1\gamma_1}\big]\nonumber\\
 &\quad{}+(D_{12}^*D_{23}^*-D_{31})\big[P_{n,\alpha_1\zeta_1}-D_{12}P_{n,\beta_1\zeta_1}\big].
 \label{eq:mic-cross-1}
\end{align}
In the second generation the relative phase of the two round-trip factors enters the cross-spectra,
\begin{align}
 &R_{X_2Y_2}^{+|\times}=M_1M_2^*R_{X_1Y_1}^{+|\times},\nonumber\\
 &P_{n,X_2Y_2}=M_1M_2^*P_{n,X_1Y_1}.
 \label{eq:mic-cross-2}
\end{align}
Cyclic permutations give the $Y_g Z_g$ and $Z_g X_g$ cross-spectra. From Eq.~\eqref{eq:fixed-cross-spectra} we obtain the channel responses and noise PSDs,
\begin{align}
 &R_{\mathcal A_g}^{+|\times}=\tfrac12\big(R_{X_g}^{+|\times}+R_{Z_g}^{+|\times}\big)-\operatorname{Re}R_{Z_gX_g}^{+|\times},\nonumber\\
 &P_{n,\mathcal A_g}=\tfrac12\big(P_{n,X_g}+P_{n,Z_g}\big)-\operatorname{Re}P_{n,Z_gX_g}.
 \label{eq:mic-fixed-a}\displaybreak[1]\\[3pt]
 &R_{\mathcal E_g}^{+|\times}=\tfrac16\big(R_{X_g}^{+|\times}+4R_{Y_g}^{+|\times}+R_{Z_g}^{+|\times}\big)\nonumber\\
 &\quad{}+\tfrac13\operatorname{Re}\big(R_{Z_gX_g}^{+|\times}-2R_{X_gY_g}^{+|\times}-2R_{Y_gZ_g}^{+|\times}\big),\nonumber\\
 &P_{n,\mathcal E_g}=\tfrac16\big(P_{n,X_g}+4P_{n,Y_g}+P_{n,Z_g}\big)\nonumber\\
 &\quad{}+\tfrac13\operatorname{Re}\big(P_{n,Z_gX_g}-2P_{n,X_gY_g}-2P_{n,Y_gZ_g}\big).
 \label{eq:mic-fixed-e}\displaybreak[1]\\[3pt]
 &R_{\mathcal T_g}^{+|\times}=\tfrac13\big(R_{X_g}^{+|\times}+R_{Y_g}^{+|\times}+R_{Z_g}^{+|\times}\big)\nonumber\\
 &\quad{}+\tfrac23\operatorname{Re}\big(R_{X_gY_g}^{+|\times}+R_{Y_gZ_g}^{+|\times}+R_{Z_gX_g}^{+|\times}\big),\nonumber\\
 &P_{n,\mathcal T_g}=\tfrac13\big(P_{n,X_g}+P_{n,Y_g}+P_{n,Z_g}\big)\nonumber\\
 &\quad{}+\tfrac23\operatorname{Re}\big(P_{n,X_gY_g}+P_{n,Y_gZ_g}+P_{n,Z_gX_g}\big).
 \label{eq:mic-fixed-t}
\end{align}
Substitution into Eq.~\eqref{eq:fixed-psd} gives the strain PSDs of the three channels,
\begingroup\compactdisplay
\begin{equation}
 S_{n,\mathcal A_g}^{+|\times}=\frac{P_{n,\mathcal A_g}}{R_{\mathcal A_g}^{+|\times}},\;
 S_{n,\mathcal E_g}^{+|\times}=\frac{P_{n,\mathcal E_g}}{R_{\mathcal E_g}^{+|\times}},\;
 S_{n,\mathcal T_g}^{+|\times}=\frac{P_{n,\mathcal T_g}}{R_{\mathcal T_g}^{+|\times}}.
\end{equation}
\endgroup
A fixed channel contains both $|M_i|^2$ and $M_iM_j^*$ with $i\ne j$. For unequal arms these factors generally differ. The cancellation in Eq.~\eqref{eq:noise-common} then fails, so the fixed channels can have different sensitivities in the two generations.

\armcase{Arm-length perturbations}

For the fixed channels of \((X_2,Y_2,Z_2)\) the LF and HF corrections are
\begin{align}
 \delta\ln R_{\mathcal A_2}^{+|\times,\mathrm{LF}}&\simeq \tfrac{1}{6}(13\epsilon_{12}+13\epsilon_{23}+10\epsilon_{31}),\nonumber\\
 \delta\ln P_{n,\mathcal A_2}^{\mathrm{LF}}&\simeq \tfrac{1}{6}(7\epsilon_{12}+7\epsilon_{23}+10\epsilon_{31}).
\end{align}
\begingroup\compactdisplay
\begin{align}
 &\delta\ln R_{\mathcal A_2}^{+|\times,\mathrm{HF}}\simeq \frac{u}{\sin u\cos u(119+48\cos u-39\cos 2u)}\Big\{\nonumber\\
 &\quad{}(\epsilon_{12}+\epsilon_{23})[21.3+42.7\cos u\nonumber\\
 &\qquad{}+80.9\cos 2u+24\cos 3u-19.5\cos 4u]\nonumber\\
 &\quad{}+\epsilon_{31}[37.4+22.6\cos u+156\cos 2u\nonumber\\
 &\qquad{}+36\cos 3u-39\cos 4u]\Big\},\nonumber\\
 &\delta\ln P_{n,\mathcal A_2}^{\mathrm{HF}}\simeq \frac{u}{\sin u\cos u(16+8\cos u)}\Big\{\nonumber\\
 &\quad{}(\epsilon_{12}+\epsilon_{23})[4+8\cos u+12\cos 2u+4\cos 3u]\nonumber\\
 &\quad{}+\epsilon_{31}[8+2\cos u+24\cos 2u+6\cos 3u]\Big\}.
\end{align}
\endgroup
\begin{align}
 \delta\ln R_{\mathcal E_2}^{+|\times,\mathrm{LF}}&\simeq \tfrac{1}{6}(11\epsilon_{12}+11\epsilon_{23}+14\epsilon_{31}),\nonumber\\
 \delta\ln P_{n,\mathcal E_2}^{\mathrm{LF}}&\simeq \tfrac{1}{2}(3\epsilon_{12}+3\epsilon_{23}+2\epsilon_{31}).
\end{align}
\begingroup\compactdisplay
\begin{align}
 &\delta\ln R_{\mathcal E_2}^{+|\times,\mathrm{HF}}\simeq \frac{u}{\sin u\cos u(19.8+8\cos u-6.5\cos 2u)}\Big\{\nonumber\\
 &\quad{}(\epsilon_{12}+\epsilon_{23})(1+2\cos u)(-11.2\nonumber\\
 &\qquad{}+16.5\cos u+10.8\cos 2u-5.42\cos 3u)\nonumber\\
 &\quad{}+\epsilon_{31}[2.67+8.23\cos u+9.28\cos 2u\nonumber\\
 &\qquad{}+3.33\cos 3u-2.17\cos 4u]\Big\},\nonumber\\
 &\delta\ln P_{n,\mathcal E_2}^{\mathrm{HF}}\simeq \frac{u}{\sin u\cos u(48+24\cos u)}\Big\{\nonumber\\
 &\quad{}(\epsilon_{12}+\epsilon_{23})(1+2\cos u)(-24+44\cos u+16\cos 2u)\nonumber\\
 &\quad{}+\epsilon_{31}[8+30\cos u+24\cos 2u+10\cos 3u]\Big\}.
\end{align}
\endgroup
\begin{align}
 \delta\ln R_{\mathcal T_2}^{+|\times,\mathrm{LF}}&\simeq 4(\epsilon_{12}+\epsilon_{23}+\epsilon_{31}),\nonumber\\
 \delta\ln P_{n,\mathcal T_2}^{\mathrm{LF}}&\simeq \tfrac{8}{3}(\epsilon_{12}+\epsilon_{23}+\epsilon_{31}).
 \label{eq:mic-t2-linear}
\end{align}
\begingroup\compactdisplay
\begin{align}
 &\delta\ln R_{\mathcal T_2}^{+|\times,\mathrm{HF}}\simeq \tfrac23u(\cot u+2\cot 2u)\sum_{\rm cyc}\epsilon_{ij}\nonumber\\
 &\quad{}+\frac{u\cot(u/2)(0.948+1.54\cos u)}{5.16+2.31\cos u}\sum_{\rm cyc}\epsilon_{ij},\nonumber\\
 &\delta\ln P_{n,\mathcal T_2}^{\mathrm{HF}}\simeq \tfrac23u(\cot u+2\cot 2u)\sum_{\rm cyc}\epsilon_{ij}\nonumber\\
 &\quad{}+\frac{u\cot(u/2)}{3}\sum_{\rm cyc}\epsilon_{ij}.
\end{align}
\endgroup
To understand the LF correction to $\mathcal T_2$, we consider separately a uniform change in arm length and a change in the shape of the triangle. At the equal-arm point cyclic symmetry makes the three first derivatives of its response equal. Increasing all three arms by the same fraction changes the leading equal-arm response $2u^{12}/63$~\cite{Zhang:eq} by twelve times that fraction. Each arm therefore contributes a coefficient of four in Eq.~\eqref{eq:mic-t2-linear}. To first order the response thus depends only on the change in the perimeter of the spacecraft triangle. For Eq.~\eqref{eq:example-shapes} this term increases the response by $1.60\%$.

A deformation at fixed perimeter therefore has no linear effect on the averaged response. To see why it can still be important, consider the two opposite links on arm $ij$ in the sum of $X_2,Y_2,Z_2$. For $ijk=123,231,312$ and equal arms, Eqs.~\eqref{eq:mic-links} and~\eqref{eq:fixed-basis} give
\begin{align}
 c_{ij,\rm eq}^{\mathcal T_2}&=-c_{ji,\rm eq}^{\mathcal T_2}\nonumber\\
 &=-\frac{(1-e^{-4iu})(1-e^{-2iu})(1-e^{-iu})}{\sqrt3}.
 \label{eq:t-equal-links}
\end{align}
These weights start at order $u^3$ and have opposite signs. For unequal arms the same two links acquire a term of order $u^2$ with the same sign,
\begin{equation}
 \left.c_{ij}^{\mathcal T_2}\right|_{u^2}=
 \left.c_{ji}^{\mathcal T_2}\right|_{u^2}
 =\frac{4\sigma}{\sqrt3}(u_{ki}-u_{jk}).
 \label{eq:t-shape-links}
\end{equation}
The two directions on an arm have the same leading GW response in Eq.~\eqref{eq:one-link}. Their contributions with the weights in Eq.~\eqref{eq:t-shape-links} therefore add, giving
\begin{align*}
 \left.F^\lambda_{\mathcal T_2}\right|_{u^3}
 &=\frac{4i\sigma}{\sqrt3}\sum_{\rm cyc}
       u_{ij}(u_{jk}-u_{ki})\xi^\lambda_{ij}\\
 &=4i\sqrt3\,u^3\sum_{\rm cyc}
       (\epsilon_{jk}-\epsilon_{ki})\xi^\lambda_{ij,\rm eq}
       +O(u^3\epsilon^2).
\end{align*}
This term vanishes for equal arms. Its leading contribution to the power can be calculated with the equal-arm angular averages $\langle(\xi_{ij}^{\lambda})^2\rangle=4/15$ and $\langle\xi_{ij}^{\lambda}\xi_{jk}^{\lambda}\rangle=-1/30$. Since the three differences $\epsilon_{jk}-\epsilon_{ki}$ sum to zero, we obtain
\begin{align*}
 \left.R^{+|\times}_{\mathcal T_2}\right|_{u^6}
 &=48u^6\left(\frac{4}{15}+\frac{1}{30}\right)
           \sum_{\rm cyc}(\epsilon_{jk}-\epsilon_{ki})^2
           +O(u^6\epsilon^3).
\end{align*}
Retaining the leading power of $u$ at each order in the arm-length perturbations gives
\begin{align}
 R_{\mathcal T_2}^{+|\times,\mathrm{LF}}
 &\simeq \frac{2u^{12}}{63}\Big(1+4\sum_{\rm cyc}\epsilon_{ij}\Big)\nonumber\\
 &\quad+\frac{72}{5}u^6\sum_{\rm cyc}(\epsilon_{jk}-\epsilon_{ki})^2.
 \label{eq:mic-t2-shape-leading}
\end{align}
The ratio of the quadratic term to the equal-arm response grows as $u^{-6}$. The linear expansion in Eq.~\eqref{eq:mic-t2-linear} is thus not uniform as $f$ approaches zero.

The signs of the link weights also determine how the two proof-mass noises enter the sum. For equal arms Eq.~\eqref{eq:noise-weights} gives $W_{\rm pm}=2(1-\cos u)W_{\rm op}$ because the weights in Eq.~\eqref{eq:t-equal-links} are opposite. For the term in Eq.~\eqref{eq:t-shape-links} the signs agree, so the leading proof-mass weight is four times the optical-path weight. Keeping the leading power of $u$ in each weight at each order in the arm variations gives
\begin{align}
 P_{n,\mathcal T_2}^{\rm LF}
 &\simeq128u^6\Big(1+2\sum_{\rm cyc}\epsilon_{ij}\Big)S_y^{\rm op}\nonumber\\
 &\quad+128u^8\Big(1+\tfrac83\sum_{\rm cyc}\epsilon_{ij}\Big)S_y^{\rm pm}\nonumber\\
 &\quad+96u^4(S_y^{\rm op}+4S_y^{\rm pm})
              \sum_{\rm cyc}(\epsilon_{jk}-\epsilon_{ki})^2 .
 \label{eq:mic-t2-noise-shape}
\end{align}
We keep both noise sources here because the equal-arm cancellation suppresses the proof-mass contribution by two additional powers of $u$. For LISA at $1\,\mathrm{mHz}$, Eqs.~\eqref{eq:mic-t2-shape-leading} and~\eqref{eq:mic-t2-noise-shape} give increases by factors of $5.57\times10^6$ in the response and $8.71$ in the noise PSD. The resulting strain sensitivity is about $1/800$ of the equal-arm value.

For $\mathcal A_2,\mathcal E_2,\mathcal T_2$ the NRMSEs in the lower band are $0.43\%$, $0.91\%$ and $100.00\%$, respectively. In the upper band they are $8.55$--$14.82\%$, $12.67$--$19.16\%$ and $47.26$--$95.05\%$.

For LISA and Taiji the upper band starts at $u=5.24$ and $6.29$, respectively. The phase shifts $u\epsilon_{ij}$ change the interference among $X_2,Y_2,Z_2$ and separate the zeros of the three factors $M_i$. For TianQin the upper band starts at $u=0.363$, where the low-frequency enhancement of the $\mathcal T_2$ response is still important.

\subsection{Sagnac combinations \texorpdfstring{$(\alpha,\beta,\gamma)$}{(alpha,beta,gamma)}}
\label{sec:other-families}

Figure~\ref{fig:paths} shows the two counterpropagating beams of each Sagnac combination. They leave and return to $\mathrm{SC}_1$, $\mathrm{SC}_2$ and $\mathrm{SC}_3$ for $\alpha_1$, $\beta_1$ and $\gamma_1$, respectively. A complete circuit has the same light-travel time at all three vertices, even for unequal reciprocal arms.

\subsubsection{Sensitivity curves of \texorpdfstring{$\alpha,\beta,\gamma$}{alpha,beta,gamma}}

\armcase{Unequal arms}

The first-generation combinations are the first three generators. Equations~\eqref{eq:alpha-response} and~\eqref{eq:alpha-noise} give the response and noise PSD of $\alpha_1$.
In the second generation the delays for one and two circuits give the same factor $\Lambda$ in each combination~\cite{Zhang:eq}. We obtain
\begin{align}
 \alpha_2&=\Lambda\alpha_1,\quad \beta_2=\Lambda\beta_1,\quad \gamma_2=\Lambda\gamma_1,\nonumber\\
 C_r^{\alpha_2}&=|\Lambda|^2 C_r^{\alpha_1},\nonumber\\
 R_{\alpha_2}^{+|\times}&=16\sin^2(\sigma/2)\sin^2\sigma\,R_{\alpha_1}^{+|\times},\nonumber\\
 P_{n,\alpha_2}&=16\sin^2(\sigma/2)\sin^2\sigma\,P_{n,\alpha_1},\nonumber\\
 S^{+|\times}_{n,\alpha_2}&=S^{+|\times}_{n,\alpha_1}
 =\frac{P_{n,\alpha_1}}{R^{+|\times}_{\alpha_1}} .
 \label{eq:family-common}
\end{align}
The coefficient relation holds for $r=1,2,3,4$ at every arm or vertex. Cycling the spacecraft labels gives the corresponding spectra of $\beta_g$ and $\gamma_g$.

\armcase{Arm-length perturbations}

For \(\alpha_2\), the LF and HF corrections are
\begin{align}
 \delta\ln R_{\alpha_2}^{+|\times,\mathrm{LF}}&\simeq \tfrac{1}{6}(13\epsilon_{12}+22\epsilon_{23}+13\epsilon_{31}),\nonumber\\
 \delta\ln P_{n,\alpha_2}^{\mathrm{LF}}&\simeq \tfrac{2}{33}(31\epsilon_{12}+37\epsilon_{23}+31\epsilon_{31}).
\end{align}
\begingroup\compactdisplay
\begin{align}
 &\delta\ln R_{\alpha_2}^{+|\times,\mathrm{HF}}\simeq \delta\ln|\Lambda|^2+\frac{u\sin u}{4+1.66\cos u+0.651\cos 3u}\Big\{\nonumber\\
 &\quad{}0.651(\epsilon_{12}+\epsilon_{31})(1+2\cos u)(1-2\cos u)\nonumber\\
 &\quad{}-\epsilon_{23}[2.31+1.3\cos 2u]\Big\},\nonumber\\
 &\delta\ln P_{n,\alpha_2}^{\mathrm{HF}}\simeq \delta\ln|\Lambda|^2.
\end{align}
\endgroup
Cycling the arm indices gives the corrections for $\beta_2$ and $\gamma_2$.

For $\alpha_2,\beta_2,\gamma_2$ the NRMSEs in the lower band are $0.47\%$, $1.00$--$1.01\%$ and $0.20$--$0.21\%$, respectively. In the upper band they are $0.87$--$8.69\%$, $1.77$--$13.49\%$ and $0.75$--$12.19\%$.

For $\alpha_2$ the LF corrections give a $0.45\%$ increase in the strain PSD. In the HF limit the common circuit term $\delta\ln|\Lambda|^2$ cancels from Eq.~\eqref{eq:strain-variation}. The remaining correction is proportional to $u\epsilon\sin u$, with different weights for the three arm-length changes.

\subsubsection{Sensitivity curves of \texorpdfstring{$\mathcal{A},\mathcal{E},\mathcal{T}$}{A,E,T}}

\armcase{Unequal arms}

The cross-spectra of $\alpha_1,\beta_1,\gamma_1$ are real. Inserting Eqs.~\eqref{eq:ab-response} and~\eqref{eq:ab-noise} and their cyclic permutations into Eq.~\eqref{eq:fixed-cross-spectra} gives
\begin{align}
 &R_{\mathcal A_1}^{+|\times}=\tfrac12\big(R_{\alpha_1}^{+|\times}+R_{\gamma_1}^{+|\times}\big)-R_{\gamma_1\alpha_1}^{+|\times},\nonumber\\
 &P_{n,\mathcal A_1}=\tfrac12\big(P_{n,\alpha_1}+P_{n,\gamma_1}\big)-P_{n,\gamma_1\alpha_1}.
 \label{eq:sag-fixed-a}\displaybreak[1]\\[3pt]
 &R_{\mathcal E_1}^{+|\times}=\tfrac16\big(R_{\alpha_1}^{+|\times}+4R_{\beta_1}^{+|\times}+R_{\gamma_1}^{+|\times}\big)\nonumber\\
 &\quad{}+\tfrac13\big(R_{\gamma_1\alpha_1}^{+|\times}-2R_{\alpha_1\beta_1}^{+|\times}-2R_{\beta_1\gamma_1}^{+|\times}\big),\nonumber\\
 &P_{n,\mathcal E_1}=\tfrac16\big(P_{n,\alpha_1}+4P_{n,\beta_1}+P_{n,\gamma_1}\big)\nonumber\\
 &\quad{}+\tfrac13\big(P_{n,\gamma_1\alpha_1}-2P_{n,\alpha_1\beta_1}-2P_{n,\beta_1\gamma_1}\big).
 \label{eq:sag-fixed-e}\displaybreak[1]\\[3pt]
 &R_{\mathcal T_1}^{+|\times}=\tfrac13\big(R_{\alpha_1}^{+|\times}+R_{\beta_1}^{+|\times}+R_{\gamma_1}^{+|\times}\big)\nonumber\\
 &\quad{}+\tfrac23\big(R_{\alpha_1\beta_1}^{+|\times}+R_{\beta_1\gamma_1}^{+|\times}+R_{\gamma_1\alpha_1}^{+|\times}\big),\nonumber\\
 &P_{n,\mathcal T_1}=\tfrac13\big(P_{n,\alpha_1}+P_{n,\beta_1}+P_{n,\gamma_1}\big)\nonumber\\
 &\quad{}+\tfrac23\big(P_{n,\alpha_1\beta_1}+P_{n,\beta_1\gamma_1}+P_{n,\gamma_1\alpha_1}\big).
 \label{eq:sag-fixed-t}
\end{align}
Since $\Lambda$ multiplies all three Sagnac combinations, it can be taken outside each sum and difference in Eq.~\eqref{eq:fixed-basis}. The two generations therefore have the same strain PSD in each fixed channel,
\begin{align}
 R_{\mathcal A_2}^{+|\times}&=|\Lambda|^2 R_{\mathcal A_1}^{+|\times},&
 P_{n,\mathcal A_2}&=|\Lambda|^2 P_{n,\mathcal A_1},\nonumber\\
 R_{\mathcal E_2}^{+|\times}&=|\Lambda|^2 R_{\mathcal E_1}^{+|\times},&
 P_{n,\mathcal E_2}&=|\Lambda|^2 P_{n,\mathcal E_1},\nonumber\\
 R_{\mathcal T_2}^{+|\times}&=|\Lambda|^2 R_{\mathcal T_1}^{+|\times},&
 P_{n,\mathcal T_2}&=|\Lambda|^2 P_{n,\mathcal T_1}.
\end{align}
Substitution into Eq.~\eqref{eq:fixed-psd} gives
\begin{align}
 S_{n,\mathcal A_2}^{+|\times}&=S_{n,\mathcal A_1}^{+|\times}=\frac{P_{n,\mathcal A_1}}{R_{\mathcal A_1}^{+|\times}},\nonumber\\
 S_{n,\mathcal E_2}^{+|\times}&=S_{n,\mathcal E_1}^{+|\times}=\frac{P_{n,\mathcal E_1}}{R_{\mathcal E_1}^{+|\times}},\nonumber\\
 S_{n,\mathcal T_2}^{+|\times}&=S_{n,\mathcal T_1}^{+|\times}=\frac{P_{n,\mathcal T_1}}{R_{\mathcal T_1}^{+|\times}}.
 \label{eq:sagnac-fixed-ratio}
\end{align}
This equality holds for unequal as well as equal arms.

\armcase{Arm-length perturbations}

For the fixed channels of \((\alpha_2,\beta_2,\gamma_2)\) the LF and HF corrections are
\begin{align}
 \delta\ln R_{\mathcal A_2}^{+|\times,\mathrm{LF}}&\simeq 3\epsilon_{12}+3\epsilon_{23}+2\epsilon_{31},\nonumber\\
 \delta\ln P_{n,\mathcal A_2}^{\mathrm{LF}}&\simeq 2(\epsilon_{12}+\epsilon_{23}+\epsilon_{31}).
\end{align}
\begingroup\compactdisplay
\begin{align}
 &\delta\ln R_{\mathcal A_2}^{+|\times,\mathrm{HF}}\simeq \delta\ln|\Lambda|^2\nonumber\\
 &\quad{}+\frac{u\cot(u/2)}{45.1+18.2\cos u-14.8\cos 2u}\Big\{\nonumber\\
 &\quad{}(\epsilon_{12}+\epsilon_{23})[-16.8+47.7\cos u-14.8\cos 2u]\nonumber\\
 &\quad{}+\epsilon_{31}[30.9-14.8\cos 2u]\Big\},\nonumber\\
 &\delta\ln P_{n,\mathcal A_2}^{\mathrm{HF}}\simeq \delta\ln|\Lambda|^2+\frac{u\cot(u/2)}{4+2\cos u}\Big\{\nonumber\\
 &\quad{}2\cos u\,(\epsilon_{12}+\epsilon_{23})\nonumber\\
 &\quad{}+2\,\epsilon_{31}\Big\}.
\end{align}
\endgroup
\begin{align}
 \delta\ln R_{\mathcal E_2}^{+|\times,\mathrm{LF}}&\simeq \tfrac{1}{3}(7\epsilon_{12}+7\epsilon_{23}+10\epsilon_{31}),\nonumber\\
 \delta\ln P_{n,\mathcal E_2}^{\mathrm{LF}}&\simeq 2(\epsilon_{12}+\epsilon_{23}+\epsilon_{31}).
\end{align}
\begingroup\compactdisplay
\begin{align}
 &\delta\ln R_{\mathcal E_2}^{+|\times,\mathrm{HF}}\simeq \delta\ln|\Lambda|^2\nonumber\\
 &\quad{}+\frac{u\cot(u/2)}{45.1+18.2\cos u-14.8\cos 2u}\Big\{\nonumber\\
 &\quad{}(\epsilon_{12}+\epsilon_{23})[15+15.9\cos u-14.8\cos 2u]\nonumber\\
 &\quad{}+\epsilon_{31}[-32.7+63.6\cos u-14.8\cos 2u]\Big\},\nonumber\\
 &\delta\ln P_{n,\mathcal E_2}^{\mathrm{HF}}\simeq \delta\ln|\Lambda|^2+\frac{u\cot(u/2)}{12+6\cos u}\Big\{\nonumber\\
 &\quad{}(\epsilon_{12}+\epsilon_{23})[4+2\cos u]\nonumber\\
 &\quad{}+\epsilon_{31}[-2+8\cos u]\Big\}.
\end{align}
\endgroup
\begin{align}
 \delta\ln R_{\mathcal T_2}^{+|\times,\mathrm{LF}}&\simeq \tfrac{10}{3}(\epsilon_{12}+\epsilon_{23}+\epsilon_{31}),\nonumber\\
 \delta\ln P_{n,\mathcal T_2}^{\mathrm{LF}}&\simeq 2(\epsilon_{12}+\epsilon_{23}+\epsilon_{31}).
\end{align}
\begingroup\compactdisplay
\begin{align}
 &\delta\ln R_{\mathcal T_2}^{+|\times,\mathrm{HF}}\simeq \delta\ln|\Lambda|^2\nonumber\\
 &\quad{}-\frac{u\sin u(3.07+1.86\cos u)}{(1+2\cos u)(2.07+0.929\cos u)}\sum_{\rm cyc}\epsilon_{ij},\nonumber\\
 &\delta\ln P_{n,\mathcal T_2}^{\mathrm{HF}}\simeq \delta\ln|\Lambda|^2-\frac{4u\sin u}{3(1+2\cos u)}\sum_{\rm cyc}\epsilon_{ij}.
\end{align}
\endgroup
For $\mathcal A_2,\mathcal E_2,\mathcal T_2$ the NRMSEs in the lower band are $0.43\%$, $0.91\%$ and $96.92$--$99.99\%$, respectively. In the upper band they are $1.37$--$19.07\%$, $3.04$--$17.83\%$ and $1.76$--$11.85\%$.

The LF terms linear in the arm-length changes decrease the $\mathcal T_2$ strain PSD by only $0.53\%$. As in the Michelson sum, unequal arms introduce a term quadratic in the arm differences. Here it contributes to the response at order $f^8$, whereas the equal-arm response starts at $f^{10}$. The resulting increase in the response explains the much larger error in the lower band.

\subsection{Monitor combinations \texorpdfstring{$(E,F,G)$}{(E,F,G)}}

In a first-generation Monitor combination one spacecraft only receives light. The other two exchange light and each send a beam to the receiver. The receiving spacecraft is $\mathrm{SC}_1$, $\mathrm{SC}_2$ or $\mathrm{SC}_3$ for $E_1$, $F_1$ or $G_1$, respectively~\cite{Zhang:eq}.

\subsubsection{Sensitivity curves of \texorpdfstring{$E,F,G$}{E,F,G}}

\armcase{Unequal arms}

Subtracting $D_{23}\zeta_1$ from $\alpha_1$ cancels both links emitted by $\mathrm{SC}_1$. In the second generation the delay difference $\Delta_1$ in Eq.~\eqref{eq:shape-delays} changes the relative weight of $\alpha_1$. The two combinations are
\begin{align}
 E_1&=\alpha_1-D_{23}\zeta_1,\nonumber\\
 E_2&=\Lambda M_1(E_1-D_{23}\Delta_1\alpha_1)\nonumber\\
    &=\Lambda M_1[(1-D_{23}\Delta_1)\alpha_1-D_{23}\zeta_1].
 \label{eq:monitor-generation}
\end{align}
Since the cross-spectra of $\alpha_1$ and $\zeta_1$ are real, only the real part of the product of their weights enters the interference terms. The responses and noise PSDs are
\begin{align}
 R_{E_1}^{+|\times}={}&R_{\alpha_1}^{+|\times}+R_{\zeta_1}^{+|\times}
 -2\cos u_{23}\,R_{\alpha_1\zeta_1}^{+|\times},\nonumber\\
 P_{n,E_1}={}&P_{n,\alpha_1}+P_{n,\zeta_1}
 -2\cos u_{23}\,P_{n,\alpha_1\zeta_1},\nonumber\\
 R_{E_2}^{+|\times}={}&|\Lambda M_1|^2\big[|1-D_{23}\Delta_1|^2 R_{\alpha_1}^{+|\times}+R_{\zeta_1}^{+|\times}\nonumber\\
 &-2(\cos u_{23}-\operatorname{Re}\Delta_1)R_{\alpha_1\zeta_1}^{+|\times}\big],\nonumber\\
 P_{n,E_2}={}&|\Lambda M_1|^2\big[|1-D_{23}\Delta_1|^2 P_{n,\alpha_1}+P_{n,\zeta_1}\nonumber\\
 &-2(\cos u_{23}-\operatorname{Re}\Delta_1)P_{n,\alpha_1\zeta_1}\big].
 \label{eq:power-monitor-cross}
\end{align}
The factor $|\Lambda M_1|^2$ cancels from the ratio for $E_2$. The additional term proportional to $\Delta_1$ changes the relative contributions of the two generators, so the strain PSDs can differ between generations. For either generation,
\begin{equation}
 S^{+|\times}_{n,E_g}=\frac{P_{n,E_g}}{R^{+|\times}_{E_g}} .
 \label{eq:monitor-strain}
\end{equation}
Cycling the spacecraft labels gives the spectra of $F_g$ and $G_g$.

\armcase{Arm-length perturbations}

For \(E_2\), the LF and HF corrections are
\begin{align}
 \delta\ln R_{E_2}^{+|\times,\mathrm{LF}}&\simeq \tfrac{2}{3}(4\epsilon_{12}+7\epsilon_{23}+4\epsilon_{31}),\nonumber\\
 \delta\ln P_{n,E_2}^{\mathrm{LF}}&\simeq \tfrac{1}{3}(7\epsilon_{12}+10\epsilon_{23}+7\epsilon_{31}).
\end{align}
\begingroup\compactdisplay
\begin{align}
 &\delta\ln R_{E_2}^{+|\times,\mathrm{HF}}\simeq \delta\ln|\Lambda|^2+\delta\ln|M_1|^2+\frac{u\cot(u/2)}{174+148\cos u}\Big\{\nonumber\\
 &\quad{}\epsilon_{23}[7.4+333\cos u-185\cos 2u\nonumber\\
 &\qquad{}-69\cos 3u-27.1\cos 5u]\nonumber\\
 &\quad{}+\epsilon_{31}(1+2\cos u)(-125+143\cos u\nonumber\\
 &\qquad{}+69\cos 2u-27.1\cos 3u+27.1\cos 4u)\Big\},\nonumber\\
 &\delta\ln P_{n,E_2}^{\mathrm{HF}}\simeq \delta\ln|\Lambda|^2+\delta\ln|M_1|^2+\frac{u\cot(u/2)}{3+2\cos u}\Big\{\nonumber\\
 &\quad{}\epsilon_{23}[6\cos u-4\cos 2u]\nonumber\\
 &\quad{}+\epsilon_{31}(1+2\cos u)(-3+4\cos u)\Big\}.
\end{align}
\endgroup
Cycling the arm indices gives the corrections for $F_2$ and $G_2$.

For $E_2,F_2,G_2$ the NRMSEs in the lower band are $0.39\%$, $0.91\%$ and $0.20\%$, respectively. In the upper band they are $1.68$--$10.84\%$, $2.77$--$22.39\%$ and $0.50$--$9.84\%$.

In the LF limit the fractional changes of the two spectra of $E_2$ differ by the same amount as for $X_2$. The strain PSD increases by $0.37\%$. In the HF limit both $\delta\ln|\Lambda|^2$ and $\delta\ln|M_1|^2$ cancel. The remaining phase terms have different coefficients for the three arms, so the upper-band error depends on which spacecraft receives the two beams in the first generation.

\subsubsection{Sensitivity curves of \texorpdfstring{$\mathcal{A},\mathcal{E},\mathcal{T}$}{A,E,T}}

\armcase{Unequal arms}

The combinations $E_1$ and $F_1$ contain the same $\zeta_1$ with delays $D_{23}$ and $D_{31}$, respectively. Keeping their relative phase in Eq.~\eqref{eq:triplet-cross} gives
\begin{align}
 &R_{E_1F_1}^{+|\times}=R_{\alpha_1\beta_1}^{+|\times}-D_{31}^*R_{\alpha_1\zeta_1}^{+|\times}\nonumber\\
 &\quad{}-D_{23}R_{\beta_1\zeta_1}^{+|\times}+D_{23}D_{31}^*R_{\zeta_1}^{+|\times},\nonumber\\
 &P_{n,E_1F_1}=P_{n,\alpha_1\beta_1}-D_{31}^*P_{n,\alpha_1\zeta_1}\nonumber\\
 &\quad{}-D_{23}P_{n,\beta_1\zeta_1}+D_{23}D_{31}^*P_{n,\zeta_1}.
 \label{eq:mon-cross-1}
\end{align}
In the second generation both the round-trip factors and the relative weights of the generators depend on the vertex. We obtain
\begin{align}
 &R_{E_2F_2}^{+|\times}=|\Lambda|^2 M_1M_2^*\big[\nonumber\\
 &\quad{}(1-D_{23}\Delta_1)(1-D_{31}\Delta_2)^*R_{\alpha_1\beta_1}^{+|\times}\nonumber\\
 &\quad{}-D_{31}^*(1-D_{23}\Delta_1)R_{\alpha_1\zeta_1}^{+|\times}\nonumber\\
 &\quad{}-D_{23}(1-D_{31}\Delta_2)^*R_{\beta_1\zeta_1}^{+|\times}+D_{23}D_{31}^*R_{\zeta_1}^{+|\times}\big],\nonumber\\
 &P_{n,E_2F_2}=|\Lambda|^2 M_1M_2^*\big[\nonumber\\
 &\quad{}(1-D_{23}\Delta_1)(1-D_{31}\Delta_2)^*P_{n,\alpha_1\beta_1}\nonumber\\
 &\quad{}-D_{31}^*(1-D_{23}\Delta_1)P_{n,\alpha_1\zeta_1}\nonumber\\
 &\quad{}-D_{23}(1-D_{31}\Delta_2)^*P_{n,\beta_1\zeta_1}+D_{23}D_{31}^*P_{n,\zeta_1}\big].
 \label{eq:mon-cross-2}
\end{align}
Cyclic permutations give the $F_gG_g$ and $G_gE_g$ cross-spectra. From Eq.~\eqref{eq:fixed-cross-spectra} we obtain the channel responses and noise PSDs,
\begin{align}
 &R_{\mathcal A_g}^{+|\times}=\tfrac12\big(R_{E_g}^{+|\times}+R_{G_g}^{+|\times}\big)-\operatorname{Re}R_{G_gE_g}^{+|\times},\nonumber\\
 &P_{n,\mathcal A_g}=\tfrac12\big(P_{n,E_g}+P_{n,G_g}\big)-\operatorname{Re}P_{n,G_gE_g}.
 \label{eq:mon-fixed-a}\displaybreak[1]\\[3pt]
 &R_{\mathcal E_g}^{+|\times}=\tfrac16\big(R_{E_g}^{+|\times}+4R_{F_g}^{+|\times}+R_{G_g}^{+|\times}\big)\nonumber\\
 &\quad{}+\tfrac13\operatorname{Re}\big(R_{G_gE_g}^{+|\times}-2R_{E_gF_g}^{+|\times}-2R_{F_gG_g}^{+|\times}\big),\nonumber\\
 &P_{n,\mathcal E_g}=\tfrac16\big(P_{n,E_g}+4P_{n,F_g}+P_{n,G_g}\big)\nonumber\\
 &\quad{}+\tfrac13\operatorname{Re}\big(P_{n,G_gE_g}-2P_{n,E_gF_g}-2P_{n,F_gG_g}\big).
 \label{eq:mon-fixed-e}\displaybreak[1]\\[3pt]
 &R_{\mathcal T_g}^{+|\times}=\tfrac13\big(R_{E_g}^{+|\times}+R_{F_g}^{+|\times}+R_{G_g}^{+|\times}\big)\nonumber\\
 &\quad{}+\tfrac23\operatorname{Re}\big(R_{E_gF_g}^{+|\times}+R_{F_gG_g}^{+|\times}+R_{G_gE_g}^{+|\times}\big),\nonumber\\
 &P_{n,\mathcal T_g}=\tfrac13\big(P_{n,E_g}+P_{n,F_g}+P_{n,G_g}\big)\nonumber\\
 &\quad{}+\tfrac23\operatorname{Re}\big(P_{n,E_gF_g}+P_{n,F_gG_g}+P_{n,G_gE_g}\big).
 \label{eq:mon-fixed-t}
\end{align}
Substitution into Eq.~\eqref{eq:fixed-psd} gives the strain PSDs of the three channels,
\begingroup\compactdisplay
\begin{equation}
 S_{n,\mathcal A_g}^{+|\times}=\frac{P_{n,\mathcal A_g}}{R_{\mathcal A_g}^{+|\times}},\;
 S_{n,\mathcal E_g}^{+|\times}=\frac{P_{n,\mathcal E_g}}{R_{\mathcal E_g}^{+|\times}},\;
 S_{n,\mathcal T_g}^{+|\times}=\frac{P_{n,\mathcal T_g}}{R_{\mathcal T_g}^{+|\times}}.
\end{equation}
\endgroup
The factor $\Lambda$ cancels from the strain PSDs of all three channels. The factors $M_i$ and the delay differences $\Delta_i$ depend on the vertex. For unequal arms the fixed Monitor channels therefore generally have different strain sensitivities in the two generations.
\armcase{Arm-length perturbations}

For the fixed channels of \((E_2,F_2,G_2)\) the LF and HF corrections are
\begin{align}
 \delta\ln R_{\mathcal A_2}^{+|\times,\mathrm{LF}}&\simeq \tfrac{1}{2}(7\epsilon_{12}+7\epsilon_{23}+6\epsilon_{31}),\nonumber\\
 \delta\ln P_{n,\mathcal A_2}^{\mathrm{LF}}&\simeq \tfrac{1}{2}(5\epsilon_{12}+5\epsilon_{23}+6\epsilon_{31}).
\end{align}
\begingroup\compactdisplay
\begin{align}
 &\delta\ln R_{\mathcal A_2}^{+|\times,\mathrm{HF}}\simeq \delta\ln|\Lambda|^2\nonumber\\
 &\quad{}+\frac{u}{\sin u\cos u(317+128\cos u-104\cos 2u)}\Big\{\nonumber\\
 &\quad{}\epsilon_{12}[40.9+47.4\cos u+200\cos 2u+64\cos 3u\nonumber\\
 &\qquad{}-36\cos 4u+79.4\cos 5u+16\cos 6u-13\cos 7u]\nonumber\\
 &\quad{}+\epsilon_{23}[56.9+114\cos u+216\cos 2u\nonumber\\
 &\qquad{}+64\cos 3u-52\cos 4u]\nonumber\\
 &\quad{}+\epsilon_{31}[46.9+296\cos u+390\cos 2u\nonumber\\
 &\qquad{}+12\cos 3u-94\cos 4u-79.4\cos 5u\nonumber\\
 &\qquad{}-16\cos 6u+13\cos 7u]\Big\},\nonumber\\
 &\delta\ln P_{n,\mathcal A_2}^{\mathrm{HF}}\simeq \delta\ln|\Lambda|^2+\frac{u}{\sin u\cos u(16+8\cos u)}\Big\{\nonumber\\
 &\quad{}\epsilon_{12}[3+4\cos u+11\cos 2u+4\cos 3u\nonumber\\
 &\qquad{}+\cos 4u+4\cos 5u+\cos 6u]\nonumber\\
 &\quad{}+\epsilon_{23}[4+8\cos u+12\cos 2u+4\cos 3u]\nonumber\\
 &\quad{}+\epsilon_{31}[5+16\cos u+21\cos 2u\nonumber\\
 &\qquad{}+4\cos 3u-\cos 4u-4\cos 5u-\cos 6u]\Big\}.
\end{align}
\endgroup
\begin{align}
 \delta\ln R_{\mathcal E_2}^{+|\times,\mathrm{LF}}&\simeq \tfrac{1}{6}(19\epsilon_{12}+19\epsilon_{23}+22\epsilon_{31}),\nonumber\\
 \delta\ln P_{n,\mathcal E_2}^{\mathrm{LF}}&\simeq \tfrac{1}{6}(17\epsilon_{12}+17\epsilon_{23}+14\epsilon_{31}).
\end{align}
\begingroup\compactdisplay
\begin{align}
 &\delta\ln R_{\mathcal E_2}^{+|\times,\mathrm{HF}}\simeq \delta\ln|\Lambda|^2\nonumber\\
 &\quad{}+\frac{u}{\sin u\cos u(198+80\cos u-65\cos 2u)}\Big\{\nonumber\\
 &\quad{}\epsilon_{12}[34.7+161\cos u+211\cos 2u\nonumber\\
 &\qquad{}+18.3\cos 3u-53.4\cos 4u\nonumber\\
 &\qquad{}-49.6\cos 5u-10\cos 6u+8.13\cos 7u]\nonumber\\
 &\quad{}+\epsilon_{23}[24.7+119\cos u+201\cos 2u\nonumber\\
 &\qquad{}+18.3\cos 3u-43.4\cos 4u]\nonumber\\
 &\quad{}+\epsilon_{31}[31+5.48\cos u+91.7\cos 2u\nonumber\\
 &\qquad{}+50.8\cos 3u-17.1\cos 4u\nonumber\\
 &\qquad{}+49.6\cos 5u+10\cos 6u-8.13\cos 7u]\Big\},\nonumber\\
 &\delta\ln P_{n,\mathcal E_2}^{\mathrm{HF}}\simeq \delta\ln|\Lambda|^2+\frac{u}{\sin u\cos u(48+24\cos u)}\Big\{\nonumber\\
 &\quad{}\epsilon_{12}[15+44\cos u+55\cos 2u+12\cos 3u\nonumber\\
 &\qquad{}-3\cos 4u-12\cos 5u-3\cos 6u]\nonumber\\
 &\quad{}+\epsilon_{23}[12+32\cos u+52\cos 2u+12\cos 3u]\nonumber\\
 &\quad{}+\epsilon_{31}(1+2\cos u)(-13+22\cos u\nonumber\\
 &\qquad{}+12\cos 2u-9\cos 3u+9\cos 4u+3\cos 5u)\Big\}.
\end{align}
\endgroup
\begin{align}
 \delta\ln R_{\mathcal T_2}^{+|\times,\mathrm{LF}}&\simeq \tfrac{14}{3}(\epsilon_{12}+\epsilon_{23}+\epsilon_{31}),\nonumber\\
 \delta\ln P_{n,\mathcal T_2}^{\mathrm{LF}}&\simeq \tfrac{10}{3}(\epsilon_{12}+\epsilon_{23}+\epsilon_{31}).
\end{align}
\begingroup\compactdisplay
\begin{align}
 &\delta\ln R_{\mathcal T_2}^{+|\times,\mathrm{HF}}\simeq \delta\ln|\Lambda|^2+\tfrac13\sum_{i=1}^3\delta\ln|M_i|^2\nonumber\\
 &\;{}+\frac{u\cot(u/2)(1.74+10.7\cos u+3.23\cos 2u)}{21.2+22.5\cos u+3.23\cos 2u}\sum_{\rm cyc}\epsilon_{ij},\nonumber\\
 &\delta\ln P_{n,\mathcal T_2}^{\mathrm{HF}}\simeq \delta\ln|\Lambda|^2+\tfrac13\sum_{i=1}^3\delta\ln|M_i|^2\nonumber\\
 &\quad{}+\frac{u\cot(u/2)(1+8\cos u)}{15+12\cos u}\sum_{\rm cyc}\epsilon_{ij}.
\end{align}
\endgroup
For $\mathcal A_2,\mathcal E_2,\mathcal T_2$ the NRMSEs in the lower band are $0.43\%$, $0.91\%$ and $100.00\%$, respectively. In the upper band they are $6.35$--$28.71\%$, $12.40$--$27.81\%$ and $11.45$--$22.87\%$.

In the Monitor sum the term quadratic in the arm differences contributes to the $\mathcal T_2$ response at order $f^{10}$. It dominates the equal-arm term of order $f^{14}$ at low frequencies and reduces the strain PSD. In the two difference channels the LF response and noise corrections largely cancel in the strain PSD. At higher frequencies the unequal phases in the cross-spectra prevent this cancellation.

\subsection{Beacon combinations \texorpdfstring{$(P,Q,R)$}{(P,Q,R)}}

In a first-generation Beacon combination one spacecraft only transmits light. The other two receive this light and exchange beams with each other. The transmitting spacecraft is $\mathrm{SC}_1$, $\mathrm{SC}_2$ or $\mathrm{SC}_3$ for $P_1$, $Q_1$ or $R_1$, respectively~\cite{Zhang:eq}.

\subsubsection{Sensitivity curves of \texorpdfstring{$P,Q,R$}{P,Q,R}}

\armcase{Unequal arms}

Changing $\mathrm{SC}_1$ from a receiver in $E_1$ to a transmitter in $P_1$ interchanges the weights of $\alpha_1$ and $\zeta_1$. In the second generation $\Delta_1$ again changes the weight of $\alpha_1$. The two combinations are
\begin{align}
 P_1&=\zeta_1-D_{23}\alpha_1,\nonumber\\
 P_2&=\Lambda M_1(P_1+\Delta_1\alpha_1)\nonumber\\
    &=\Lambda M_1[(\Delta_1-D_{23})\alpha_1+\zeta_1].
 \label{eq:beacon-generation}
\end{align}
The interchange leaves the first-generation spectra unchanged because $|D_{23}|=1$ and the generator cross-spectra are real. In the second generation the interference term has the same weight as in Eq.~\eqref{eq:power-monitor-cross}. Only the weight of the $\alpha_1$ auto-spectrum differs. The Beacon responses and noise PSDs therefore follow directly from those of Monitor,
\begin{align}
 R_{P_1}^{+|\times}&=R_{E_1}^{+|\times},\nonumber\\
 P_{n,P_1}&=P_{n,E_1},\nonumber\\
 R_{P_2}^{+|\times}&=R_{E_2}^{+|\times}
 +4|\Lambda M_1|^2\sin u_{23}\operatorname{Im}(\Delta_1)R_{\alpha_1}^{+|\times},\nonumber\\
 P_{n,P_2}&=P_{n,E_2}
 +4|\Lambda M_1|^2\sin u_{23}\operatorname{Im}(\Delta_1)P_{n,\alpha_1}.
 \label{eq:power-beacon-cross}
\end{align}
For either generation the strain PSD is
\begin{equation}
 S^{+|\times}_{n,P_g}=\frac{P_{n,P_g}}{R^{+|\times}_{P_g}} .
 \label{eq:beacon-strain}
\end{equation}
Cycling the spacecraft labels gives the spectra of $Q_g$ and $R_g$.

\armcase{Arm-length perturbations}

For \(P_2\), the LF and HF corrections are
\begin{align}
 \delta\ln R_{P_2}^{+|\times,\mathrm{LF}}&\simeq \tfrac{2}{3}(4\epsilon_{12}+7\epsilon_{23}+4\epsilon_{31}),\nonumber\\
 \delta\ln P_{n,P_2}^{\mathrm{LF}}&\simeq \tfrac{1}{3}(7\epsilon_{12}+10\epsilon_{23}+7\epsilon_{31}).
\end{align}
\begingroup\compactdisplay
\begin{align}
 &\delta\ln R_{P_2}^{+|\times,\mathrm{HF}}\simeq \delta\ln|\Lambda|^2+\delta\ln|M_1|^2\nonumber\\
 &\quad{}+\frac{u\cot(u/2)}{41.8+35.5\cos u}\Big\{\nonumber\\
 &\quad{}\epsilon_{23}[1.78+103\cos u+35.5\cos 2u]\nonumber\\
 &\quad{}+\epsilon_{31}[4.46-32\cos u-35.5\cos 2u]\Big\},\nonumber\\
 &\delta\ln P_{n,P_2}^{\mathrm{HF}}\simeq \delta\ln|\Lambda|^2+\delta\ln|M_1|^2+\frac{u\cot(u/2)}{3+2\cos u}\Big\{\nonumber\\
 &\quad{}\epsilon_{23}[6\cos u+2\cos 2u]\nonumber\\
 &\quad{}+\epsilon_{31}[1-2\cos u-2\cos 2u]\Big\}.
\end{align}
\endgroup
Cycling the arm indices gives the corrections for $Q_2$ and $R_2$.

For $P_2,Q_2,R_2$ the NRMSEs in the lower band are $0.39\%$, $0.91\%$ and $0.19$--$0.20\%$, respectively. In the upper band they are $1.74$--$12.60\%$, $2.83$--$19.30\%$ and $0.50$--$21.23\%$.

The extra term in Eq.~\eqref{eq:power-beacon-cross} contains the product $\sin u_{23}\operatorname{Im}\Delta_1$, which is of order $u^2\epsilon$ at low frequencies. The leading LF corrections therefore agree with those of Monitor. At high frequencies the same product is of order $u\epsilon$ and can change the strain PSD appreciably.

\subsubsection{Sensitivity curves of \texorpdfstring{$\mathcal{A},\mathcal{E},\mathcal{T}$}{A,E,T}}

\armcase{Unequal arms}

Although $P_1$ and $E_1$ have the same auto-spectra, $P_1$ and $Q_1$ now have different delays on $\alpha_1$ and $\beta_1$ and the same weight on $\zeta_1$. Their cross-spectra are
\begin{align}
 &R_{P_1Q_1}^{+|\times}=R_{\zeta_1}^{+|\times}+D_{23}D_{31}^*R_{\alpha_1\beta_1}^{+|\times}\nonumber\\
 &\quad{}-D_{23}R_{\alpha_1\zeta_1}^{+|\times}-D_{31}^*R_{\beta_1\zeta_1}^{+|\times},\nonumber\\
 &P_{n,P_1Q_1}=P_{n,\zeta_1}+D_{23}D_{31}^*P_{n,\alpha_1\beta_1}\nonumber\\
 &\quad{}-D_{23}P_{n,\alpha_1\zeta_1}-D_{31}^*P_{n,\beta_1\zeta_1}.
 \label{eq:bea-cross-1}
\end{align}
Including the additional Sagnac terms at the two vertices gives the second-generation cross-spectra,
\begin{align}
 &R_{P_2Q_2}^{+|\times}=|\Lambda|^2 M_1M_2^*\big[\nonumber\\
 &\quad{}(\Delta_1-D_{23})(\Delta_2-D_{31})^*R_{\alpha_1\beta_1}^{+|\times}\nonumber\\
 &\quad{}+(\Delta_1-D_{23})R_{\alpha_1\zeta_1}^{+|\times}+(\Delta_2-D_{31})^*R_{\beta_1\zeta_1}^{+|\times}\nonumber\\
 &\quad{}+R_{\zeta_1}^{+|\times}\big],\nonumber\\
 &P_{n,P_2Q_2}=|\Lambda|^2 M_1M_2^*\big[\nonumber\\
 &\quad{}(\Delta_1-D_{23})(\Delta_2-D_{31})^*P_{n,\alpha_1\beta_1}\nonumber\\
 &\quad{}+(\Delta_1-D_{23})P_{n,\alpha_1\zeta_1}+(\Delta_2-D_{31})^*P_{n,\beta_1\zeta_1}\nonumber\\
 &\quad{}+P_{n,\zeta_1}\big].
 \label{eq:bea-cross-2}
\end{align}
Cyclic permutations give the $Q_gR_g$ and $R_gP_g$ cross-spectra. From Eq.~\eqref{eq:fixed-cross-spectra} we obtain the channel responses and noise PSDs,
\begin{align}
 &R_{\mathcal A_g}^{+|\times}=\tfrac12\big(R_{P_g}^{+|\times}+R_{R_g}^{+|\times}\big)-\operatorname{Re}R_{R_gP_g}^{+|\times},\nonumber\\
 &P_{n,\mathcal A_g}=\tfrac12\big(P_{n,P_g}+P_{n,R_g}\big)-\operatorname{Re}P_{n,R_gP_g}.
 \label{eq:bea-fixed-a}\displaybreak[1]\\[3pt]
 &R_{\mathcal E_g}^{+|\times}=\tfrac16\big(R_{P_g}^{+|\times}+4R_{Q_g}^{+|\times}+R_{R_g}^{+|\times}\big)\nonumber\\
 &\quad{}+\tfrac13\operatorname{Re}\big(R_{R_gP_g}^{+|\times}-2R_{P_gQ_g}^{+|\times}-2R_{Q_gR_g}^{+|\times}\big),\nonumber\\
 &P_{n,\mathcal E_g}=\tfrac16\big(P_{n,P_g}+4P_{n,Q_g}+P_{n,R_g}\big)\nonumber\\
 &\quad{}+\tfrac13\operatorname{Re}\big(P_{n,R_gP_g}-2P_{n,P_gQ_g}-2P_{n,Q_gR_g}\big).
 \label{eq:bea-fixed-e}\displaybreak[1]\\[3pt]
 &R_{\mathcal T_g}^{+|\times}=\tfrac13\big(R_{P_g}^{+|\times}+R_{Q_g}^{+|\times}+R_{R_g}^{+|\times}\big)\nonumber\\
 &\quad{}+\tfrac23\operatorname{Re}\big(R_{P_gQ_g}^{+|\times}+R_{Q_gR_g}^{+|\times}+R_{R_gP_g}^{+|\times}\big),\nonumber\\
 &P_{n,\mathcal T_g}=\tfrac13\big(P_{n,P_g}+P_{n,Q_g}+P_{n,R_g}\big)\nonumber\\
 &\quad{}+\tfrac23\operatorname{Re}\big(P_{n,P_gQ_g}+P_{n,Q_gR_g}+P_{n,R_gP_g}\big).
 \label{eq:bea-fixed-t}
\end{align}
Substitution into Eq.~\eqref{eq:fixed-psd} gives the strain PSDs of the three channels,
\begingroup\compactdisplay
\begin{equation}
 S_{n,\mathcal A_g}^{+|\times}=\frac{P_{n,\mathcal A_g}}{R_{\mathcal A_g}^{+|\times}},\;
 S_{n,\mathcal E_g}^{+|\times}=\frac{P_{n,\mathcal E_g}}{R_{\mathcal E_g}^{+|\times}},\;
 S_{n,\mathcal T_g}^{+|\times}=\frac{P_{n,\mathcal T_g}}{R_{\mathcal T_g}^{+|\times}}.
\end{equation}
\endgroup
The factor $\Lambda$ cancels from the strain PSDs of all three channels. The factors $M_i$ and the delay differences $\Delta_i$ depend on the vertex. For unequal arms the fixed Beacon channels therefore generally have different strain sensitivities in the two generations.
\armcase{Arm-length perturbations}

For the fixed channels of \((P_2,Q_2,R_2)\) the LF and HF corrections are
\begin{align}
 \delta\ln R_{\mathcal A_2}^{+|\times,\mathrm{LF}}&\simeq \tfrac{1}{2}(7\epsilon_{12}+7\epsilon_{23}+6\epsilon_{31}),\nonumber\\
 \delta\ln P_{n,\mathcal A_2}^{\mathrm{LF}}&\simeq \tfrac{1}{2}(5\epsilon_{12}+5\epsilon_{23}+6\epsilon_{31}).
\end{align}
\begingroup\compactdisplay
\begin{align}
 &\delta\ln R_{\mathcal A_2}^{+|\times,\mathrm{HF}}\simeq \delta\ln|\Lambda|^2\nonumber\\
 &\quad{}+\frac{u}{\sin u\cos u(238+96\cos u-78\cos 2u)}\Big\{\nonumber\\
 &\quad{}\epsilon_{12}[30.7+25.8\cos u+162\cos 2u\nonumber\\
 &\qquad{}+117\cos 3u-27\cos 4u-9.76\cos 5u]\nonumber\\
 &\quad{}+\epsilon_{23}[42.7+85.4\cos u+162\cos 2u\nonumber\\
 &\qquad{}+48\cos 3u-39\cos 4u]\nonumber\\
 &\quad{}+\epsilon_{31}[35.2+232\cos u+281\cos 2u\nonumber\\
 &\qquad{}-60.3\cos 3u-70.5\cos 4u+9.76\cos 5u]\Big\},\nonumber\\
 &\delta\ln P_{n,\mathcal A_2}^{\mathrm{HF}}\simeq \delta\ln|\Lambda|^2+\frac{u}{\sin u\cos u(16+8\cos u)}\Big\{\nonumber\\
 &\quad{}\epsilon_{12}[3+4\cos u+12\cos 2u+8\cos 3u+\cos 4u]\nonumber\\
 &\quad{}+\epsilon_{23}[4+8\cos u+12\cos 2u+4\cos 3u]\nonumber\\
 &\quad{}+\epsilon_{31}[5+16\cos u+20\cos 2u-\cos 4u]\Big\}.
\end{align}
\endgroup
\begin{align}
 \delta\ln R_{\mathcal E_2}^{+|\times,\mathrm{LF}}&\simeq \tfrac{1}{6}(19\epsilon_{12}+19\epsilon_{23}+22\epsilon_{31}),\nonumber\\
 \delta\ln P_{n,\mathcal E_2}^{\mathrm{LF}}&\simeq \tfrac{1}{6}(17\epsilon_{12}+17\epsilon_{23}+14\epsilon_{31}).
\end{align}
\begingroup\compactdisplay
\begin{align}
 &\delta\ln R_{\mathcal E_2}^{+|\times,\mathrm{HF}}\simeq \delta\ln|\Lambda|^2\nonumber\\
 &\quad{}+\frac{u}{\sin u\cos u(59.5+24\cos u-19.5\cos 2u)}\Big\{\nonumber\\
 &\quad{}\epsilon_{12}[10.4+50.7\cos u+60.3\cos 2u\nonumber\\
 &\qquad{}-11.8\cos 3u-16\cos 4u+2.44\cos 5u]\nonumber\\
 &\quad{}+\epsilon_{23}[7.42+35.8\cos u+60.3\cos 2u\nonumber\\
 &\qquad{}+5.5\cos 3u-13\cos 4u]\nonumber\\
 &\quad{}+\epsilon_{31}[9.3-0.795\cos u+30.5\cos 2u\nonumber\\
 &\qquad{}+32.6\cos 3u-5.13\cos 4u-2.44\cos 5u]\Big\},\nonumber\\
 &\delta\ln P_{n,\mathcal E_2}^{\mathrm{HF}}\simeq \delta\ln|\Lambda|^2+\frac{u}{\sin u\cos u(48+24\cos u)}\Big\{\nonumber\\
 &\quad{}\epsilon_{12}[15+44\cos u+52\cos 2u-3\cos 4u]\nonumber\\
 &\quad{}+\epsilon_{23}[12+32\cos u+52\cos 2u+12\cos 3u]\nonumber\\
 &\quad{}+\epsilon_{31}[9+8\cos u+28\cos 2u\nonumber\\
 &\qquad{}+24\cos 3u+3\cos 4u]\Big\}.
\end{align}
\endgroup
\begin{align}
 \delta\ln R_{\mathcal T_2}^{+|\times,\mathrm{LF}}&\simeq \tfrac{14}{3}(\epsilon_{12}+\epsilon_{23}+\epsilon_{31}),\nonumber\\
 \delta\ln P_{n,\mathcal T_2}^{\mathrm{LF}}&\simeq \tfrac{10}{3}(\epsilon_{12}+\epsilon_{23}+\epsilon_{31}).
\end{align}
\begingroup\compactdisplay
\begin{align}
 &\delta\ln R_{\mathcal T_2}^{+|\times,\mathrm{HF}}\simeq \delta\ln|\Lambda|^2+\tfrac13\sum_{i=1}^3\delta\ln|M_i|^2\nonumber\\
 &\;{}+\frac{u\cot(u/2)(1.74+10.7\cos u+3.23\cos 2u)}{21.2+22.5\cos u+3.23\cos 2u}\sum_{\rm cyc}\epsilon_{ij},\nonumber\\
 &\delta\ln P_{n,\mathcal T_2}^{\mathrm{HF}}\simeq \delta\ln|\Lambda|^2+\tfrac13\sum_{i=1}^3\delta\ln|M_i|^2\nonumber\\
 &\quad{}+\frac{u\cot(u/2)(1+8\cos u)}{15+12\cos u}\sum_{\rm cyc}\epsilon_{ij}.
\end{align}
\endgroup
For $\mathcal A_2,\mathcal E_2,\mathcal T_2$ the NRMSEs in the lower band are $0.43\%$, $0.91\%$ and $100.00\%$, respectively. In the upper band they are $6.34$--$29.70\%$, $12.02$--$31.80\%$ and $13.75$--$29.36\%$.

As for Monitor, the quadratic correction to the $\mathcal T_2$ response scales as $f^{10}$ and dominates the equal-arm term of order $f^{14}$ at the low-frequency end. In the upper band, the different phases in the Beacon and Monitor cross-spectra also affect the two difference channels. For example, the upper-band NRMSE for the Beacon $\mathcal E_2$ channel reaches $31.80\%$ for Taiji.

\subsection{Relay combinations \texorpdfstring{$(U,V,W)$}{(U,V,W)}}

In a first-generation Relay combination two beams leave one spacecraft and meet at another. For $U_1$ the two paths from $\mathrm{SC}_3$ to $\mathrm{SC}_2$ are $3\to1\to2\to3\to2$ and $3\to2\to3\to1\to2$. Cycling the spacecraft labels gives the paths of $V_1$ and $W_1$~\cite{Zhang:eq}.

\subsubsection{Sensitivity curves of \texorpdfstring{$U,V,W$}{U,V,W}}

\armcase{Unequal arms}

Grouping the links on the two paths gives the difference between a delayed $\gamma_1$ and $\beta_1$. Both acquire the same circuit factor in the second generation,
\begin{align}
 U_1&=-\beta_1+D_{23}\gamma_1,\nonumber\\
 U_2&=-\beta_2+D_{23}\gamma_2=\Lambda U_1 .
 \label{eq:relay-links}
\end{align}
Cycling the spacecraft labels in Eqs.~\eqref{eq:ab-response} and~\eqref{eq:ab-noise} gives the cross-spectra of $\beta_1$ and $\gamma_1$. Since these spectra are real, the delay $D_{23}$ contributes through $\cos u_{23}$. We obtain
\begin{align}
 R_{U_1}^{+|\times}&=R_{\beta_1}^{+|\times}+R_{\gamma_1}^{+|\times}
 -2\cos u_{23}\,R_{\beta_1\gamma_1}^{+|\times},\nonumber\\
 P_{n,U_1}&=P_{n,\beta_1}+P_{n,\gamma_1}
 -2\cos u_{23}\,P_{n,\beta_1\gamma_1},\nonumber\\
 R_{U_2}^{+|\times}&=|\Lambda|^2 R_{U_1}^{+|\times},\nonumber\\
 P_{n,U_2}&=|\Lambda|^2 P_{n,U_1}.
 \label{eq:relay-cross}
\end{align}
The factor $|\Lambda|^2$ cancels from the strain PSD,
\begin{equation}
 S^{+|\times}_{n,U_2}=S^{+|\times}_{n,U_1}=\frac{P_{n,U_1}}{R^{+|\times}_{U_1}}.
\end{equation}
Cycling the spacecraft labels gives the spectra of $V_g$ and $W_g$.

\armcase{Arm-length perturbations}

For \(U_2\), the LF and HF corrections are
\begin{align}
 \delta\ln R_{U_2}^{+|\times,\mathrm{LF}}&\simeq 3\epsilon_{12}+2\epsilon_{23}+3\epsilon_{31},\nonumber\\
 \delta\ln P_{n,U_2}^{\mathrm{LF}}&\simeq 2(\epsilon_{12}+\epsilon_{23}+\epsilon_{31}).
\end{align}
\begingroup\compactdisplay
\begin{align}
 &\delta\ln R_{U_2}^{+|\times,\mathrm{HF}}\simeq \delta\ln|\Lambda|^2\nonumber\\
 &\quad{}+\frac{u\cot(u/2)}{33.2+34.5\cos u+5.54\cos 2u}\Big\{\nonumber\\
 &\quad{}(\epsilon_{12}+\epsilon_{31})[4.31+5.54\cos 2u]\nonumber\\
 &\quad{}+\epsilon_{23}[1.23+46.7\cos u+5.54\cos 2u]\Big\},\nonumber\\
 &\delta\ln P_{n,U_2}^{\mathrm{HF}}\simeq \delta\ln|\Lambda|^2+\frac{u\cot(u/2)}{4+4\cos u+\cos 2u}\Big\{\nonumber\\
 &\quad{}2\cos^2u\,(\epsilon_{12}+\epsilon_{31})\nonumber\\
 &\quad{}+\epsilon_{23}[4\cos u+\cos 2u]\Big\}.
\end{align}
\endgroup
Cycling the arm indices gives the corrections for $V_2$ and $W_2$.

For $U_2,V_2,W_2$ the NRMSEs in the lower band are $0.87\%$, $0.43\%$ and $0.29\%$, respectively. In the upper band they are $1.79$--$21.37\%$, $3.01$--$27.85\%$ and $0.47$--$6.24\%$.

For $U_2$ the LF correction to the strain PSD is $-(\epsilon_{12}+\epsilon_{31})=-0.90\%$. The arm $23$ drops out of this correction. At high frequencies $\delta\ln|\Lambda|^2$ cancels from the strain PSD, but the phase shifts on all three arms contribute. Their different weights account for the dependence of the upper-band error on the choice of Relay combination.

\subsubsection{Sensitivity curves of \texorpdfstring{$\mathcal{A},\mathcal{E},\mathcal{T}$}{A,E,T}}

\armcase{Unequal arms}

The generator $\gamma_1$ enters $U_1$ with weight $D_{23}$ and $V_1$ with weight $-1$. Keeping this phase and those of the other generators gives the cross-spectra
\begin{align}
 &R_{U_1V_1}^{+|\times}=R_{\beta_1\gamma_1}^{+|\times}-D_{31}^*R_{\alpha_1\beta_1}^{+|\times}\nonumber\\
 &\quad{}-D_{23}R_{\gamma_1}^{+|\times}+D_{23}D_{31}^*R_{\gamma_1\alpha_1}^{+|\times},\nonumber\\
 &P_{n,U_1V_1}=P_{n,\beta_1\gamma_1}-D_{31}^*P_{n,\alpha_1\beta_1}\nonumber\\
 &\quad{}-D_{23}P_{n,\gamma_1}+D_{23}D_{31}^*P_{n,\gamma_1\alpha_1}.
 \label{eq:relay-cross-1}
\end{align}
Cyclic permutations give the $V_1W_1$ and $W_1U_1$ cross-spectra. From Eq.~\eqref{eq:fixed-cross-spectra} we obtain the channel responses and noise PSDs,
\begin{align}
 &R_{\mathcal A_1}^{+|\times}=\tfrac12\big(R_{U_1}^{+|\times}+R_{W_1}^{+|\times}\big)-\operatorname{Re}R_{W_1U_1}^{+|\times},\nonumber\\
 &P_{n,\mathcal A_1}=\tfrac12\big(P_{n,U_1}+P_{n,W_1}\big)-\operatorname{Re}P_{n,W_1U_1}.
 \label{eq:relay-fixed-a}\displaybreak[1]\\[3pt]
 &R_{\mathcal E_1}^{+|\times}=\tfrac16\big(R_{U_1}^{+|\times}+4R_{V_1}^{+|\times}+R_{W_1}^{+|\times}\big)\nonumber\\
 &\quad{}+\tfrac13\operatorname{Re}\big(R_{W_1U_1}^{+|\times}-2R_{U_1V_1}^{+|\times}-2R_{V_1W_1}^{+|\times}\big),\nonumber\\
 &P_{n,\mathcal E_1}=\tfrac16\big(P_{n,U_1}+4P_{n,V_1}+P_{n,W_1}\big)\nonumber\\
 &\quad{}+\tfrac13\operatorname{Re}\big(P_{n,W_1U_1}-2P_{n,U_1V_1}-2P_{n,V_1W_1}\big).
 \label{eq:relay-fixed-e}\displaybreak[1]\\[3pt]
 &R_{\mathcal T_1}^{+|\times}=\tfrac13\big(R_{U_1}^{+|\times}+R_{V_1}^{+|\times}+R_{W_1}^{+|\times}\big)\nonumber\\
 &\quad{}+\tfrac23\operatorname{Re}\big(R_{U_1V_1}^{+|\times}+R_{V_1W_1}^{+|\times}+R_{W_1U_1}^{+|\times}\big),\nonumber\\
 &P_{n,\mathcal T_1}=\tfrac13\big(P_{n,U_1}+P_{n,V_1}+P_{n,W_1}\big)\nonumber\\
 &\quad{}+\tfrac23\operatorname{Re}\big(P_{n,U_1V_1}+P_{n,V_1W_1}+P_{n,W_1U_1}\big).
 \label{eq:relay-fixed-t}
\end{align}
As for the Sagnac combinations, the circuit factor $\Lambda$ multiplies all three Relay combinations. The responses and noise PSDs of the fixed channels therefore satisfy
\begin{align}
 R_{\mathcal A_2}^{+|\times}&=|\Lambda|^2 R_{\mathcal A_1}^{+|\times},&
 P_{n,\mathcal A_2}&=|\Lambda|^2 P_{n,\mathcal A_1},\nonumber\\
 R_{\mathcal E_2}^{+|\times}&=|\Lambda|^2 R_{\mathcal E_1}^{+|\times},&
 P_{n,\mathcal E_2}&=|\Lambda|^2 P_{n,\mathcal E_1},\nonumber\\
 R_{\mathcal T_2}^{+|\times}&=|\Lambda|^2 R_{\mathcal T_1}^{+|\times},&
 P_{n,\mathcal T_2}&=|\Lambda|^2 P_{n,\mathcal T_1}.
\end{align}
Substitution into Eq.~\eqref{eq:fixed-psd} gives
\begin{align}
 S_{n,\mathcal A_2}^{+|\times}&=S_{n,\mathcal A_1}^{+|\times}=\frac{P_{n,\mathcal A_1}}{R_{\mathcal A_1}^{+|\times}},\nonumber\\
 S_{n,\mathcal E_2}^{+|\times}&=S_{n,\mathcal E_1}^{+|\times}=\frac{P_{n,\mathcal E_1}}{R_{\mathcal E_1}^{+|\times}},\nonumber\\
 S_{n,\mathcal T_2}^{+|\times}&=S_{n,\mathcal T_1}^{+|\times}=\frac{P_{n,\mathcal T_1}}{R_{\mathcal T_1}^{+|\times}}.
 \label{eq:relay-fixed-ratio}
\end{align}
In the Relay triplet the two difference channels can have correlated noises even for equal arms. In this limit Eqs.~\eqref{eq:relay-cross-1} and~\eqref{eq:fixed-basis} give
\begin{align}
 \operatorname{Im}P_{n,U_1V_1}
 &=\sin u\,(P_{n,\alpha_1}-P_{n,\alpha_1\beta_1}),\nonumber\\
 P_{n,\mathcal A_1\mathcal E_1}&=i\sqrt{3}\,\operatorname{Im}P_{n,U_1V_1}.
 \label{eq:relay-equal-cross}
\end{align}
The response cross-spectra have the same form, so Eqs.~\eqref{eq:equal-differences} and~\eqref{eq:network-sensitivity} still apply.

\armcase{Arm-length perturbations}

For the fixed channels of \((U_2,V_2,W_2)\) the LF and HF corrections are
\begin{align}
 \delta\ln R_{\mathcal A_2}^{+|\times,\mathrm{LF}}&\simeq \tfrac{1}{3}(7\epsilon_{12}+7\epsilon_{23}+10\epsilon_{31}),\nonumber\\
 \delta\ln P_{n,\mathcal A_2}^{\mathrm{LF}}&\simeq 2(\epsilon_{12}+\epsilon_{23}+\epsilon_{31}).
\end{align}
\begingroup\compactdisplay
\begin{align}
 &\delta\ln R_{\mathcal A_2}^{+|\times,\mathrm{HF}}\simeq \delta\ln|\Lambda|^2\nonumber\\
 &\quad{}+\frac{u\cot(u/2)}{38.3+28.6\cos u-7.89\cos 2u-2.85\cos 3u}\Big\{\nonumber\\
 &\quad{}\epsilon_{12}[-8.43+35\cos u-2.19\cos 2u-5.7\cos 3u]\nonumber\\
 &\quad{}+\epsilon_{23}[5.46+27.5\cos u-11.4\cos 2u-2.85\cos 3u]\nonumber\\
 &\quad{}+\epsilon_{31}[5.46+9.08\cos u\nonumber\\
 &\qquad{}+7.01\cos 2u-2.85\cos 3u]\Big\},\nonumber\\
 &\delta\ln P_{n,\mathcal A_2}^{\mathrm{HF}}\simeq \delta\ln|\Lambda|^2+\frac{u\cot(u/2)}{9+8\cos u+\cos 2u}\Big\{\nonumber\\
 &\quad{}\epsilon_{12}[-1+6\cos u+\cos 2u]\nonumber\\
 &\quad{}+\epsilon_{23}[2(1+2\cos u)]\nonumber\\
 &\quad{}+\epsilon_{31}[2\cos u(1+2\cos u)]\Big\}.
\end{align}
\endgroup
\begin{align}
 \delta\ln R_{\mathcal E_2}^{+|\times,\mathrm{LF}}&\simeq 3\epsilon_{12}+3\epsilon_{23}+2\epsilon_{31},\nonumber\\
 \delta\ln P_{n,\mathcal E_2}^{\mathrm{LF}}&\simeq 2(\epsilon_{12}+\epsilon_{23}+\epsilon_{31}).
\end{align}
\begingroup\compactdisplay
\begin{align}
 &\delta\ln R_{\mathcal E_2}^{+|\times,\mathrm{HF}}\simeq \delta\ln|\Lambda|^2\nonumber\\
 &\quad{}+\frac{u\cot(u/2)}{76.6+57.1\cos u-15.8\cos 2u-5.7\cos 3u}\Big\{\nonumber\\
 &\quad{}\epsilon_{12}[20.2+25.4\cos u-4.39\cos 2u-3.8\cos 3u]\nonumber\\
 &\quad{}+\epsilon_{23}[-7.6+40.5\cos u+14\cos 2u-9.5\cos 3u]\nonumber\\
 &\quad{}+\epsilon_{31}[-7.6+77.3\cos u\nonumber\\
 &\qquad{}-22.8\cos 2u-9.5\cos 3u]\Big\},\nonumber\\
 &\delta\ln P_{n,\mathcal E_2}^{\mathrm{HF}}\simeq \delta\ln|\Lambda|^2+\frac{u\cot(u/2)}{9+8\cos u+\cos 2u}\Big\{\nonumber\\
 &\quad{}\epsilon_{12}[3+2\cos u+\cos 2u]\nonumber\\
 &\quad{}+\epsilon_{23}[4\cos u+2\cos 2u]\nonumber\\
 &\quad{}+6\cos u\,\epsilon_{31}\Big\}.
\end{align}
\endgroup
\begin{align}
 \delta\ln R_{\mathcal T_2}^{+|\times,\mathrm{LF}}&\simeq 4(\epsilon_{12}+\epsilon_{23}+\epsilon_{31}),\nonumber\\
 \delta\ln P_{n,\mathcal T_2}^{\mathrm{LF}}&\simeq \tfrac{8}{3}(\epsilon_{12}+\epsilon_{23}+\epsilon_{31}).
\end{align}
\begingroup\compactdisplay
\begin{align}
 &\delta\ln R_{\mathcal T_2}^{+|\times,\mathrm{HF}}\simeq \delta\ln|\Lambda|^2\nonumber\\
 &\;{}-\frac{u\cot(u/2)(2.46-6.25\cos u-2.67\cos 2u)}{(1+2\cos u)(4.46+2\cos u)}\sum_{\rm cyc}\epsilon_{ij},\nonumber\\
 &\delta\ln P_{n,\mathcal T_2}^{\mathrm{HF}}\simeq \delta\ln|\Lambda|^2\nonumber\\
 &\quad{}-\frac{u\cot(u/2)(1-2\cos u)}{1+2\cos u}\sum_{\rm cyc}\epsilon_{ij}.
\end{align}
\endgroup
For $\mathcal A_2,\mathcal E_2,\mathcal T_2$ the NRMSEs in the lower band are $0.91\%$, $0.43\%$ and $98.95$--$100.00\%$, respectively. In the upper band they are $1.16$--$14.74\%$, $2.83$--$20.90\%$ and $3.52$--$10.42\%$.

The leading LF corrections to the $\mathcal A_2$ and $\mathcal E_2$ strain PSDs are interchanged relative to those of the preceding four families. In the Relay sum the quadratic correction to the $\mathcal T_2$ response scales as $f^{10}$ and dominates the equal-arm term of order $f^{12}$ at low frequencies. This explains the large lower-band error in $\mathcal T_2$.

\subsection{Symmetric Sagnac combinations \texorpdfstring{$(\zeta)$}{(zeta)}}

In the symmetric Sagnac combination $\zeta_1$ each spacecraft compares the two incoming beams. The three differences are delayed by the light-travel times on the opposite arms (Fig.~\ref{fig:paths}). A cyclic permutation merely reorders the terms in Eq.~\eqref{eq:zeta-links}, so there is only one first-generation combination~\cite{Zhang:eq}.

\subsubsection{Sensitivity curves of \texorpdfstring{$\zeta$}{zeta}}

\armcase{Unequal arms}

Equations~\eqref{eq:zeta-response} and~\eqref{eq:zeta-noise} give the response and noise PSD of $\zeta_1$. The second-generation construction in Ref.~\cite{Zhang:eq} singles out $\mathrm{SC}_1$ through $M_1$ and $\Delta_1$. The three choices of vertex give
\begin{align}
 \zeta_2^{(1)}&=\Lambda M_1(\zeta_1+\Delta_1\alpha_1),\nonumber\\
 \zeta_2^{(2)}&=\Lambda M_2(\zeta_1+\Delta_2\beta_1),\nonumber\\
 \zeta_2^{(3)}&=\Lambda M_3(\zeta_1+\Delta_3\gamma_1).
 \label{eq:zeta-three}
\end{align}
The superscript specifies the vertex. For $\zeta_2^{(1)}$ the interference of $\zeta_1$ with $\alpha_1$ gives
\begin{align}
 R_{\zeta_2^{(1)}}^{+|\times}={}&|\Lambda M_1|^2\big[R_{\zeta_1}^{+|\times}+|\Delta_1|^2 R_{\alpha_1}^{+|\times}\nonumber\\
 &\qquad+2\operatorname{Re}(\Delta_1) R_{\alpha_1\zeta_1}^{+|\times}\big],\nonumber\\
 P_{n,\zeta_2^{(1)}}={}&|\Lambda M_1|^2\big[P_{n,\zeta_1}+|\Delta_1|^2 P_{n,\alpha_1}\nonumber\\
 &\qquad+2\operatorname{Re}(\Delta_1) P_{n,\alpha_1\zeta_1}\big].
 \label{eq:power-zeta-cross}
\end{align}
Cycling the spacecraft labels gives the spectra at the other two vertices. The factor $|\Lambda M_i|^2$ cancels from each ratio, while the contributions of $\Delta_i$ remain. The strain PSDs are
\begin{align}
 S_{n,\zeta_1}^{+|\times}&=\frac{P_{n,\zeta_1}}{R_{\zeta_1}^{+|\times}},\qquad
 S^{+|\times}_{n,\zeta^{(i)}_2}=\frac{P_{n,\zeta^{(i)}_2}}{R^{+|\times}_{\zeta^{(i)}_2}},
 \quad i=1,2,3 .
\end{align}

\armcase{Arm-length perturbations}

For \(\zeta_2^{(1)}\), the LF and HF corrections are
\begin{align}
 \delta\ln R_{\zeta_2^{(1)}}^{+|\times,\mathrm{LF}}&\simeq \tfrac{1}{3}(13\epsilon_{12}+10\epsilon_{23}+13\epsilon_{31}),\nonumber\\
 \delta\ln P_{n,\zeta_2^{(1)}}^{\mathrm{LF}}&\simeq 3\epsilon_{12}+2\epsilon_{23}+3\epsilon_{31}.
\end{align}
\begingroup\compactdisplay
\begin{align}
 &\delta\ln R_{\zeta_2^{(1)}}^{+|\times,\mathrm{HF}}\simeq \delta\ln|\Lambda|^2+\delta\ln|M_1|^2+\frac{u\sin u}{6+2.69\cos u}\Big\{\nonumber\\
 &\quad{}-0.897\,\epsilon_{12}\nonumber\\
 &\quad{}+\epsilon_{23}[8.9+13.4\cos u+9.79\cos 2u+1.79\cos 3u]\nonumber\\
 &\quad{}-\epsilon_{31}[10.7+13.4\cos u\nonumber\\
 &\qquad{}+9.79\cos 2u+1.79\cos 3u]\Big\},\nonumber\\
 &\delta\ln P_{n,\zeta_2^{(1)}}^{\mathrm{HF}}\simeq \delta\ln|\Lambda|^2+\delta\ln|M_1|^2\nonumber\\
 &\quad{}+\frac{4u\sin u\cos u(1+2\cos u)}{3}(\epsilon_{23}-\epsilon_{31}).
\end{align}
\endgroup
Cycling the arm indices gives the corrections for $\zeta_2^{(2)}$ and $\zeta_2^{(3)}$.

For $\zeta_2^{(1)},\zeta_2^{(2)},\zeta_2^{(3)}$ the NRMSE is $99.65$--$100.00\%$ in the lower band for each combination. In the upper band the NRMSEs are $6.13$--$11.84\%$, $5.34$--$11.03\%$ and $4.34$--$9.25\%$, respectively.

For each vertex the linear LF correction to the strain PSD is $-\tfrac43(\epsilon_{12}+\epsilon_{23}+\epsilon_{31})=-0.53\%$. The large lower-band error comes from the term quadratic in the arm differences. It contributes to the response at order $f^{10}$ and dominates the equal-arm term of order $f^{12}$ at sufficiently low frequencies.

\subsubsection{Sensitivity curves of \texorpdfstring{$\mathcal{A},\mathcal{E},\mathcal{T}$}{A,E,T}}

\armcase{Unequal arms}

In the first generation all three entries of the triplet are $\zeta_1$. The two difference channels vanish and $\mathcal T_1=\sqrt3\,\zeta_1$. Their responses and noise PSDs are
\begin{align}
 R_{\mathcal A_1}^{+|\times}=R_{\mathcal E_1}^{+|\times}&=0,\qquad
 P_{n,\mathcal A_1}=P_{n,\mathcal E_1}=0,\nonumber\\
 R_{\mathcal T_1}^{+|\times}&=3R_{\zeta_1}^{+|\times},\qquad
 P_{n,\mathcal T_1}=3P_{n,\zeta_1}.
 \label{eq:sym-fixed-first}
\end{align}
The strain PSDs of $\mathcal A_1$ and $\mathcal E_1$ are undefined. For $\mathcal T_1$, Eq.~\eqref{eq:fixed-psd} gives
\begin{equation}
 S_{n,\mathcal T_1}^{+|\times}=\frac{P_{n,\zeta_1}}{R_{\zeta_1}^{+|\times}}
 =S_{n,\zeta_1}^{+|\times}.
\end{equation}
In the second generation the three combinations in Eq.~\eqref{eq:zeta-three} generally differ. For the first two vertices Eq.~\eqref{eq:triplet-cross} gives
\begin{align}
 &R_{\zeta_2^{(1)}\zeta_2^{(2)}}^{+|\times}=|\Lambda|^2 M_1M_2^*\big[R_{\zeta_1}^{+|\times}\nonumber\\
 &\quad{}+\Delta_1R_{\alpha_1\zeta_1}^{+|\times}+\Delta_2^*R_{\beta_1\zeta_1}^{+|\times}+\Delta_1\Delta_2^*R_{\alpha_1\beta_1}^{+|\times}\big],\nonumber\\
 &P_{n,\zeta_2^{(1)}\zeta_2^{(2)}}=|\Lambda|^2 M_1M_2^*\big[P_{n,\zeta_1}\nonumber\\
 &\quad{}+\Delta_1P_{n,\alpha_1\zeta_1}+\Delta_2^*P_{n,\beta_1\zeta_1}+\Delta_1\Delta_2^*P_{n,\alpha_1\beta_1}\big].
 \label{eq:sym-cross-2}
\end{align}
Cycling the spacecraft labels and vertex superscripts together gives the other two pairs. From Eq.~\eqref{eq:fixed-cross-spectra} we obtain the channel responses and noise PSDs,
\begin{align}
 &R_{\mathcal A_2}^{+|\times}=\tfrac12\big(R_{\zeta_2^{(1)}}^{+|\times}+R_{\zeta_2^{(3)}}^{+|\times}\big)\nonumber\\
 &\quad{}-\operatorname{Re}R_{\zeta_2^{(3)}\zeta_2^{(1)}}^{+|\times},\nonumber\\
 &P_{n,\mathcal A_2}=\tfrac12\big(P_{n,\zeta_2^{(1)}}+P_{n,\zeta_2^{(3)}}\big)\nonumber\\
 &\quad{}-\operatorname{Re}P_{n,\zeta_2^{(3)}\zeta_2^{(1)}}.
 \label{eq:sym-fixed-a}\displaybreak[1]\\[3pt]
 &R_{\mathcal E_2}^{+|\times}=\tfrac16\big(R_{\zeta_2^{(1)}}^{+|\times}+4R_{\zeta_2^{(2)}}^{+|\times}+R_{\zeta_2^{(3)}}^{+|\times}\big)\nonumber\\
 &\quad{}+\tfrac13\operatorname{Re}\big(R_{\zeta_2^{(3)}\zeta_2^{(1)}}^{+|\times}-2R_{\zeta_2^{(1)}\zeta_2^{(2)}}^{+|\times}-2R_{\zeta_2^{(2)}\zeta_2^{(3)}}^{+|\times}\big),\nonumber\\
 &P_{n,\mathcal E_2}=\tfrac16\big(P_{n,\zeta_2^{(1)}}+4P_{n,\zeta_2^{(2)}}+P_{n,\zeta_2^{(3)}}\big)\nonumber\\
 &\quad{}+\tfrac13\operatorname{Re}\big(P_{n,\zeta_2^{(3)}\zeta_2^{(1)}}-2P_{n,\zeta_2^{(1)}\zeta_2^{(2)}}-2P_{n,\zeta_2^{(2)}\zeta_2^{(3)}}\big).
 \label{eq:sym-fixed-e}\displaybreak[1]\\[3pt]
 &R_{\mathcal T_2}^{+|\times}=\tfrac13\big(R_{\zeta_2^{(1)}}^{+|\times}+R_{\zeta_2^{(2)}}^{+|\times}+R_{\zeta_2^{(3)}}^{+|\times}\big)\nonumber\\
 &\quad{}+\tfrac23\operatorname{Re}\big(R_{\zeta_2^{(1)}\zeta_2^{(2)}}^{+|\times}+R_{\zeta_2^{(2)}\zeta_2^{(3)}}^{+|\times}+R_{\zeta_2^{(3)}\zeta_2^{(1)}}^{+|\times}\big),\nonumber\\
 &P_{n,\mathcal T_2}=\tfrac13\big(P_{n,\zeta_2^{(1)}}+P_{n,\zeta_2^{(2)}}+P_{n,\zeta_2^{(3)}}\big)\nonumber\\
 &\quad{}+\tfrac23\operatorname{Re}\big(P_{n,\zeta_2^{(1)}\zeta_2^{(2)}}+P_{n,\zeta_2^{(2)}\zeta_2^{(3)}}+P_{n,\zeta_2^{(3)}\zeta_2^{(1)}}\big).
 \label{eq:sym-fixed-t}
\end{align}
Substitution into Eq.~\eqref{eq:fixed-psd} gives the strain PSDs of the three channels,
\begingroup\compactdisplay
\begin{equation}
 S_{n,\mathcal A_2}^{+|\times}=\frac{P_{n,\mathcal A_2}}{R_{\mathcal A_2}^{+|\times}},\;
 S_{n,\mathcal E_2}^{+|\times}=\frac{P_{n,\mathcal E_2}}{R_{\mathcal E_2}^{+|\times}},\;
 S_{n,\mathcal T_2}^{+|\times}=\frac{P_{n,\mathcal T_2}}{R_{\mathcal T_2}^{+|\times}}.
\end{equation}
\endgroup
For unequal arms the vertex dependence of $M_i$ and $\Delta_i$ changes the strain sensitivity of the sum and gives nonzero signals in the two differences. To see why the difference channels vanish for equal arms, we set $u_{12}=u_{23}=u_{31}=u$ in Eq.~\eqref{eq:zeta-three} and obtain
\begin{align}
 \zeta^{(1)}_{2,\rm eq}=\zeta^{(2)}_{2,\rm eq}=\zeta^{(3)}_{2,\rm eq}
 &=(1-e^{-3iu})(1-e^{-6iu})\nonumber\\[-2pt]
 &\quad\times(1-e^{-4iu})\zeta_{1,\rm eq}.
\end{align}
Thus $\mathcal A_{2,\rm eq}=\mathcal E_{2,\rm eq}=0$ and $\mathcal T_{2,\rm eq}=\sqrt3\,\zeta^{(1)}_{2,\rm eq}$. At fixed frequency the leading amplitudes of $\mathcal A_2$ and $\mathcal E_2$ are linear in the arm differences. Their responses and noise PSDs therefore start at second order.

\armcase{Arm-length perturbations}

For \(\mathcal T_2(\zeta_2^{(1)},\zeta_2^{(2)},\zeta_2^{(3)})\), the LF and HF corrections are
\begin{align}
 \delta\ln R_{\mathcal T_2}^{+|\times,\mathrm{LF}}&\simeq 4(\epsilon_{12}+\epsilon_{23}+\epsilon_{31}),\nonumber\\
 \delta\ln P_{n,\mathcal T_2}^{\mathrm{LF}}&\simeq \tfrac{8}{3}(\epsilon_{12}+\epsilon_{23}+\epsilon_{31}).
\end{align}
\begingroup\compactdisplay
\begin{align}
 &\delta\ln R_{\mathcal T_2}^{+|\times,\mathrm{HF}}\simeq \delta\ln|\Lambda|^2+\tfrac13\sum_{i=1}^3\delta\ln|M_i|^2\nonumber\\
 &\quad{}-\frac{0.149u\sin u}{1+0.448\cos u}\sum_{\rm cyc}\epsilon_{ij},\nonumber\\
 &\delta\ln P_{n,\mathcal T_2}^{\mathrm{HF}}\simeq \delta\ln|\Lambda|^2+\tfrac13\sum_{i=1}^3\delta\ln|M_i|^2.
\end{align}
\endgroup
For $\mathcal A_2$ and $\mathcal E_2$ both equal-arm spectra vanish, so a fractional change is undefined. We can instead give their leading frequency dependence. For the arm lengths in Eq.~\eqref{eq:example-shapes} and the noise PSDs in Table~\ref{tab:link-noises}, we find as $f\to0$
\begin{equation}
 R^{+|\times}_{\mathcal A_2|\mathcal E_2}\propto f^{10},\qquad
 P_{n,\mathcal A_2|\mathcal E_2}\propto f^4,\qquad
 S_{n,\mathcal A_2|\mathcal E_2}^{+|\times}\propto f^{-6}.
\end{equation}

For $\mathcal T_2$ the NRMSE is $99.65$--$100.00\%$ in the lower band and $5.55$--$9.77\%$ in the upper band. The two difference channels have no equal-arm strain PSD to use as a reference in either band.

The linear LF correction to the $\mathcal T_2$ strain PSD is again $-0.53\%$. As for the individual combinations, the quadratic term of order $f^{10}$ dominates the equal-arm response of order $f^{12}$ at low frequencies. In the HF limit the circuit term and the mean of the three round-trip terms cancel from the strain PSD, leaving only the phase correction to the response.

\normalsize\setlength{\jot}{3pt}
\section{Comparison of the sensitivity curves}
\label{sec:noise}

We compare the full unequal- and equal-arm sensitivity curves of second-generation TDI for LISA, Taiji and TianQin using Eq.~\eqref{eq:example-shapes} and the noise PSDs in Table~\ref{tab:link-noises}. Table~\ref{tab:band-nrmse} gives the strain-PSD NRMSEs. Dashes indicate the two symmetric Sagnac channels $\mathcal A_2,\mathcal E_2$ that vanish for equal arms. The 18 combinations and 16 remaining channels give 102 comparisons per band.

In each band we use the trapezoidal rule with $262\,145$ points equally spaced in $\ln f$. Repeating the calculation with $131\,073$ points changes the NRMSEs by less than $3.1\times10^{-8}$ and $3.9\times10^{-6}$ percentage points in the lower and upper bands, respectively.

\begin{table*}[!t]
\centering\small
\renewcommand{\arraystretch}{.91}
\renewcommand{\tdiTableRow}{\specialrule{.22pt}{.04ex}{.04ex}}
\caption{NRMSEs (\%) of the second-generation strain PSDs for the unequal arms in Eq.~\eqref{eq:example-shapes} relative to the equal-arm strain PSDs. A dash denotes a channel that vanishes for equal arms.}\label{tab:band-nrmse}
\begin{tabular}{lrrrrrr}\tdiTableTop
 & \multicolumn{3}{c}{$10^{-4}$--$0.1$ Hz} & \multicolumn{3}{c}{$0.1$--$1$ Hz}\\
\cline{2-4}\cline{5-7}
TDI combination or channel & LISA & Taiji & TianQin & LISA & Taiji & TianQin \\ \tdiTableHead
$X_{2}$ & 0.38 & 0.38 & 0.38 & 15.48 & 19.03 & 8.09 \\ \tdiTableRow
$Y_{2}$ & 0.91 & 0.91 & 0.91 & 11.76 & 12.73 & 8.02 \\ \tdiTableRow
$Z_{2}$ & 0.21 & 0.21 & 0.21 & 17.08 & 19.98 & 11.31 \\ \tdiTableRow
$\mathcal A_{2}(X_{2},Y_{2},Z_{2})$ & 0.43 & 0.43 & 0.43 & 11.96 & 14.82 & 8.55 \\ \tdiTableRow
$\mathcal E_{2}(X_{2},Y_{2},Z_{2})$ & 0.91 & 0.91 & 0.91 & 12.67 & 13.22 & 19.16 \\ \tdiTableRow
$\mathcal T_{2}(X_{2},Y_{2},Z_{2})$ & 100.00 & 100.00 & 100.00 & 47.26 & 47.60 & 95.05 \\ \tdiTableRow
$\alpha_{2}$ & 0.47 & 0.47 & 0.47 & 6.75 & 8.69 & 0.87 \\ \tdiTableRow
$\beta_{2}$ & 1.00 & 1.00 & 1.01 & 11.19 & 13.49 & 1.77 \\ \tdiTableRow
$\gamma_{2}$ & 0.20 & 0.20 & 0.21 & 8.37 & 12.19 & 0.75 \\ \tdiTableRow
$\mathcal A_{2}(\alpha_{2},\beta_{2},\gamma_{2})$ & 0.43 & 0.43 & 0.43 & 17.00 & 19.07 & 1.37 \\ \tdiTableRow
$\mathcal E_{2}(\alpha_{2},\beta_{2},\gamma_{2})$ & 0.91 & 0.91 & 0.91 & 15.10 & 17.83 & 3.04 \\ \tdiTableRow
$\mathcal T_{2}(\alpha_{2},\beta_{2},\gamma_{2})$ & 97.84 & 96.92 & 99.99 & 9.33 & 11.85 & 1.76 \\ \tdiTableRow
$E_{2}$ & 0.39 & 0.39 & 0.39 & 9.70 & 10.84 & 1.68 \\ \tdiTableRow
$F_{2}$ & 0.91 & 0.91 & 0.91 & 20.00 & 22.39 & 2.77 \\ \tdiTableRow
$G_{2}$ & 0.20 & 0.20 & 0.20 & 9.84 & 9.40 & 0.50 \\ \tdiTableRow
$\mathcal A_{2}(E_{2},F_{2},G_{2})$ & 0.43 & 0.43 & 0.43 & 28.71 & 28.53 & 6.35 \\ \tdiTableRow
$\mathcal E_{2}(E_{2},F_{2},G_{2})$ & 0.91 & 0.91 & 0.91 & 27.71 & 27.81 & 12.40 \\ \tdiTableRow
$\mathcal T_{2}(E_{2},F_{2},G_{2})$ & 100.00 & 100.00 & 100.00 & 11.45 & 12.50 & 22.87 \\ \tdiTableRow
$P_{2}$ & 0.39 & 0.39 & 0.39 & 11.03 & 12.60 & 1.74 \\ \tdiTableRow
$Q_{2}$ & 0.91 & 0.91 & 0.91 & 16.15 & 19.30 & 2.83 \\ \tdiTableRow
$R_{2}$ & 0.20 & 0.19 & 0.20 & 19.68 & 21.23 & 0.50 \\ \tdiTableRow
$\mathcal A_{2}(P_{2},Q_{2},R_{2})$ & 0.43 & 0.43 & 0.43 & 29.70 & 29.30 & 6.34 \\ \tdiTableRow
$\mathcal E_{2}(P_{2},Q_{2},R_{2})$ & 0.91 & 0.91 & 0.91 & 31.31 & 31.80 & 12.02 \\ \tdiTableRow
$\mathcal T_{2}(P_{2},Q_{2},R_{2})$ & 100.00 & 100.00 & 100.00 & 13.83 & 13.75 & 29.36 \\ \tdiTableRow
$U_{2}$ & 0.87 & 0.87 & 0.87 & 21.37 & 20.68 & 1.79 \\ \tdiTableRow
$V_{2}$ & 0.43 & 0.43 & 0.43 & 23.77 & 27.85 & 3.01 \\ \tdiTableRow
$W_{2}$ & 0.29 & 0.29 & 0.29 & 5.32 & 6.24 & 0.47 \\ \tdiTableRow
$\mathcal A_{2}(U_{2},V_{2},W_{2})$ & 0.91 & 0.91 & 0.91 & 13.13 & 14.74 & 1.16 \\ \tdiTableRow
$\mathcal E_{2}(U_{2},V_{2},W_{2})$ & 0.43 & 0.43 & 0.43 & 18.57 & 20.90 & 2.83 \\ \tdiTableRow
$\mathcal T_{2}(U_{2},V_{2},W_{2})$ & 99.27 & 98.95 & 100.00 & 8.34 & 10.42 & 3.52 \\ \tdiTableRow
$\zeta_{2}^{(1)}$ & 99.75 & 99.65 & 100.00 & 9.07 & 11.84 & 6.13 \\ \tdiTableRow
$\zeta_{2}^{(2)}$ & 99.75 & 99.65 & 100.00 & 7.72 & 11.03 & 5.34 \\ \tdiTableRow
$\zeta_{2}^{(3)}$ & 99.75 & 99.65 & 100.00 & 4.34 & 6.38 & 9.25 \\ \tdiTableRow
$\mathcal A_{2}(\zeta_{2}^{(1)},\zeta_{2}^{(2)},\zeta_{2}^{(3)})$ & -- & -- & -- & -- & -- & -- \\ \tdiTableRow
$\mathcal E_{2}(\zeta_{2}^{(1)},\zeta_{2}^{(2)},\zeta_{2}^{(3)})$ & -- & -- & -- & -- & -- & -- \\ \tdiTableRow
$\mathcal T_{2}(\zeta_{2}^{(1)},\zeta_{2}^{(2)},\zeta_{2}^{(3)})$ & 99.75 & 99.65 & 100.00 & 7.18 & 9.77 & 5.55 \\ \tdiTableBottom
\end{tabular}
\par\vspace{.7\baselineskip}
\caption{Ratio of the equal-arm to the unequal-arm strain sensitivity, $\sqrt{S_{n,\mathrm{eq}}^{+|\times}/S_n^{+|\times}}$, for LISA with the arm lengths in Eq.~\eqref{eq:example-shapes}. Each row gives the first combination in the triplet and the three fixed channels. A dash denotes a channel that vanishes for equal arms.}
\label{tab:asd-ratios}
\begin{tabular}{@{}lcccc@{\hspace{1.8em}}cccc@{}}
\tdiTableTop
&\multicolumn{4}{c}{Low frequency, $f=1\,\mathrm{mHz}$ ($u=0.0524$)}
&\multicolumn{4}{c}{High frequency, $u=30$ ($f=0.573\,\mathrm{Hz}$)}\\
\cmidrule(lr){2-5}\cmidrule(lr){6-9}
Triplet & Combination & $\mathcal A$ & $\mathcal E$ & $\mathcal T$
& Combination & $\mathcal A$ & $\mathcal E$ & $\mathcal T$\\ \tdiTableHead

$(X_2,Y_2,Z_2)$ & 0.998 & 0.998 & 1.005 & \textbf{801} & 0.978 & 0.960 & 1.047 & 0.986\\ \tdiTableRow

$(\alpha_2,\beta_2,\gamma_2)$ & 0.998 & 0.998 & 1.005 & 1.236 & 0.959 & 0.956 & 1.027 & 0.997\\ \tdiTableRow

$(E_2,F_2,G_2)$ & 0.998 & 0.998 & 1.005 & 40.99 & 0.970 & 0.969 & 1.050 & 0.977\\ \tdiTableRow

$(P_2,Q_2,R_2)$ & 0.998 & 0.998 & 1.005 & 41.12 & 1.017 & 0.979 & 1.061 & 1.000\\ \tdiTableRow

$(U_2,V_2,W_2)$ & 1.004 & 1.005 & 0.998 & 1.602 & 1.022 & 1.014 & 0.968 & 0.998\\ \tdiTableRow

$(\zeta_2^{(1)},\zeta_2^{(2)},\zeta_2^{(3)})$ & 2.378 & -- & -- & 2.377 & 0.990 & -- & -- & 0.999\\ \tdiTableBottom
\end{tabular}
\end{table*}

In the upper band 59 of the 102 NRMSEs exceed $10\%$. The Michelson $\mathcal T_2$ channel illustrates how the arm length determines which frequencies contribute most to this error. For LISA and Taiji the NRMSEs are $47.26\%$ and $47.60\%$, respectively. In both cases frequencies above $0.5\,\mathrm{Hz}$ contribute more than $94\%$ of the numerator in Eq.~\eqref{eq:nrmse}.

The phase shifts $u\epsilon_{ij}$ change the interference among $X_2,Y_2,Z_2$. They also separate the zeros of the factors $M_i$. For equal-arm LISA all three factors vanish at $u=16\pi$ ($0.95934\,\mathrm{Hz}$). For the arm lengths in Eq.~\eqref{eq:example-shapes} their zeros shift to $0.95504$, $0.96126$ and $0.95790\,\mathrm{Hz}$, respectively. If we set the $M_i$ equal and retain all other unequal-arm delays, the common factor cancels from the strain PSD. The NRMSEs then reduce to those of $\mathcal T_1$, $42.81\%$ for LISA and $42.32\%$ for Taiji. Much of the difference is thus already present in the first generation.

For TianQin the Michelson $\mathcal T_2$ NRMSE reaches $95.05\%$. Its shorter arms give $u=0.363$ at $0.1\,\mathrm{Hz}$, where the quadratic term in Eq.~\eqref{eq:mic-t2-shape-leading} dominates the response. The interval $0.1$--$0.15\,\mathrm{Hz}$ accounts for $97.76\%$ of the numerator in Eq.~\eqref{eq:nrmse}.

In the lower band the NRMSEs are $0.19\%$--$1.01\%$ for the Michelson, Sagnac, Monitor, Beacon and Relay combinations and their difference channels. The responses and noise PSDs depend on the family, but their fractional changes give the same difference in Eq.~\eqref{eq:strain-variation} for Michelson, Sagnac, Monitor and Beacon,
\begin{align}
 \delta\ln S_{n,\mathcal A_2}^{+|\times,\mathrm{LF}}
 &\simeq-(\epsilon_{12}+\epsilon_{23}),\nonumber\\
 \delta\ln S_{n,\mathcal E_2}^{+|\times,\mathrm{LF}}
 &\simeq-\tfrac13(\epsilon_{12}+\epsilon_{23}+4\epsilon_{31}).
 \label{eq:ae-common-lf}
\end{align}
For Relay the two expressions are interchanged. Substituting Eq.~\eqref{eq:example-shapes} into Eq.~\eqref{eq:ae-common-lf} gives $+0.40\%$ and $-0.93\%$, consistent with the lower-band NRMSEs of $0.43\%$ and $0.91\%$, respectively.

The six $\mathcal T_2$ channels and the three symmetric Sagnac combinations suppress the leading GW signal for equal arms. Their lower-band NRMSEs are $96.92\%$--$100\%$. To compare the $\mathcal T_2$ channels, we expand the weights of the two opposite links on each arm as in Eqs.~\eqref{eq:t-equal-links} and~\eqref{eq:t-shape-links}. For equal arms these weights are opposite. For unequal arms their sum has a term linear in the arm differences. At leading order these terms sum to zero over the three arms, so the same angular factor $4/15+1/30$ as in the Michelson calculation enters the averaged power. Keeping the leading power of $u$ at each order as in Eq.~\eqref{eq:mic-t2-shape-leading}, we obtain
\begin{align}
 &\frac{R_{\mathcal T_2}^{+|\times,\rm LF}}{R_{\mathcal T_2,\rm eq}^{+|\times,\rm LF}}
 \simeq 1+\delta\ln R_{\mathcal T_2}^{+|\times,\rm LF}\nonumber\\
 &\quad+\frac15\sum_{\rm cyc}(\epsilon_{jk}-\epsilon_{ki})^2\nonumber\\
 &\qquad{}\times
 \begin{cases}
  2268/u^6 & \text{Michelson},\\
  28/u^2   & \text{Sagnac},\\
  252/u^4  & \text{Monitor and Beacon},\\
  84/u^2   & \text{Relay},\\
  252/u^2  & \text{symmetric Sagnac}.
 \end{cases}
 \label{eq:sum-response-shape}
\end{align}
Here $\delta\ln R_{\mathcal T_2}^{+|\times,\rm LF}$ is the linear correction in Sec.~\ref{sec:applications}. Relative to the equal-arm response, the quadratic term grows as $u^{-6}$ for Michelson, $u^{-4}$ for Monitor and Beacon and $u^{-2}$ for the other three families.

At $1\,\mathrm{mHz}$ for LISA, Eq.~\eqref{eq:sum-response-shape} reproduces all six response ratios to within $1\%$. For Michelson the full response and noise PSD increase by factors of $5.61\times10^6$ and $8.73$, respectively. The strain PSD falls to $1.56\times10^{-6}$ of its equal-arm value. Such a reduction where the equal-arm PSD dominates the integral makes the numerator and denominator of Eq.~\eqref{eq:nrmse} nearly equal.

As expected from the powers of $u$ in Eq.~\eqref{eq:sum-response-shape}, Table~\ref{tab:asd-ratios} shows the largest change in the LISA $\mathcal T_2$ strain sensitivity for Michelson, followed by Monitor and Beacon. At $1\,\mathrm{mHz}$ the equal-arm value exceeds the unequal-arm value by a factor of $801$ for Michelson, about $41$ for Monitor and Beacon, $1.24$ for Sagnac, $1.60$ for Relay and $2.38$ for symmetric Sagnac. At $u=30$ the unequal-arm Michelson $\mathcal T_2$ value is $1.4\%$ higher.

\begin{figure}[p]
\centering
\includegraphics[width=.99\textwidth,height=.925\textheight,keepaspectratio]{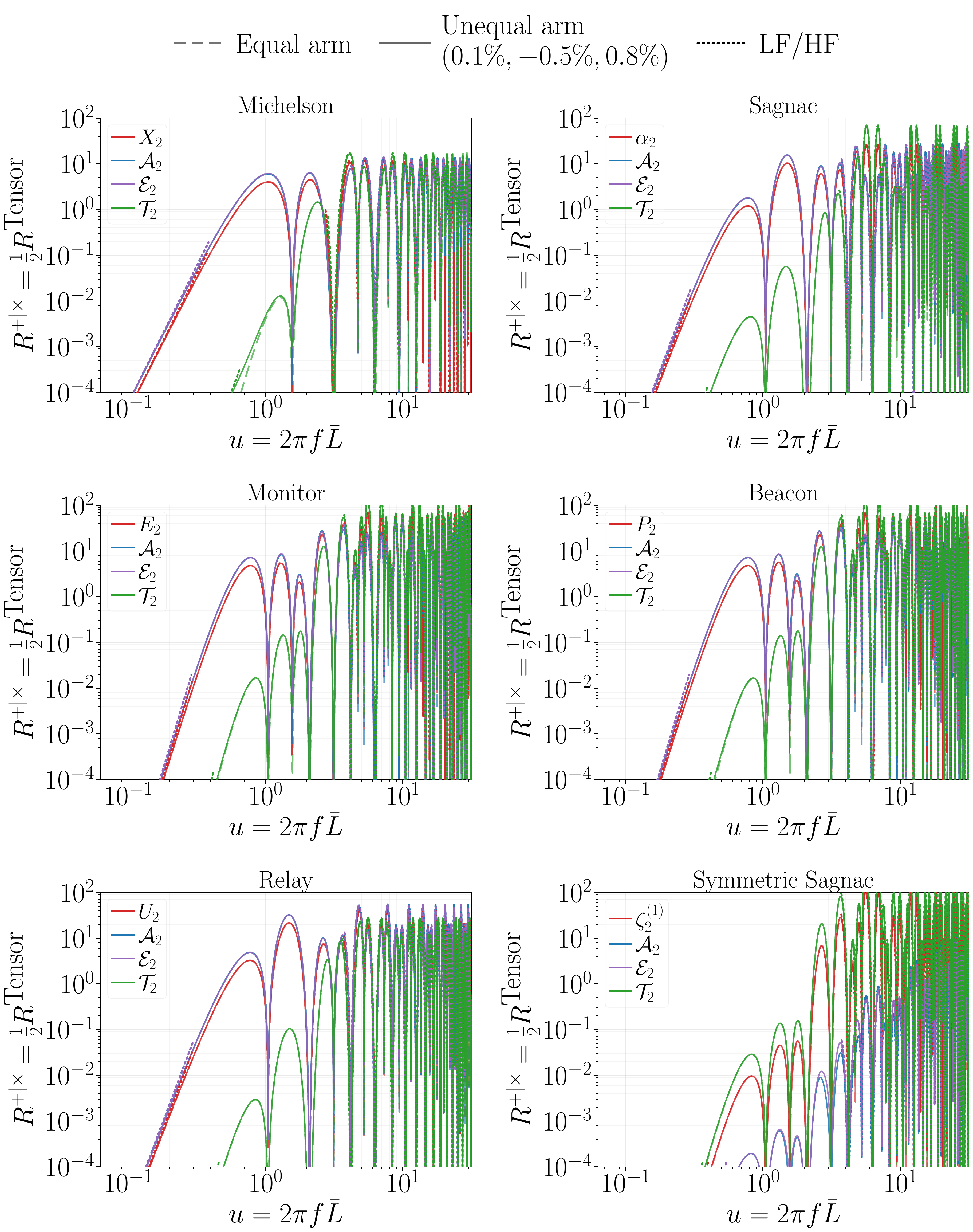}
\caption{Sky- and polarization-averaged responses to either tensor polarization. The panels show the Michelson, Sagnac $(\alpha,\beta,\gamma)$, Monitor, Beacon, Relay and symmetric Sagnac $(\zeta)$ families in reading order. Each panel gives one second-generation combination and the three fixed channels of its triplet. Dashed and solid curves give the full responses for equal arms and for the unequal arms in Eq.~\eqref{eq:example-shapes}, respectively. Dotted curves give the LF and HF approximations for unequal arms.}
\label{fig:response_g2}
\end{figure}

\begin{figure}[p]
\centering
\includegraphics[width=.99\textwidth,height=.925\textheight,keepaspectratio]{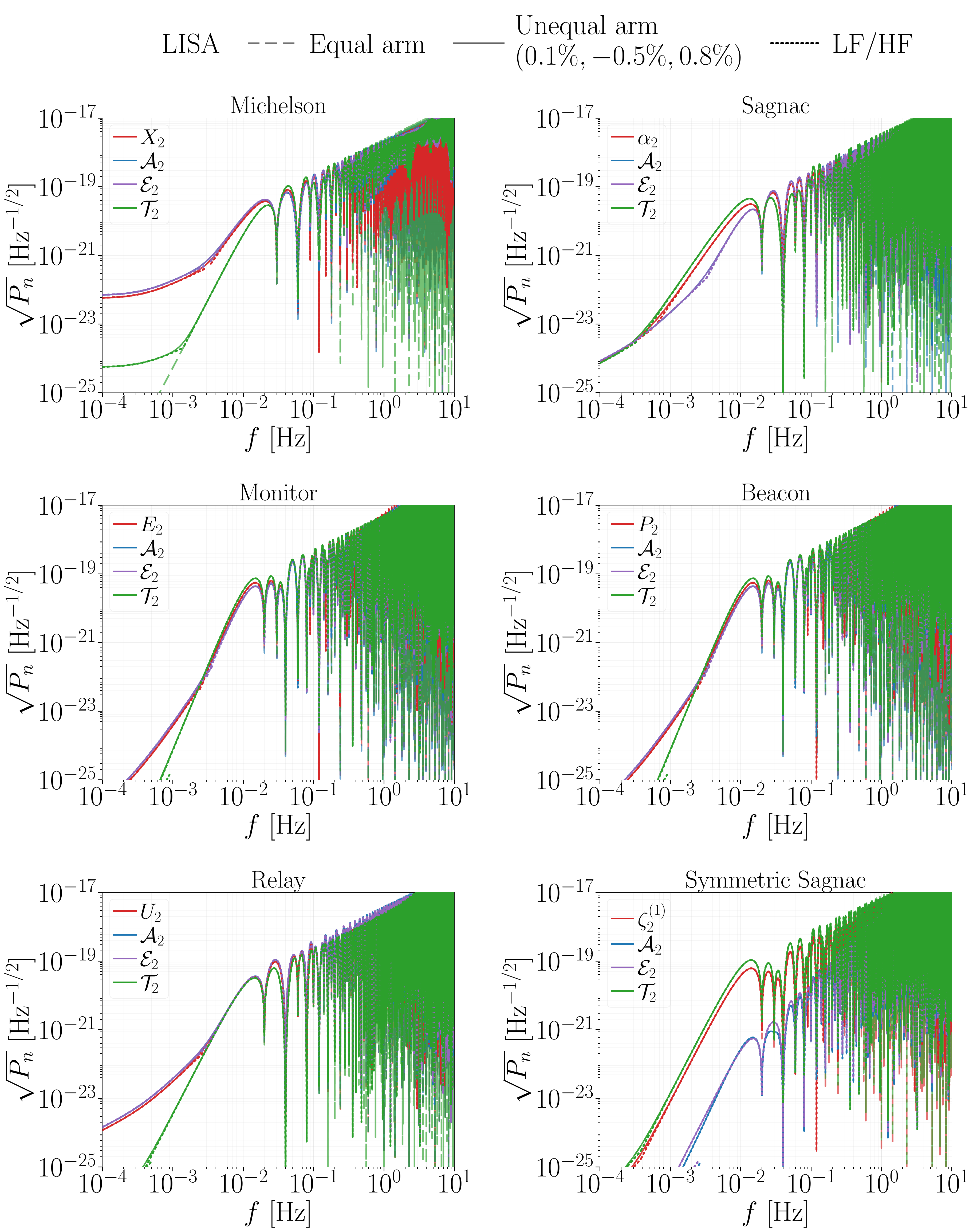}
\caption{Secondary-noise amplitude spectra $\sqrt{P_n}$ for LISA. The combinations and channels are those of Fig.~\ref{fig:response_g2}. Dashed and solid curves give the full spectra for equal and unequal arms, respectively. Dotted curves give the unequal-arm approximations with proof-mass noise at low frequencies and optical-path noise at high frequencies.}
\label{fig:noise_LISA_g2}
\end{figure}

\begin{figure}[p]
\centering
\includegraphics[width=.99\textwidth,height=.925\textheight,keepaspectratio]{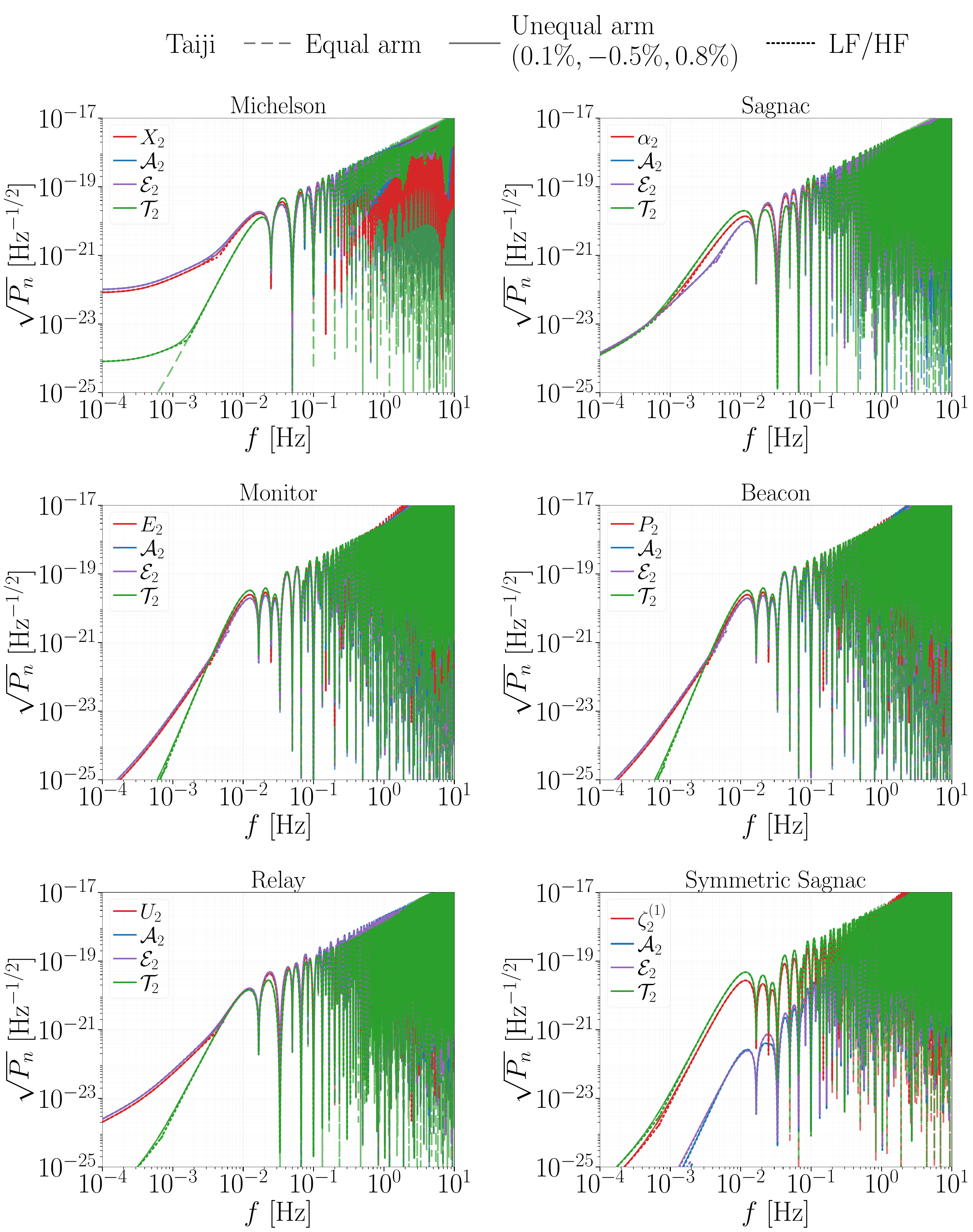}
\caption{Secondary-noise amplitude spectra $\sqrt{P_n}$ for Taiji. The combinations and channels are those of Fig.~\ref{fig:response_g2}. Dashed and solid curves give the full spectra for equal and unequal arms, respectively. Dotted curves give the unequal-arm approximations with proof-mass noise at low frequencies and optical-path noise at high frequencies.}
\label{fig:noise_Taiji_g2}
\end{figure}

\begin{figure}[p]
\centering
\includegraphics[width=.99\textwidth,height=.925\textheight,keepaspectratio]{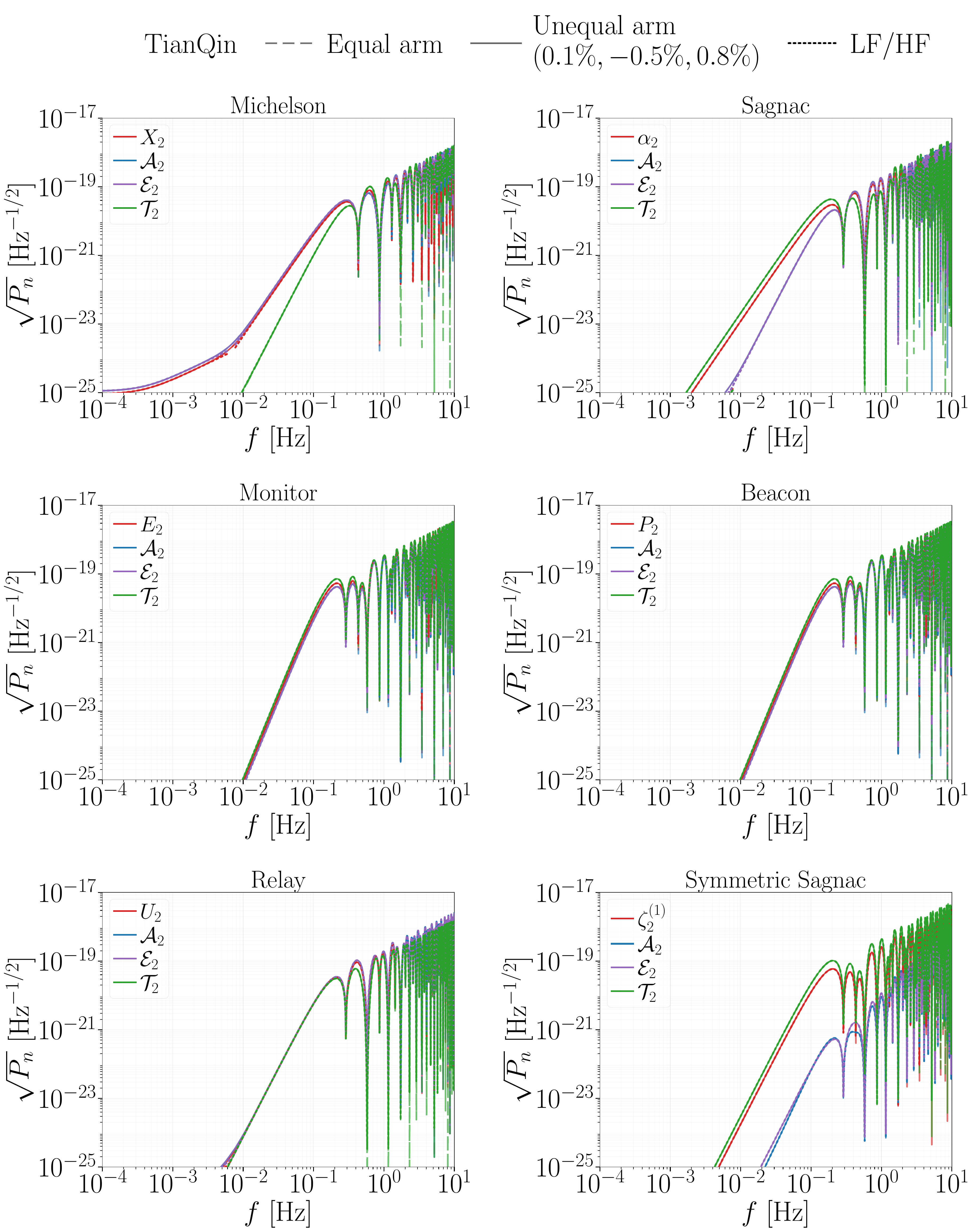}
\caption{Secondary-noise amplitude spectra $\sqrt{P_n}$ for TianQin. The combinations and channels are those of Fig.~\ref{fig:response_g2}. Dashed and solid curves give the full spectra for equal and unequal arms, respectively. Dotted curves give the unequal-arm approximations with proof-mass noise at low frequencies and optical-path noise at high frequencies.}
\label{fig:noise_TianQin_g2}
\end{figure}

\needspace{10\baselineskip}
To distinguish a change in GW response from a change in secondary noise, we compare the responses in Fig.~\ref{fig:response_g2} with the noise spectra in Figs.~\ref{fig:noise_LISA_g2}--\ref{fig:noise_TianQin_g2}. In the symmetric Sagnac family the unequal delays give nonzero responses and noise PSDs in the two difference channels that vanish for equal arms. Away from transfer zeros the LF and HF approximations agree with the full spectra in their respective limits.

\begin{figure}[p]
\centering
\includegraphics[width=.99\textwidth,height=.925\textheight,keepaspectratio]{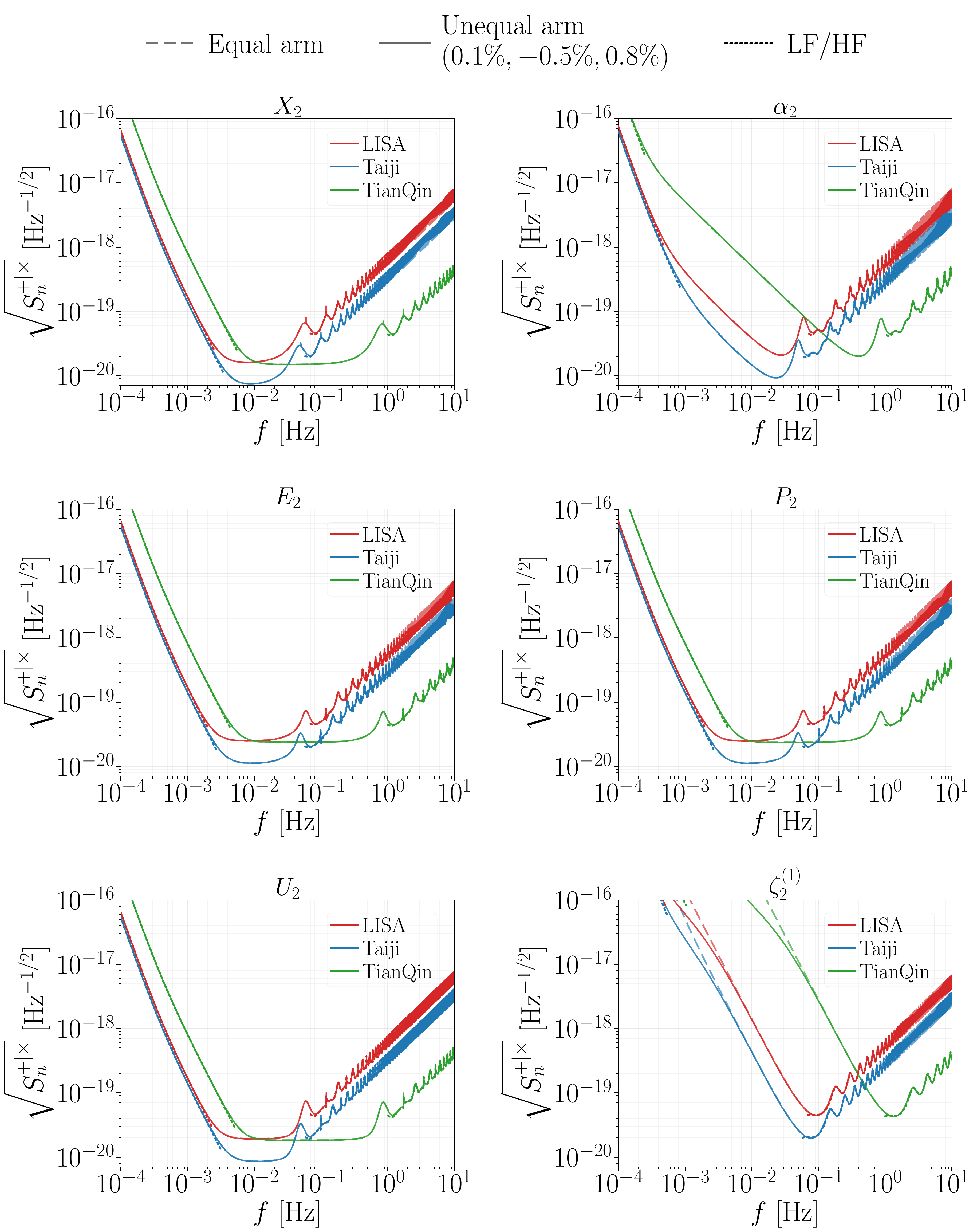}
\caption{Strain sensitivities of the six second-generation TDI combinations for LISA, Taiji and TianQin. Dashed and solid curves correspond to equal and unequal arms, respectively. Dotted curves give the unequal-arm LF and HF approximations. We use the response to one tensor polarization as defined in Eq.~\eqref{eq:single-pol-average}.}
\label{fig:sensitivity-families}
\end{figure}

Figure~\ref{fig:sensitivity-families} compares the resulting strain sensitivities of the six TDI combinations for the three detectors. At a given phase $u$ the frequency is inversely proportional to the arm length. The transfer minima therefore occur at slightly lower frequencies for Taiji than for LISA and at much higher frequencies for TianQin.

\onecolumn
\twocolumn
\begin{figure}[!t]
\centering
\includegraphics[width=\columnwidth]{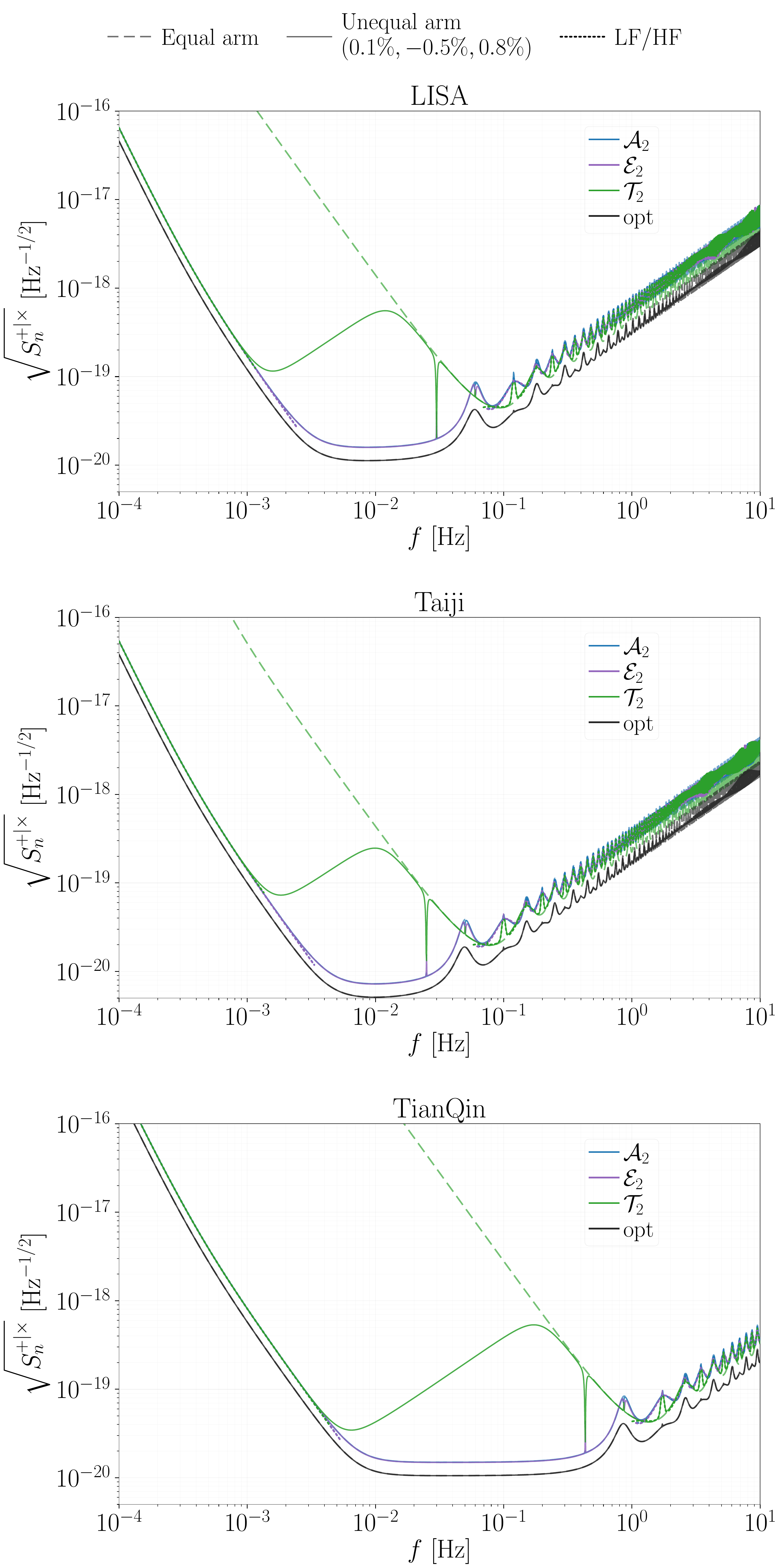}
\caption{Strain sensitivities of the second-generation Michelson channels and their optimal strain sensitivity ($\mathrm{opt}$). For $\mathrm{opt}$ the solid curve includes the unequal-arm noise cross-spectra and the dashed curve gives the equal-arm result. Dotted curves give the unequal-arm LF and HF approximations for the individual channels.}
\label{fig:sensitivity-aet}
\end{figure}
We finally examine how the change in the Michelson $\mathcal T_2$ channel affects the optimal strain sensitivity of all three channels. At $1\,\mathrm{mHz}$ the LISA $\mathcal T_2$ strain sensitivity falls to $1/801$ of its equal-arm value (Table~\ref{tab:asd-ratios}). Yet the optimal strain sensitivity in Fig.~\ref{fig:sensitivity-aet} is only $0.12\%$ below its equal-arm value for each detector.

To see why, we project $F_{\mathcal T_2}^\lambda$ onto the span of $F_{\mathcal A_2}^\lambda$ and $F_{\mathcal E_2}^\lambda$. Their averaged inner products form $\mathbf R^{+|\times}$ in Eq.~\eqref{eq:fixed-cross-spectra}. The fraction of the $\mathcal T_2$ signal power in the projection is
\begin{equation}
 1-\frac{\det\mathbf R^{+|\times}}
 {R_{\mathcal T_2}^{+|\times}\big(R_{\mathcal A_2}^{+|\times}R_{\mathcal E_2}^{+|\times}
             -|R_{\mathcal A_2\mathcal E_2}^{+|\times}|^2\big)}
 >0.9999
 \label{eq:projected-power}
\end{equation}
at $1\,\mathrm{mHz}$ for all three detectors. Nearly all the GW signal in $\mathcal T_2$ is already present in $\mathcal A_2$ and $\mathcal E_2$. Including the noise correlations in Eq.~\eqref{eq:correlated-network}, we find that adding $\mathcal T_2$ to these channels increases $\langle\rho^2\rangle$ for a monochromatic GW by less than $0.0004\%$.

For LISA at $1\,\mathrm{mHz}$, including the noise cross-spectra gives
\[
 \sqrt{S_{n,\mathrm{opt}}^{+|\times}(1\,\mathrm{mHz})}
 =1.20\times10^{-19}\,\mathrm{Hz}^{-1/2}.
\]
If we omit the off-diagonal entries of $\mathbf P_n$, the trace reduces to the sum of the three inverse strain PSDs. The resulting strain sensitivity is $9.98\times10^{-20}\,\mathrm{Hz}^{-1/2}$, which is $16.75\%$ too low. For a monochromatic GW the signal-to-noise ratio varies inversely with the strain sensitivity. At this frequency the resulting overestimates of $\langle\rho^2\rangle^{1/2}$ are $20.11\%$, $21.15\%$ and $22.50\%$ for LISA, Taiji and TianQin, respectively. For LISA the errors are $+0.019\%$ at $10\,\mathrm{mHz}$ and $-0.071\%$ at $100\,\mathrm{mHz}$.
\section{Conclusions}
\label{sec:conclusions}
After TDI suppresses laser frequency noise, the strain PSD is the ratio of the secondary-noise PSD to the averaged GW response. Its square root gives the strain sensitivity. For three unequal arms we derived analytical expressions in the SPA for the averaged tensor response, secondary-noise PSD and strain sensitivity of six families of first- and second-generation TDI combinations and their fixed $\mathcal A,\mathcal E,\mathcal T$ channels. We verified the tensor responses by Monte Carlo integration over sky direction and polarization angle.

Four classes of link pairs give three response kernels common to all TDI combinations. To form the fixed channels we also calculated the auto-spectra of $\alpha_1$ and $\zeta_1$ and the cross-spectra of $\alpha_1$ with $\beta_1$ and $\zeta_1$. Cyclic permutation gives the remaining spectra.

For each Michelson, Sagnac and Relay combination the factor introduced by lifting cancels from the strain PSD. The cancellation extends to the fixed Sagnac and Relay channels. In the fixed Michelson channels the three round-trip factors generally differ for unequal arms, so the cancellation fails. In Monitor, Beacon and symmetric Sagnac the arm differences also change the relative weights of the generators.

We derived the LF and HF corrections for small arm-length variations in second-generation TDI. For LISA, Taiji and TianQin we varied arms $12,23,31$ by $+0.1\%,-0.5\%,+0.8\%$, respectively. For each detector we compared the strain PSDs of 18 combinations and the 16 channels with well-defined equal-arm sensitivities. Over $0.1$--$1\,\mathrm{Hz}$ the NRMSE exceeds $10\%$ in 59 of 102 comparisons. For the Michelson $\mathcal T_2$ channel the errors of $47.26\%$ for LISA and $47.60\%$ for Taiji arise mainly at large $u$, where the phase shifts $u\epsilon_{ij}$ change the interference among the three combinations. For \mbox{TianQin} the $95.05\%$ error comes mainly from the enhanced $\mathcal T_2$ response near $0.1\,\mathrm{Hz}$, where its shorter arms give~$u=0.363$.

Over $10^{-4}$--$0.1\,\mathrm{Hz}$ the NRMSE is $96.92\%$--$100\%$ for the six $\mathcal T_2$ channels and the symmetric Sagnac combinations. Unequal arms break the cancellation of the leading low-frequency GW signal. Relative to the equal-arm $\mathcal T_2$ response, the term quadratic in the arm differences grows as $f^{-6}$ for Michelson, $f^{-4}$ for Monitor and Beacon and $f^{-2}$ for Sagnac, Relay and symmetric Sagnac. For the remaining combinations and channels the NRMSE is $0.19\%$--$1.01\%$.

At $1\,\mathrm{mHz}$ the LISA Michelson $\mathcal T_2$ strain sensitivity falls to $1/801$ of its equal-arm value. Nearly all the GW signal in this channel is already present in $\mathcal A_2$ and $\mathcal E_2$. For the three detectors the optimal strain sensitivity changes by only $0.12\%$, whereas ignoring noise cross-spectra overestimates the root-mean-square signal-to-noise ratio of a monochromatic GW by $20.11\%$--$22.50\%$.

These expressions allow us to predict the detectability of GW sources and to estimate the GW signal in channels used to monitor instrumental noise. Both are important for the design of space-based GW detectors and the analysis of future observations.

\needspace{4\baselineskip}
\par\bigskip
\begingroup\small
\noindent\textbf{Funding}\quad This work was supported by the National Natural Science Foundation of China under Grant No.~12605124.\par
\endgroup

\Needspace{35\baselineskip}
\appendix
\section{Angular averages for two arms}
\label{sec:integrals}
For the two beams received at $\mathrm{SC}_j$, Eq.~\eqref{eq:gw-polarizations} gives
\begin{align}
 &\frac1{2\pi}\int_0^{2\pi}\xi_{ji}^\lambda\xi_{jk}^\lambda\,d\psi\nonumber\\
 &\quad=(\cos\chi_j-\mu_{ji}\mu_{jk})^2-\tfrac12(1-\mu_{ji}^2)(1-\mu_{jk}^2).
\end{align}
This gives the angular factor in Eq.~\eqref{eq:kernel-three-integral}. We take $\boldsymbol n_{ji}$ as the polar axis and measure the azimuth $\phi'$ from the half-plane containing $\boldsymbol n_{jk}$. In the rotated coordinates $(\theta',\phi')$ the direction cosines are
\begin{align}
 \mu_{ji}&=\cos\theta',\nonumber\\
 \mu_{jk}&=\mu_{ji}\cos\chi_j+\sqrt{1-\mu_{ji}^2}\sin\chi_j\cos\phi' .
\end{align}
The Jacobian of this change of variables satisfies
\begin{align}
 \mathcal J^2&=\left|\frac{\partial(\mu_{ji},\mu_{jk})}{\partial(\cos\theta',\phi')}\right|^2
 =(1-\mu_{ji}^2)\sin^2\chi_j\sin^2\phi' \nonumber\\
 &=\sin^2\chi_j-\mu_{ji}^2-\mu_{jk}^2+2\mu_{ji}\mu_{jk}\cos\chi_j .
\end{align}
The condition $\mathcal J^2\geq0$ restricts the integration to the ellipse
\begin{equation}
 \mu_{ji}^2+\mu_{jk}^2-2\mu_{ji}\mu_{jk}\cos\chi_j\leq\sin^2\chi_j .
 \label{eq:ellipse-domain}
\end{equation}
Its boundary corresponds to propagation in the plane of the arms. The two sky directions related by reflection in this plane give the same interior point. Including both directions gives the measure~\cite{Zhang:2020khm}
\begin{equation}
 \int_{S^2}\!\tfrac{d\Omega}{4\pi}
 =\iint\limits_{\mathrm{ellipse}}\!
 \frac{d\mu_{ji}\,d\mu_{jk}/(2\pi)}{\sqrt{\sin^2\chi_j-\mu_{ji}^2-\mu_{jk}^2+2\mu_{ji}\mu_{jk}\cos\chi_j}} .
 \label{eq:ellipse}
\end{equation}

\clearpage\onecolumn

\section{Coefficients of the TDI generators and combinations}\label{sec:generator-coefficients}
\subsection{The four generators}

The spectra in Sec.~\ref{sec:generators} can all be calculated with the same four classes of link pairs as in Eq.~\eqref{eq:master}. For two generators $I,J$, we group each term of Eq.~\eqref{eq:two-channel-cross} with the term obtained by reversing both links. Using Eq.~\eqref{eq:generator-reverse}, the four coefficients are
\begin{align}
 C_{1;ij}^{I,J}&=2\operatorname{Re}\big[c_{ij}^{I}(c_{ij}^{J})^*\big],&
 C_{2;ij}^{I,J}&=c_{ij}^{I}(c_{ji}^{J})^*,\nonumber\\
 C_{3;ijk}^{I,J}&=c_{ji}^{I}(c_{jk}^{J})^*+c_{ji}^{J}(c_{jk}^{I})^*,&
 C_{4;ijk}^{I,J}&=c_{ij}^{I}(c_{jk}^{J})^*+c_{ij}^{J}(c_{jk}^{I})^* .
 \label{eq:gen-cross-weights}
\end{align}
For $I=J$ these expressions reduce to Eqs.~\eqref{eq:arm-coefficients} and~\eqref{eq:coefficients}. For $I\ne J$ the cross-spectra are real even though the individual coefficients can be complex. Table~\ref{tab:gen-spectra} gives the coefficients for the four representative pairs in Table~\ref{tab:generator-pairs}.

\begin{table}[!htbp]
\centering\normalsize
\caption{Coefficients for the auto-spectra of $\alpha_1,\zeta_1$ and the cross-spectra of $\alpha_1$ with $\beta_1,\zeta_1$. In each column $ij$ specifies the arm for $C_1,C_2$, and $j$ specifies the common vertex of arms $ij,jk$ for $C_3,C_4$.}
\label{tab:gen-spectra}
\renewcommand{\arraystretch}{1.25}
\setlength{\tabcolsep}{8pt}
\begin{tabular}{@{}ccccc@{}}
\tdiTableTop
Spectrum & Coefficient & \(ijk=123\) & \(231\) & \(312\)\\
\tdiTableHead
\(\alpha_1\) & \(C_{1;ij}\) & \(2\) & \(2\) & \(2\)\\
 & \(C_{2;ij}\) & \(-D_{23}^*D_{31}^*\) & \(-D_{12}D_{31}^*\) & \(-D_{12}D_{23}\)\\
 & \(C_{3;ijk}\) & \(-2D_{12}^*D_{23}D_{31}\) & \(-2D_{12}^*D_{23}^*D_{31}\) & \(-2\)\\
 & \(C_{4;ijk}\) & \(2D_{12}^*\) & \(2D_{23}^*\) & \(2D_{12}D_{23}\)\\
\tdiTableRow
\(\zeta_1\) & \(C_{1;ij}\) & \(2\) & \(2\) & \(2\)\\
 & \(C_{2;ij}\) & \(-D_{23}D_{31}^*\) & \(-D_{31}D_{12}^*\) & \(-D_{12}D_{23}^*\)\\
 & \(C_{3;ijk}\) & \(-2\) & \(-2\) & \(-2\)\\
 & \(C_{4;ijk}\) & \(2D_{23}D_{31}^*\) & \(2D_{31}D_{12}^*\) & \(2D_{12}D_{23}^*\)\\
\tdiTableRow
\(\alpha_1,\beta_1\) & \(C_{1;ij}\) & \(2\cos(u_{23}+u_{31})\) & \(2\cos u_{12}\) & \(2\cos u_{12}\)\\
 & \(C_{2;ij}\) & \(-1\) & \(-D_{31}^*\) & \(-D_{23}\)\\
 & \(C_{3;ijk}\) & \(-D_{12}^*-D_{23}D_{31}\) & \(-2D_{23}^*D_{31}\) & \(-D_{12}-D_{23}^*D_{31}^*\)\\
 & \(C_{4;ijk}\) & \(1+D_{12}^*D_{23}D_{31}\) & \(2D_{23}^*\cos u_{12}\) & \(D_{23}+D_{12}D_{31}^*\)\\
\tdiTableRow
\(\alpha_1,\zeta_1\) & \(C_{1;ij}\) & \(2\cos u_{23}\) & \(2\cos(u_{12}-u_{31})\) & \(2\cos u_{23}\)\\
 & \(C_{2;ij}\) & \(-D_{31}^*\) & \(-1\) & \(-D_{12}\)\\
 & \(C_{3;ijk}\) & \(-D_{23}-D_{12}^*D_{31}\) & \(-D_{23}^*-D_{12}^*D_{31}\) & \(-2\cos u_{23}\)\\
 & \(C_{4;ijk}\) & \(D_{31}^*+D_{12}^*D_{23}\) & \(1+D_{12}^*D_{23}^*D_{31}\) & \(2D_{12}\)\\
\tdiTableBottom
\end{tabular}
\end{table}

Substituting these coefficients into Eqs.~\eqref{eq:noise-psd}, \eqref{eq:noise-weights} and~\eqref{eq:master} gives Eqs.~\eqref{eq:alpha-response}--\eqref{eq:az-noise}. To obtain the other entries, we cycle the generator names, arm indices and opening angles together. For example, the column $123$ for $\alpha_1$ gives the column $231$ for $\beta_1$ after replacing $D_{12},D_{23},D_{31}$ by $D_{23},D_{31},D_{12}$, respectively. The three columns for a fixed generator need not be cyclic permutations of one another. The generator $\zeta_1$ is invariant under this cycle.

As a check on the use of the generators, we reconstructed the six link weights of both generations from Table~\ref{tab:weights}. We compared the resulting auto- and cross-responses with direct integration of the six link signals using 48 Gauss--Legendre nodes in the polar cosine and 96 equally spaced azimuths. The two calculations agreed for all 30 choices of frequency and geometry, including common transfer zeros. For the response matrix the largest absolute difference, normalized by the larger of unity and the moduli of the two entries being compared, was less than $6.1\times10^{-14}$.

\newpage
\subsection{Direct calculation for individual combinations}
For a single combination we can calculate the spectra directly from Eqs.~\eqref{eq:arm-coefficients} and~\eqref{eq:coefficients}. Equations~\eqref{eq:mic-coeff1} and~\eqref{eq:mic-coeff2} give the Michelson coefficients, and Table~\ref{tab:gen-spectra} gives those of $\alpha_1$ and $\zeta_1$. We give one member of each remaining triplet. Cycling the indices of the coefficients and the delays gives the other two members.

For the first-generation Monitor combination $E_1$, the nonzero coefficients are
\begin{align}
 C_{1;12}^{E_1}&=C_{1;31}^{E_1}=|1-D_{23}^2|^2,&
 C_{3;312}^{E_1}&=-C_{1;12}^{E_1},\nonumber\\
 C_{1;23}^{E_1}&=|D_{12}-D_{23}D_{31}|^2+|D_{31}-D_{12}D_{23}|^2,&
 C_{2;23}^{E_1}&=(D_{23}D_{31}-D_{12})(D_{31}-D_{12}D_{23})^*,\nonumber\\
 C_{3;123}^{E_1}&=(D_{23}^2-1)(1-D_{12}^*D_{23}^*D_{31}),&
 C_{4;123}^{E_1}&=(D_{23}^2-1)(D_{23}D_{31}-D_{12})^*,\nonumber\\
 C_{3;231}^{E_1}&=-D_{23}^*D_{31}C_{4;123}^{E_1},&
 C_{4;231}^{E_1}&=-D_{23}^*C_{3;123}^{E_1}.
 \label{eq:direct-monitor}
\end{align}
Interchanging $\alpha_1$ and $\zeta_1$ in $E_1$ gives $P_1$. Both auto-spectra have unit weight and the cross-spectrum has weight $-2\cos u_{23}$ in either case. At each arm or vertex, for $r=1,2,3,4$, we obtain
\begin{equation}
 C_r^{P_1}=C_r^{E_1}=C_r^{\alpha_1}+C_r^{\zeta_1}-2\cos u_{23}\,C_r^{\alpha_1,\zeta_1}.
 \label{eq:direct-beacon}
\end{equation}
For the first-generation Relay combination $U_1$, the nonzero coefficients are
\begin{align}
 C_{1;12}^{U_1}&=C_{1;31}^{U_1}=|1-D_{23}^2|^2,&
 C_{4;312}^{U_1}&=D_{31}^*C_{1;12}^{U_1},\nonumber\\
 C_{1;23}^{U_1}&=|1-D_{12}D_{23}D_{31}|^2+|D_{23}-D_{12}D_{31}|^2,&
 C_{2;23}^{U_1}&=(1-D_{12}D_{23}D_{31})(D_{23}-D_{12}D_{31})^*,\nonumber\\
 C_{3;123}^{U_1}&=(D_{23}^2-1)(1-D_{12}D_{23}D_{31})^*,&
 C_{3;231}^{U_1}&=D_{12}D_{31}D_{23}^*C_{3;123}^{U_1},\nonumber\\
 C_{4;123}^{U_1}&=(D_{23}^2-1)(D_{31}D_{23}^*-D_{12}^*),&
 C_{4;231}^{U_1}&=D_{12}D_{23}^*C_{4;123}^{U_1}.
 \label{eq:direct-relay}
\end{align}
In the second generation each link of $\alpha_1$ and $U_1$ acquires the same circuit factor $\Lambda$. For $E_2$, $P_2$ and $\zeta_2^{(1)}$, the additional term proportional to $\Delta_1$ changes the interference between $\alpha_1$ and $\zeta_1$. Reusing the first-generation coefficients gives
\begin{align}
 C_r^{\alpha_2}&=|\Lambda|^2C_r^{\alpha_1},\qquad
 C_r^{U_2}=|\Lambda|^2C_r^{U_1},\nonumber\\
 C_r^{E_2}&=|\Lambda M_1|^2\big[C_r^{E_1}+
 (|\Delta_1|^2-2\operatorname{Re}(D_{23}\Delta_1))C_r^{\alpha_1}
 +2\operatorname{Re}(\Delta_1)C_r^{\alpha_1,\zeta_1}\big],\nonumber\\
 C_r^{P_2}&=C_r^{E_2}+4|\Lambda M_1|^2\sin u_{23}\,\operatorname{Im}(\Delta_1)C_r^{\alpha_1},\nonumber\\
 C_r^{\zeta_2^{(1)}}&=|\Lambda M_1|^2\big[C_r^{\zeta_1}+|\Delta_1|^2C_r^{\alpha_1}
 +2\operatorname{Re}(\Delta_1)C_r^{\alpha_1,\zeta_1}\big].
 \label{eq:direct-second}
\end{align}

\subsection{The fixed channels}
To evaluate a fixed channel directly we combine the link amplitudes before forming the power. For example, the weights of the two links on arm $12$ for the $\mathcal A$ channel are
\begin{align}
 c_{12}^{\mathcal A}&=-w_{\mathcal A,\alpha_1}-D_{23}D_{31}w_{\mathcal A,\beta_1}-D_{31}w_{\mathcal A,\gamma_1}-D_{23}w_{\mathcal A,\zeta_1},\nonumber\\
 c_{21}^{\mathcal A}&= D_{23}D_{31}w_{\mathcal A,\alpha_1}+w_{\mathcal A,\beta_1}+D_{23}w_{\mathcal A,\gamma_1}+D_{31}w_{\mathcal A,\zeta_1}.
 \label{eq:fixed-link-weights}
\end{align}
Cycling the delays and the generator subscripts together gives the other four link weights. We keep the channel $\mathcal A$ fixed throughout this cycle. Equations~\eqref{eq:arm-coefficients} and~\eqref{eq:coefficients} then give the four coefficients.

Alternatively, we can use the coefficients in Table~\ref{tab:gen-spectra} directly. All four coefficients in Eq.~\eqref{eq:gen-cross-weights} are symmetric under $I\leftrightarrow J$. For $C_{2;ij}^{I,J}$ this follows from the link reversal in Eq.~\eqref{eq:generator-reverse},
\[
 C_{2;ij}^{I,J}=c_{ij}^I(c_{ji}^J)^*=-D_{ij}e^{i\sigma}c_{ij}^Ic_{ij}^J=C_{2;ij}^{J,I}.
\]
Each distinct pair therefore enters through twice the real part of the weight product. For each arm or vertex we obtain
\begin{equation}
 C_r^{\mathcal A}=\sum_I |w_{\mathcal A,I}|^2 C_r^I+
 2\sum_{I<J}\operatorname{Re}\!\left(w_{\mathcal A,I}w_{\mathcal A,J}^*\right)C_r^{I,J},
 \qquad r=1,2,3,4 .
 \label{eq:fixed-direct-coefficients}
\end{equation}
The sums follow the order $\alpha_1,\beta_1,\gamma_1,\zeta_1$. Replacing $\mathcal A$ by $\mathcal E$ or $\mathcal T$ and using the corresponding row of $\mathbf O\mathbf W_{abc}$ in Eq.~\eqref{eq:fixed-basis} gives the other two channels.
\clearpage
\section{Numerical check of the averaged responses}\label{sec:check-responses}
\begingroup
\setlength{\intextsep}{8pt}
\setlength{\textfloatsep}{8pt}
We integrate the six one-way signals directly over the sky. Using the same $N$ isotropic sky directions $\hat{\boldsymbol k}_\ell$ and uniform polarization angles $\psi_\ell$ at all frequencies, we obtain the Monte Carlo estimate for one polarization,
\begin{equation}
 R_{\rm MC}^{+|\times}(f)=\frac1N\sum_{\ell=1}^N
 \left|\sum_{i\ne j}c_{ij}(f)F_{ij}^+(f,\hat{\boldsymbol k}_\ell,\psi_\ell)\right|^2 .
 \label{eq:mc-average}
\end{equation}
Figure~\ref{fig:response-check} compares this direct sum, which retains all interference terms, with Eq.~\eqref{eq:master} for the arms in Eq.~\eqref{eq:example-shapes}.
\begin{table}[!htbp]\centering
\begin{minipage}[c]{.49\textwidth}\normalsize
For one combination and three fixed channels per family we use Eq.~\eqref{eq:nrmse} with $\mathcal Q=R_{\rm MC}^{+|\times}$ and the analytical response $\mathcal Q_{\rm ref}=R^{+|\times}$. We use 1000 points uniformly spaced in $\ln u$ from $u=0.11$ to $30.5$. Table~\ref{tab:mc-convergence} gives the times for Python with NumPy on one thread of an Intel Core i9-14900HX. We prepare the link weights and sky samples before timing. With $N=10^5$ the NRMSEs range from $0.21\%$ to $0.61\%$.
\end{minipage}\hfill
\begin{minipage}[c]{.47\textwidth}
\centering\small
\caption{Calculation time for 24 responses at 1000 frequencies and the range of Monte Carlo NRMSEs.}
\label{tab:mc-convergence}
\begin{tabular}{@{}lcc@{}}\tdiTableTop
Method & Time & NRMSE range \\ \tdiTableHead
Analytical functions & $<1$ s & Reference \\ \tdiTableRow
Monte Carlo ($N=10^2$) & $<1$ s & $6.49\%$--$20.94\%$ \\ \tdiTableRow
Monte Carlo ($N=10^3$) & $\sim 2$ s & $2.79\%$--$5.94\%$ \\ \tdiTableRow
Monte Carlo ($N=10^4$) & $\sim 20$ s & $0.46\%$--$1.47\%$ \\ \tdiTableRow
Monte Carlo ($N=10^5$) & $\sim 3$ min & $0.21\%$--$0.61\%$ \\ \tdiTableBottom
\end{tabular}
\end{minipage}
\end{table}
\begin{figure}[!htbp]
\centering
\includegraphics[width=.96\textwidth,height=.52\textheight,keepaspectratio]{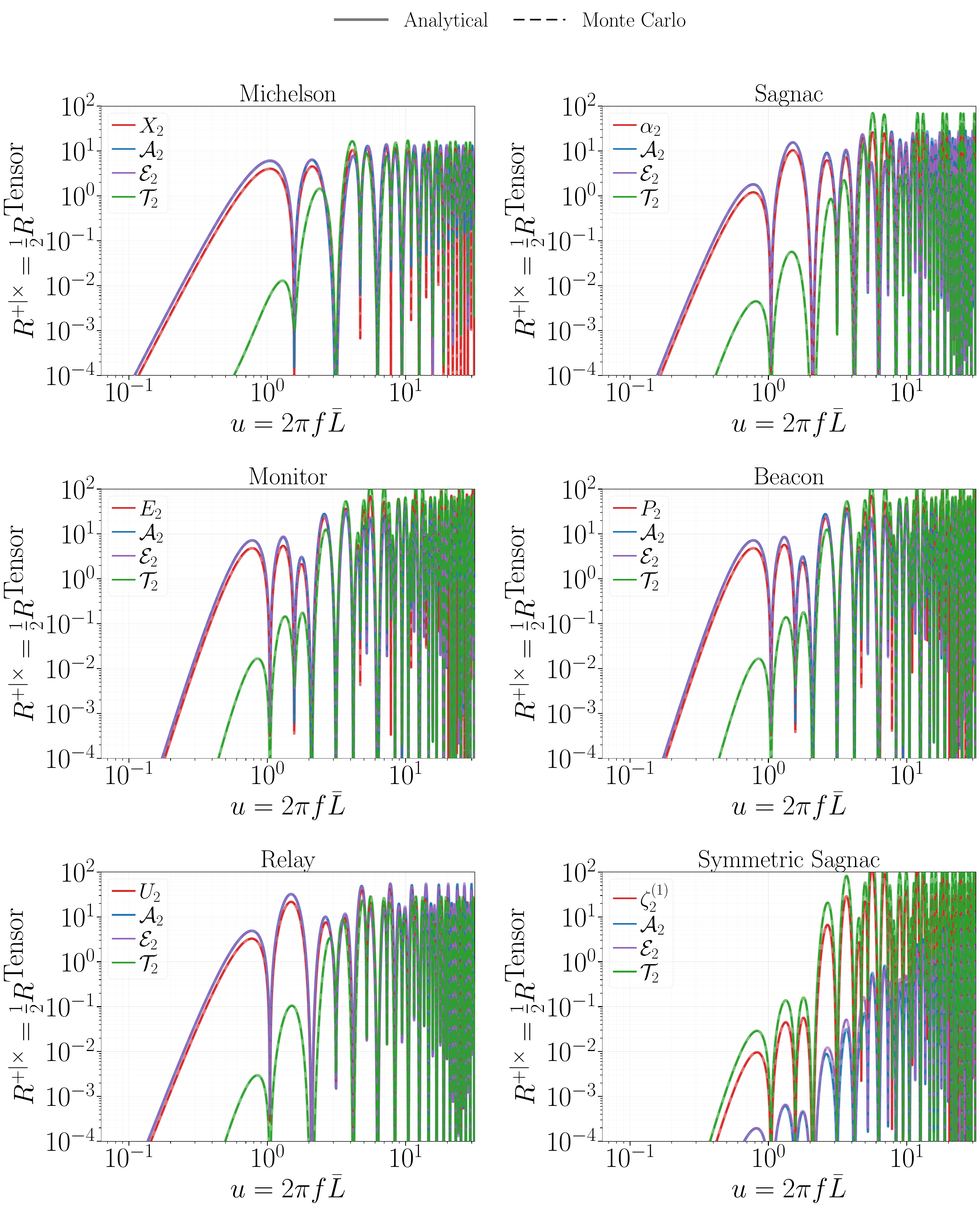}
\caption{Unequal-arm responses for second-generation TDI. The solid curves give the analytical results and the dashed curves give the Monte Carlo estimates for $N=10^4$.}
\label{fig:response-check}
\end{figure}
\endgroup

\clearpage\twocolumn

\begingroup\setlength{\bibsep}{0pt}
\endgroup

\end{document}